\documentclass[journal]{IEEEtran}
\usepackage{amsmath,amssymb,amsthm}
\usepackage{booktabs}
\usepackage{array}
\usepackage{url}
\usepackage{graphicx}
\usepackage{xcolor}
\newtheorem{theorem}{Theorem}
\newtheorem{corollary}{Corollary}
\newtheorem{proposition}{Proposition}
\newtheorem{lemma}{Lemma}
\theoremstyle{definition}
\newtheorem{definition}{Definition}
\newtheorem*{remark}{Remark}
\newcommand{\rte}{}
\newcolumntype{L}[1]{>{\raggedright\arraybackslash}p{#1}}
\makeatletter
\def\section{\@startsection{section}{1}{\z@}{1.6ex plus 0.6ex minus 0.4ex}{0.5ex plus 0.3ex}{\normalfont\normalsize\centering\scshape}}
\def\subsection{\@startsection{subsection}{2}{\z@}{1.4ex plus 0.5ex minus 0.4ex}{0.4ex plus 0.3ex}{\normalfont\normalsize\itshape}}
\makeatother

\begin{document}
\title{Mechanism of the April 28, 2025 Iberian Overvoltage Collapse}
\author{Vaithianathan~``Mani''~Venkatasubramanian,~\IEEEmembership{Fellow,~IEEE}\thanks{V.~Venkatasubramanian is with Washington State University, Pullman, WA 99164 USA, and Phasor Informatics LLC (e-mail: mani@wsu.edu).}}
\maketitle

\begin{abstract}
On April 28, 2025, rising transmission voltages in Spain ended in cascading overvoltage trips and the separation of Iberia from Continental Europe. This paper develops a theory of banded voltage control and demonstrates a mechanism consistent with the record, using a synthetic model built from public data and calibrated to the final report and synchrophasor measurements. Three findings characterize the collapse in the model. First, the natural self-regulation of the lightly loaded network was negative, which made the equilibrium with all units inside the band of the Spanish procedure P.O.~7.4 unstable. The droop of the units outside the band kept the slow loop stable by a small margin, briefly lost near 12:32. Second, the response at the band edge was too small and too slow to stop the rise. Third, clustered protection settings let a cascade run, driven by fast post-trip transients. The simulations show no evidence of a saddle-node or limit-induced bifurcation or a singularity of the network equations. In the model, added voltage-regulating capacity at the band edge would have prevented the first trip, and Portuguese ride-through settings would have stopped the cascade. Collective voltage control, deliverable reactive absorption, and protection margins should be assessed together.
\end{abstract}


\section{Introduction}

The Iberian blackout of April 28, 2025, is, to the author's knowledge, the first collapse of a large interconnected system in which the voltages rose, rather than fell, before the collapse \cite{entsoe26}. From 12:24, the 400~kV voltages in Spain climbed, fell back, and climbed again in the last minute. At 12:32:57, a transformer at Granada tripped on overvoltage. Within 25~s, further trips of generation by overvoltage protection separated the Iberian Peninsula from Continental Europe, and, at 12:33:27, the peninsula was dark. The expert panel's final report \cite{entsoe26} documents the event in detail and attributes it to an overvoltage cascade. In this paper, ``the report'' is this final report. ``The record'' is the measured voltages at three 400~kV sites in southern Spain, north-west Spain, and southern France, and the frequency in southern France. The voltages in Spain are redrawn from Figs.~2-62, 4-78, and 4-5 of the report, and the values in France are PMU data. The transmission operator's own report \cite{ree25} and early analyses \cite{alalem25,bialek26} point to the protection of the renewable plants and to the voltage control of the conventional units. Reference~\cite{alalem25} also gives a threshold cascade map for the overvoltage relays, its convergence to a least fixed point, and a certificate of no secondary trip for an additive linearized model. On load flows of 12:30, \cite{rouco26} identifies insufficient synchronous absorption capacity in central and southern Spain as a leading factor and defines a margin in megawatts of generation lost before the overvoltage thresholds, and \cite{vournas26r} reviews overvoltage mechanisms. Complementing these studies, this paper investigates the dynamics of the last minutes, with attention to how banded voltage control delivered the available absorption and to the mechanism of cascade propagation.

The oscillation episodes that preceded the overvoltage collapse are investigated in a companion paper \cite{osc26}, which develops the underlying stability mechanisms and examines them through large-scale dynamic simulations. The present paper addresses a distinct but related phenomenon: the subsequent rise in transmission voltages and the cascading operation of overvoltage protection. Although the operator actions taken to mitigate the oscillations contributed to the conditions for the voltage rise, the mechanisms governing the overvoltage collapse are fundamentally different from those governing the preceding oscillations.

The theory of voltage stability was built for the falling case \cite{taylor94,vancutsem98,kundur04,hatzi21}. Its tools measure the distance to the nose of a PV or QV curve, where an operating point meets a second equilibrium and both vanish in a saddle-node bifurcation \cite{dobson89,canizares93,gao92}, and its dynamic theory describes how the algebraic equations of a power system can lose their solution at a singularity \cite{vsz92,vsz95}. A rising voltage that ends in a cascade invites both readings. Reference \cite{costas26} shows that overvoltage instability can arise as a limit-induced bifurcation when a generator reaches its underexcitation limit. This paper finds no evidence of any of the three, a saddle-node bifurcation, a limit-induced bifurcation, or a singularity of the network equations, along the simulated event trajectory of the reconstructed model, and identifies the mechanism that acts in the model instead.
The contributions are the following.
\begin{enumerate}
\item A theory of banded voltage control (Section~\ref{sec:theory}): the natural self-regulation of a network and an exact condition for stability inside the band, a trapping condition at its edges, a certificate that bounds a staircase of protection trips and extends that of \cite{alalem25}, and conditions that exclude an algebraic singularity on the high side. The static tests need the state estimator and the relay settings, and the dynamic ones also need response times and bounds on the steps.
\item A calibrated synthetic model of the continental European system and its case of the voltage event, fitted to the event description and plots shown in the final report \cite{entsoe26}, and the voltages of three 400~kV sites from 12:24 to the Granada trip (Section~\ref{sec:model}).
\item The mechanism in three layers in the model (Section~\ref{sec:mech}): negative natural self-regulation with the units inside the band of the Spanish procedure P.O.~7.4 holding their output, so that only the droop of the units outside their band restored the voltage, an edge too weak and too slow for the surplus, and protection settings bunched within the rise of a single trip. The indicators of each layer's test are evaluated along the simulated event, and each layer is consistent with the record and the report.
\item Tests for a saddle-node bifurcation, a limit-induced bifurcation, and a singularity of the network equations along the simulated event trajectory (Section~\ref{sec:nosaddle}).
\item What-if studies of the remedies on the model, sorted by the layer they act on (Section~\ref{sec:whatif}).
\end{enumerate}
A supplement \cite{supp} gives the proofs, the model in full, and all simulations and analyses. All numbers in this paper are results of the synthetic model unless they are attributed to the record or the report. The mechanism is identified in the model. It is consistent with the record and the report, but the model may not reflect in every respect what actually happened. The scope is the rise of the voltage up to the Granada trip and the mechanism of the cascade after event~4 of the report, the loss of 0.73~GW at Badajoz at 12:33:16. The paper does not explain event~4, whose cause is not known according to the report \cite[pp.~122--123]{entsoe26}. The model imposes it at its recorded time, and every statement about the cascade is conditional on it.

\section{The Event in the Record and the Report}\label{sec:event}

Times are CEST, and page, figure, and table numbers refer to the final report \cite{entsoe26}. Three 400~kV sites are denoted by region: SS (southern Spain), NWS (north-west Spain), and SF (southern France, at the HVDC terminal).\rte\ Table~\ref{tab:seq} lists the main events.

\begin{table}[!t]
\centering
\caption{Main Events From 12:20 to 12:33:27 (Final Report)}
\label{tab:seq}
\setlength{\tabcolsep}{2pt}\footnotesize
\begin{tabular}{@{}L{1.6cm}L{6.9cm}@{}}
\toprule
Time & Event \\
\midrule
12:20 to 12:26 & Against the oscillations: export to France cut by 500~MW, four 400~kV lines closed, reactors off \cite[Table~2-2, Fig.~4-5]{entsoe26} \\
12:25 to 12:29 & Voltage rise, 24 alarms at 430~kV, one at 435~kV (p.~219) \\
12:26:54 to 12:28:01 & Five reactors on, about 700~Mvar; none after 12:28 \cite[Fig.~4-5]{entsoe26} \\
12:29 to 12:32 & Downward reserve, export cut to Portugal, renewables reduced; voltage ``largely decreasing'' (pp.~223--224) \\
12:32:00 to 12:32:48 & Renewables above 5~MW lose 0.5~GW, net load $+317$~MW (Table~3-1) \\
12:32:12 to 12:32:56 & Granada 400~kV from 400.6 to 417.2~kV (p.~225) \\
12:32:57.2 & Event~3: Granada transformer trips on 220~kV overvoltage, 355~MW lost \\
12:33:16.4 & Event~4: Badajoz, 0.73~GW, cause unknown \\
12:33:17 to 12:33:20 & Events 5 to 8: about 3.2~GW of overvoltage trips (Table~3-1); maximum 451.4~kV \\
12:33:21.4 & Out-of-step relays open the ties to France \\
\bottomrule
\end{tabular}
\end{table}

At 12:24, the system had just come through the second oscillation episode of the day. The actions against it (Table~\ref{tab:seq}, p.~207, p.~222) raised the reactive production of a lightly loaded network (p.~32). Of the 43 reactors under the operator's control, 13 were connected at 12:32:00, with a low share in service in the south (Table~2-7, p.~86). Utility solar ran at a power factor near 0.994 inductive \cite[Fig.~2-87]{entsoe26}, and few conventional units were on line in the south.

Voltage control followed P.O.~7.4 of 2000 \cite{po74}. As the regulator reads it (pp.~88--90), the conventional units must absorb reactive power of at least 15\% of their maximum active power when the 400~kV voltage is above 410~kV, must produce it below 405~kV, and have no requirement inside the band. Compliance is tested on five-minute samples, and the procedure sets no response time. The report shows that the units in the south delivered 74 of a reference absorption of 220~Mvar at 12:32 and 185 of 517~Mvar at 12:33 \cite[Figs.~4-2 and 4-3]{entsoe26}. The plants that tripped after Granada had overvoltage settings close to the lowest limits allowed, for example 1.089~pu for 1.5~s at Badajoz and 1.10~pu for 1.5~s at Huelva (pp.~150--154), while Portugal requires type D plants to ride through 1.20~pu for 5~s (p.~144). The record at SS \cite[Figs.~2-62 and 4-78]{entsoe26} shows three phases: a rise from 398~kV at 12:24 to 419~kV at 12:27:30, a fall to 409~kV by 12:32:00, and a rise of 13~kV in the last minute. Between 12:24 and the Granada trip, SS spent 393 of 537~s above the upper edge of the band at 410~kV \cite[Figs.~2-62 and 4-78]{entsoe26}.

\section{Theory of Banded Voltage Control}\label{sec:theory}

This section gives one result for each of the three layers and one on the network equations. The time scale assumptions and the modeling bound of Proposition~\ref{prop:1} are not formalized. The results of Layer~1 are exact for the reduced slow model. They carry to the full dynamics for sufficiently strong time scale separation, with a hyperbolic equilibrium and an exponentially stable fast subsystem. They do not imply that arbitrary positive gains keep the full system stable: loop gains fast enough to break the separation are not covered, and Section~\ref{sec:whatif} shows a faster loop that oscillates.

\subsection{The Class of Systems}

Consider a region of a transmission network joined to an external grid that holds its voltage. Each synchronous unit $i$ has an exciter that regulates its terminal voltage to a reference $v_i$. The other injections are converter plants at a fixed power factor and loads. Units $i\in\mathcal C$ are under continuous voltage control: $v_i$ is fixed or scheduled. Units $i\in\mathcal B$ are under banded reactive control: a slow outer loop moves the reference toward a reactive target,
\begin{equation}
\dot v_i = k_i\bigl(q_i^{\mathrm{ref}}(V_{c,i}) - Q_i\bigr), \qquad k_i>0,
\label{eq:loop}
\end{equation}
where $V_{c,i}$ is the voltage at the unit's control point and $Q_i$ its reactive output. Inside the band, $V_{\mathrm{lo}}\le V_{c,i}\le V_{\mathrm{hi}}$, the target is the output $Q_{0,i}$ the unit had on entering the band. Above it, the target is $Q_{0,i} - \phi_i(V_{c,i} - V_{\mathrm{hi}})$, and, below it, $Q_{0,i} + \phi_i(V_{\mathrm{lo}} - V_{c,i})$, where the obligation $\phi_i\ge 0$ is nondecreasing and bounded by the capability. A step of a fixed share of the rating, as in P.O.~7.4 of 2000, and a linear droop, as in the European requirements, are both of this form. For the formal analysis of this subsection, we assume time scale separation: for frozen references, the exciters, machines, and network settle to a unique equilibrium much faster than (\ref{eq:loop}), on which the outputs of the banded units are a function $Q_{\mathcal B} = h(v_{\mathcal B}, w)$ of their references and of the exogenous inputs $w$.

\subsection{Natural Self-Regulation}

Let $J_R(\mathcal S)$ be the reduced $Q$--$V$ Jacobian of the region over a set $\mathcal S$ of buses with free voltage magnitudes: the active power equations and all angles are eliminated, and the other buses hold their voltage magnitudes. Let $\mathcal P$ be the load and converter buses, and $\mathcal T_{\mathcal B}$ and $\mathcal T_{\mathcal C}$ the terminal buses of the banded and the continuous units. Two pictures matter: $J_N = J_R(\mathcal P)$, with every unit on voltage control, and $J_A = J_R(\mathcal P\cup\mathcal T_{\mathcal B}\cup\mathcal T_{\mathcal C})$, with every unit holding its reactive output. Every $J_R(\mathcal S)$ is a principal submatrix of $J_A$.

\begin{definition}
For a lossless network, with $J_A$ symmetric, the \emph{natural self-regulation} of the region is $\lambda_{\min}(J_A)$. With losses, the tests on $M_{\mathcal B}$ stated after Theorem~\ref{thm:1} apply instead.
\end{definition}

It measures how much reactive power the network itself returns when its voltages rise, and it can be negative. The structure is that of the reverse action of tap changers on the lower branch of a PV curve \cite{vancutsem98}, here for a reactive set-point loop on the high side. For a region lumped into one bus at voltage $V$, joined through ties of reactance $X$ to a grid at voltage $E$ and angle $-\delta$, with line charging $Q_c = BV^2$, the reactive power demanded from the units is $Q(V) = (V^2 - VE\cos\delta)/X - BV^2$. As in $J_R$, the active power $VE\sin\delta/X$ on the ties is held, so $d\delta/dV = -\tan\delta/V$ and $dQ/dV = (2V - E/\cos\delta)/X - 2BV$. With $V\approx E$, $dQ/dV>0$ if and only if
\begin{equation}
Q_c < S_{\mathrm{sc}}\Bigl(\frac{V}{E} - \frac{1}{2\cos\delta}\Bigr) \approx \frac{S_{\mathrm{sc}}}{2}\,\bigl(1 - \tfrac12\delta^2\bigr),
\label{eq:rule}
\end{equation}
where $S_{\mathrm{sc}} = VE/X$ is the short-circuit power of the ties. The charging of the region must stay below about half the short-circuit power of its ties. A region of long lines with weak ties fails this at light load. Loading the ties lowers the threshold slightly, so an export cut does not act through this slope. It acts through the surplus: corridors unloaded below their natural load generate reactive power (Section~\ref{sec:mech}).

\subsection{Layer 1: Stability Inside the Band}

\begin{lemma}\label{lem:1}
The sensitivity $M_{\mathcal B} = \partial h/\partial v_{\mathcal B}$ of the banded units' reactive outputs to their references (in $\Delta v/v$ when symmetric) is the Schur complement $J_R(\mathcal P\cup\mathcal T_{\mathcal B})/J_N$, and $\operatorname{In} J_R(\mathcal P\cup\mathcal T_{\mathcal B}) = \operatorname{In} J_N + \operatorname{In} M_{\mathcal B}$ \cite{haynsworth}.
\end{lemma}

\begin{theorem}[in-band stability]\label{thm:1}
Let $J_N$ be positive definite, and let the reduced Jacobians be symmetric (lossless network, deviations in per unit of the bus voltage, $\Delta V/V$). The equilibrium of the banded units inside the band is locally exponentially stable if and only if
\begin{equation}
J_R(\mathcal P\cup\mathcal T_{\mathcal B}) = J_A[\overline{\mathcal T_{\mathcal C}}] \ \text{is positive definite,}
\label{eq:thm1}
\end{equation}
equivalently $M_{\mathcal B}$ is positive definite, for every choice of the gains $k_i>0$ in the reduced slow model. If the matrix in (\ref{eq:thm1}) has $n_-\ge 1$ negative eigenvalues, the equilibrium is unstable with $n_-$ unstable directions (a saddle when $n_- < |\mathcal B|$ and the matrix is nonsingular).
\end{theorem}

With losses, the equilibrium is stable for all gains if $M_{\mathcal B}+M_{\mathcal B}^{\top}$ is positive definite and unstable for all gains if $\det M_{\mathcal B}<0$. Within these two tests and the reduced slow model, the gains set how fast the equilibrium is approached or left, not whether. Outside them, the gains can matter. Units sharing a terminal bus are taken as one, and their sharing is not covered. In plain terms, a unit inside the band holds its reactive output and slowly moves its voltage reference to keep it there. When the network, seen from the banded units with the continuous units regulating, returns reactive power as its voltage rises, raising a reference raises the unit's output, and the loop pulls the reference back. When it does not, raising a reference lowers the output, and the loop pushes the reference further up.

\begin{corollary}[continuous control and in-band stability]\label{cor:1}
Under the hypotheses of Theorem~\ref{thm:1}: (a) Enlarging $\mathcal C$ cannot lower $\lambda_{\min}(J_A[\overline{\mathcal T_{\mathcal C}}])$ or add negative eigenvalues. (b) If $J_A$ is positive definite, every arrangement of bands is stable inside the band. (c) Let $J_A$ and $J_A[\overline{\mathcal T_{\mathcal C}}]$ be nonsingular. If $J_A$ has $n_-\ge1$ negative eigenvalues, the in-band equilibrium is stable if and only if the sensitivity block $(J_A^{-1})[\mathcal T_{\mathcal C}]$ of the continuous units has exactly $n_-$ negative eigenvalues. At least $n_-$ terminal buses of continuous units are needed, placed where they see the negative modes.
\end{corollary}

At a fixed operating point, more continuous voltage control cannot lower the in-band stability (a). Changing a unit's control mode can also move the operating point, and the result does not cover electromechanical oscillations. If the network itself returns reactive power as its voltage rises, any mix of banded and regulating units is stable inside the band (b). If it does not, the regulating units must be where the unstable directions are. Each direction needs at least one regulating unit that sees it, and capacity far from it does not count (c).

\begin{corollary}[minimum in-band slope]\label{cor:2}
Under the hypotheses of Theorem~\ref{thm:1}, if every banded unit is given a slope $s$ inside the band, $q^{\mathrm{ref}}_i = Q_{0,i} - s\,m_i(V_{t,i} - V_{t,i}^0)/V_{t,i}^0$ (deviations in per unit of the voltage, as in Theorem~\ref{thm:1}) with $m_i$ its rating and $D_m = \operatorname{diag}(m_i)$, the in-band equilibrium is locally exponentially stable if and only if $s > -\lambda_{\min}(D_m^{-1/2} M_{\mathcal B} D_m^{-1/2})$. With losses, the same bound with $(M_{\mathcal B}+M_{\mathcal B}^{\top})/2$ in place of $M_{\mathcal B}$ is sufficient for every choice of the gains, and not necessary in general.
\end{corollary}

In other words, a banded unit that keeps a small droop inside the band, instead of holding its output flat, adds the self-regulation the network lacks. A common slope restores stability when it exceeds the deficit of self-regulation seen by the banded units, per unit of their ratings. A slope equal to the deficit leaves a zero eigenvalue. A slope above it makes the band stable without changing the band itself.

\subsection{Layer 2: Trapping at the Edges}

When the in-band equilibrium is unstable, or the surplus pushes the voltage out of the band, the voltage reaches an edge, where the obligation $\phi_i$ takes over. Above the band, the slow loop reads $\dot v = F(v, w)$, with $w(t)\le W$ the exogenous surplus, and the relay voltages are $V_R(v, w)$, to be kept below the settings $\theta$.

\begin{theorem}[trapping]\label{thm:2}
Assume (C): $F(\cdot, w)$ is Lipschitz, with one constant for all $w\le W$, and quasimonotone (cooperative), $F$ is nondecreasing in $w$, and $V_R$ is nondecreasing in $v$ and in $w$. Let there be a reference vector $\bar v$, the references at which the obligation is delivered, such that (E) $F(\bar v, w)\le 0$ for every $w\le W$ and $V_R(\bar v, W) < \theta$, and (M) for a trajectory that enters the region above the band at time $t_0$, with the control voltages at $V_{\mathrm{hi}}$ and the relay voltages below $\theta$, the relay voltages stay below $\theta$ on the response interval $[t_0, t_0+T_r]$, at whose end the references satisfy $v\le\bar v$. Then the relay voltages stay below $\theta$ for all $t\ge t_0$ while the control voltages stay above the band. The theorem bounds each excursion above the band. It is not a global stability result.
\end{theorem}

In plain terms, once the voltage leaves the band, the units' obligation has to win against the surplus, and fast enough. Condition (E) asks that the obligation, delivered in full, absorbs the largest surplus the region can see, each unit weighted by how strongly it acts on the relay voltages. Condition (M) asks that the relay voltages stay below their settings while the units ramp to it. It is an assumption about the response interval, which the common-mode bound below makes checkable.
For one common mode with sensitivity $S\ge 0$, obligation $\Phi$, and a surplus of rate at most $\dot d_{\max}$ and largest step $\Delta W$, (E) and (M) follow from (C), delivery of $\Phi$ within $T_r$, $d\le\Phi$ for every admissible surplus $d$, and $\theta - V_R^{\mathrm{hi}} > S(\dot d_{\max}T_r + \Delta W)$, with $V_R^{\mathrm{hi}}$ the relay voltage when the control voltages reach $V_{\mathrm{hi}}$. A droop delivers $\Phi$ only at a standing offset above the edge, which the margin must also cover. The supplement proves this reduction by hand \cite[Cor.~5]{supp}. Whether the assumptions of Theorem~\ref{thm:2} hold on the Iberian model is a separate modeling question. Neither (E) nor (M) depends on what happens inside the band, so a band can be safe when Theorem~\ref{thm:1} fails, at the price of the voltage moving between its edges.

\subsection{Layer 3: The Protection Staircase}

If the trapping fails, the voltage reaches the relays. Each relay $r$ trips its plant when its voltage stays above a threshold $\theta_r$ for its delay, a trip removes the plant's absorption and active output, and a tripped plant does not reclose. With delays long against the settling of the network, the relay voltages after a set $\mathcal T$ of trips are a function $V(\mathcal T)$.

\begin{lemma}[monotone staircase]\label{lem:2}
If no trip lowers any relay voltage, the final set of trips is the least fixed point above the initial trips $\mathcal T_0$ of the monotone map $F(\mathcal T) = \mathcal T_0\cup\{r: V_r(\mathcal T)\ge\theta_r\}$, reached in at most $|\mathcal R|$ steps and independent of the order of trips \cite{granovetter78}.
\end{lemma}

Let the \emph{escape state} be the operating point of the check, with relay voltages $V^0$ and margins $\mu_r = \theta_r - V^0_r$, and let $\bar s_{rj}\ge 0$ bound the rise of relay voltage $r$ when plant $j$ trips, whatever has tripped before, while all relay voltages stay below a ceiling $V^c$.

\begin{theorem}[cascade certificate]\label{thm:3}
Let $\bar{\mathcal T}$ be the least fixed point above $\mathcal T_0$ of $\bar F(\mathcal T) = \mathcal T_0\cup\{r: \sum_{j\in\mathcal T}\bar s_{rj}\ge\mu_r\}$. If $V^0 + \sum_{j\in\bar{\mathcal T}}\bar s_{\cdot j}\le V^c$, the staircase that starts with $\mathcal T_0$ takes no plant outside $\bar{\mathcal T}$, in any order of trips.
\end{theorem}

The iteration is that of \cite[Prop.~1]{alalem25}. The theorem adds that the set bounds the actual trips, without an additive model, while the step bounds hold.

In other words, add to every relay voltage the largest rise that each tripped plant can cause, trip every relay that this pushes past its setting, and repeat until nothing more trips.

The theorem does not need the monotonicity of Lemma~\ref{lem:2}. It needs the relay settings and bounds on the steps over the configurations that the staircase reaches. With the network settling between trips, the certificate is quasi-static, and sensitivities provide a basis for these bounds, which must be verified over the operating range and the configurations. When the relay delays are short against the swing that follows a loss of active power, $\bar s_{rj}$ must bound the peak of the relay voltage within the delay, not its settled value, for every order and timing of the earlier trips. The certificate then holds under this stronger assumption. The runs of Section~\ref{sec:mech} illustrate the mechanism, and they do not verify such a bound. Let $\sigma_k$ bound the rise of any relay voltage after any $k$ trips, and $C(v) = |\{r\notin\mathcal T_0 : \mu_r\le v\}|$ count the relays outside $\mathcal T_0$ within $v$ of their settings.

\begin{corollary}[margin ladder]\label{cor:3}
If $C(\sigma_{|\mathcal T_0|+k})\le k$ and the step bounds hold up to $V^0 + \sigma_{|\mathcal T_0|+k}$, at most $|\mathcal T_0|+k$ plants trip. In particular, after a single first trip, the staircase stops at once if no other relay lies within the largest single step of its setting.
\end{corollary}

In plain terms, a cascade needs a ladder of relays close to their settings.

\begin{corollary}[spacing, not raising]\label{cor:4}
For one common mode, with the outside rise and the steps common to all relays, (a) if the outside rise grows continuously, settings whose margins above the escape voltage are separated by more than the largest rise from tripping any subset of the plants at one setting give isolated trips only, with the outside rise held fixed while a group trips, and (b) with constant nonnegative steps and the outside rise held from the first trip, raising every setting by the same amount leaves the set of trips after the first unchanged and only raises the voltage of the first trip.
\end{corollary}

Once the first trip occurs, under the common-mode and constant-step assumptions, the spacing of the settings determines whether the cascade propagates. This is a design result for one common mode. In a network where a trip moves the relay voltages by different amounts, raising the settings can change which plants follow. Raising them can still prevent the first trip. With delays, the outside rise during the delay must be added, and every setting stays bounded by equipment withstand, insulation coordination, and selectivity.

\subsection{The Network Equations on the High Side}

\begin{proposition}[no algebraic singularity on the high side]\label{prop:1}
Write $G_y = Y + D$, with $Y$ the passive part of the network block of the dynamic model and $D$ the voltage derivatives of the load and source currents. If $\sigma_{\min}(Y)\ge\sigma_0$ in every configuration the staircase reaches and $\|D\|_2<\sigma_0$ along the rise, $G_y$ stays nonsingular, and neither a singularity-induced bifurcation nor an impasse \cite{vsz95} can occur along it. For constant power loads and constant-current sources, $\|D\|_2$ falls as their bus voltages rise with their powers held, so it suffices that $\|D\|_2<\sigma_0$ at the start if every such bus voltage magnitude is nondecreasing along the excursion. Otherwise, $\|D\|_2<\sigma_0$ must hold uniformly throughout it. A regional overvoltage does not guarantee the first, notably across changes of topology and trips of generators. Converters whose currents depend on the voltage need their own bounds.
\end{proposition}

\begin{remark}
When the principal submatrix for the actual arrangement of the units, $J_A[\overline{\mathcal T_{\mathcal C}}]$ ($J_A$ itself when every unit is banded), has a negative eigenvalue and no zero eigenvalue, Theorem~\ref{thm:1} makes the in-band equilibrium unstable, a saddle when stable directions remain, not a saddle-node bifurcation. In the model, the equilibrium exists and is isolated, the load flow is regular, and along the simulated event no eigenvalue of $J_R$ was found to pass through zero (Table~\ref{tab:l1}), because the sign of the natural self-regulation is set by the network's charging and the units' control mode, not by the distance to a nose.
\end{remark}

\section{Model and Calibrated Case}\label{sec:model}

\subsection{The Synthetic Model}

The model of the Continental European synchronous area is built only from public, openly licensed data: the PyPSA-Eur network based on OpenStreetMap, completed for Turkey and North Africa, the JRC open power plants database, and the Global Energy Monitor trackers. It has 8,657 buses, 8,216 lines, 3,406 transformers, 1,196 synchronous machines, and 3,504 converter plants, with 58,623 dynamic states. Synchronous machines use GENROU and GENSAL models with exciters of IEEE Std~421.5. Converter plants use the generic REGCA1 and REECA1 models. Each of the 952 wind and solar plants of Iberia has a plant controller that sends active and reactive references to its inverters and holds the plant at its power factor of 12:24. The HVDC link INELFE is represented by its two converters with damping controls whose structure follows the report (Table~4-8) and whose gains are tuned in the model (assumption). All load flows, time runs, sensitivities, and modal analyses use PhaST, a general purpose transient stability program \cite{phast}.

\subsection{The Load Flow at 12:24}

The report gives the exchanges \cite[Figs.~2-55, 2-24, and 2-25a]{entsoe26}, the balance of each region \cite[Fig.~2-41]{entsoe26}, the reactive exchange with the distribution networks \cite[Fig.~4-84]{entsoe26}, and the short-circuit levels of the southern nodes (Table~4-26). It does not give the location of the units within each region. With a generation pattern taken from the plants' ratings, the model's angle from the south to France was too small for the wide angle that the report describes, around 80$^\circ$ from SS to the Spanish terminal of the HVDC link (p.~253), while its southern short-circuit levels matched the report's. Within each region's total, 3.3~GW of solar and wind output was therefore moved toward Andalusia (assumption). The fitted load flow has this angle at 75$^\circ$, short-circuit levels within 12\% of the report's at seven of its eight 400~kV substations and 23\% at the eighth (Table~4-26), and a reactive injection from the distribution networks of 1.45~Gvar, inside the report's 1.0 to 1.87~Gvar. Each Spanish load carries a gross reactive load that varies with the square of the voltage, sized to the report's slope of 30~Mvar per kV \cite[Fig.~4-84]{entsoe26}, and a held reactive source that sets the level.

\subsection{Dynamic Models of the Event}

The 107 Spanish synchronous units under P.O.~7.4 carry a slow plant controller that moves their voltage reference $v_{\mathrm{ref}}$,
\begin{equation}
\frac{dv_{\mathrm{ref}}}{dt} = \mathrm{clamp}\bigl(K_I\,(q_0 - K_D\,d(v_h) - q_e),\,\pm R_{\max}\bigr),
\label{eq:po74}
\end{equation}
where $d(v)$ is the excursion of the voltage $v_h$ at the unit's control point outside the band of 405 to 410~kV, counted from its excursion at 12:24, $q_e$ the unit's reactive output, and $q_0$ its output at 12:24. The control point is a 400~kV bus for 18 units, a 220~kV bus for 77, and the terminal for 12. At 220~kV, the model applies the same band in per unit, 222.75 to 225.5~kV (assumption), while the set points of the report are 225 to 230~kV (p.~91). Inside the band, the reference is constant. Outside it, the reference absorption grows with the slope $K_D$. The gains $K_D = 2.7$ ($2.25$ for pumped storage and embedded units), $K_I = 0.02$, and $R_{\max} = 0.005$~pu/s are assumptions chosen on the record, and they give the partial response that the report finds. Spanish and Portuguese loads draw active power as $V^{0.79}$, the equal mix of the report's load classes (Table~4-25). Distribution transformers carry tap changers, and embedded solar trips in stages from 1.02~pu for 5~s at its transmission node (assumption), standing for the inverter trips that the report relates to high transmission voltage (pp.~281--288). The 93 plants of the report's trip events 3 to 5 carry overvoltage relays. Granada's relay is represented by an equivalent stage of 236~kV at 220~kV, 1.0727~pu, for 1~s, fitted to the model. The generation changes of the report (aFRR, renewable set points, pumping, and the schedule change of 12:30) are applied as a schedule, and the aFRR of Spain and Portugal is represented by stand-ins fitted to the report's exchanges, with the ramps of 12:26 to 12:29 timed on the voltage record (assumption). A pump near SS, which has no reactive range under P.O.~7.4 in the load flow, regulates its voltage with an under-excitation limit of 30~Mvar. It stands for the local support near SS that the model's network lacks.

\subsection{Comparison with the Record}

\begin{figure*}[!t]
\centering
\includegraphics[width=0.95\textwidth]{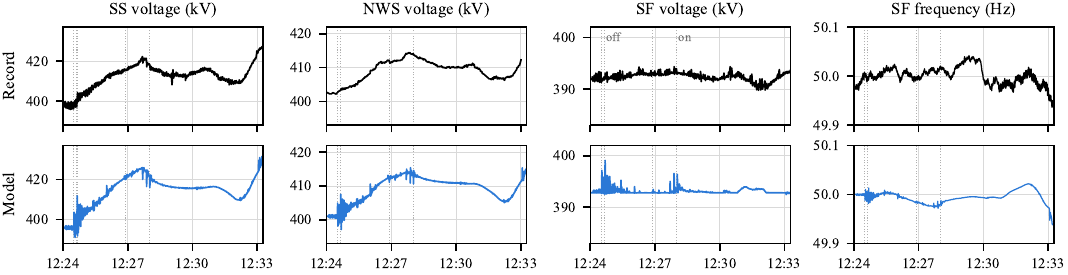}\vspace{-1.5mm}
\caption{Voltages at SS, NWS, and SF and frequency at SF, 12:24:00 to 12:33:16: record (top) and calibrated case (bottom). The records at SS and NWS are redrawn from Figs.~2-62 and 4-78 (SS) and Fig.~4-5 (NWS) of the final report \cite{entsoe26}. Dotted: reactor switchings.}
\label{fig:fit}
\end{figure*}

The calibrated case is one continuous simulation from 12:24:00. Table~\ref{tab:fit} and Fig.~\ref{fig:fit} compare it with the record. The root mean square error to the Granada trip is 3.1~kV at SS, 1.0~kV at NWS, and 1.2~kV at SF, and 0.7~kV at SS over the last minute. The angle from SS to the Spanish terminal of the HVDC link falls in the last minute before the trip from 75 to 65$^\circ$ in the model and from 75 to 64$^\circ$ in the report \cite[Fig.~3-13]{entsoe26}. The exchanges with France, Portugal, and Morocco follow the report's curves \cite[Figs.~2-55, 2-24, and 2-25a]{entsoe26} with root mean square errors of 198, 95, and 64~MW \cite[Fig.~5]{supp}. The response to the operators' switching is reproduced: the two reactors switched off at 12:24:30 and 12:24:39 raise SS by 9.9~kV in the model and 8.7~kV in the record, and the five reactors switched on from 12:26:54 lower it by 3.9 against 2.2~kV \cite[Fig.~2-62]{entsoe26}. The Granada relay trips at 12:33:03.6, 6~s after the record. The transformer tripped on a transient of a few milliseconds on one phase (p.~146), which a positive-sequence model cannot represent, so the relay is an equivalent stage whose setting of 1.0727~pu lies above the model's crest of 1.0718~pu near 12:27:45. The time of the first trip is thus calibrated, not predicted, and the result of the paper is the mechanism of the rise. At the recorded trip time, the model is 1.9~kV below the setting.

\begin{table}[!t]
\centering
\caption{Calibrated Case and Record (kV)}
\label{tab:fit}
\setlength{\tabcolsep}{2.2pt}\footnotesize
\begin{tabular}{@{}lcccccc@{}}
\toprule
 & \multicolumn{2}{c}{SS} & \multicolumn{2}{c}{NWS} & \multicolumn{2}{c}{SF} \\
\cmidrule(lr){2-3}\cmidrule(lr){4-5}\cmidrule(l){6-7}
Time & Mod. & Rec. & Mod. & Rec. & Mod. & Rec. \\
\midrule
12:25:00 & 404.4 & 403.7 & 403.9 & 404.0 & 393.0 & 392.1 \\
12:27:30 & 424.9 & 418.8 & 413.6 & 412.4 & 392.8 & 393.0 \\
12:32:00 & 410.1 & 409.2 & 406.1 & 406.7 & 393.5 & 390.3 \\
12:32:40 & 415.9 & 416.7 & 407.7 & 408.3 & 392.8 & 392.4 \\
12:32:57 & 422.1 & 422.1 & 410.8 & 410.9 & 392.8 & 392.9 \\
\midrule
RMS & \multicolumn{2}{c}{3.1} & \multicolumn{2}{c}{1.0} & \multicolumn{2}{c}{1.2} \\
\bottomrule
\end{tabular}

\vspace{2pt}
Records: SS \cite[Figs.~2-62 and 4-78]{entsoe26}, NWS \cite[Fig.~4-5]{entsoe26}, SF PMU data.
\end{table}

\section{The Mechanism}\label{sec:mech}

The explanation has three layers, which act as successive barriers: inside the band, at its edge, and beyond it in the protection. For each layer, this section evaluates the indicators of the test of Section~\ref{sec:theory} on the model, not all its sufficient conditions, and gives the evidence in the record and the report. The P.O.~7.4 loop (\ref{eq:po74}) is of the form (\ref{eq:loop}) with $\phi_i(x) = K_D m_i x$, $m_i$ the unit's rating, and the band and $Q_{0,i}$ taken from the state at 12:24.

\subsection{Layer 1: Negative Natural Self-Regulation and a Thin Margin}

\paragraph*{On the model}
In the model, at 12:24, the Spanish 400~kV network carried 13.5~Gvar of charging and the 220~kV network 3.7~Gvar at light flows. $J_A$ has one negative eigenvalue, $-0.11$~pu on a base of 100~MVA, with a mode spread over the whole Spanish network, and it stays between $-0.08$ and $-0.11$~pu at every instant from 12:24 to 12:32:50 (Table~\ref{tab:l1}). These come from the full lossy network, and the direct test is the slow loop in Table~\ref{tab:l1}. Seen from the units that held their output, the network operated on the lower side of its Q--V curve: in full load flows, raising the voltages of the 107 units together by 1\,\% lowers the reactive power they must supply by 221~Mvar at 12:32, while a single-bus Q--V curve at SS stays on the normal side \cite{supp}. The negative eigenvalue is robust in the model. In eleven perturbations of the loads, lines, solar output, reactors, and pump control at 12:24, one at a time, $J_A$ stays at $-0.10$ to $-0.15$~pu and $J_N$ at $+0.26$ to $+0.33$~pu \cite{supp}. Theorem~\ref{thm:1} applies to the units inside their band. With all 107 units inside it, the slow loop (\ref{eq:po74}) would grow at $+0.024$ to $+0.037$~s$^{-1}$, a doubling time of 19 to 29~s. Along the calibrated case, they never are. Their control-point voltages put 7 to 52 of them inside the band at the instants of Table~\ref{tab:l1}, and the others on the droop below or above it. With this actual split, the slow loop is stable, its slowest mode at $-0.005$ to $-0.029$~s$^{-1}$, a time constant of 35~s to 3.5~min. The linearization of the full dynamic model has no unstable slow mode at ten of twelve instants from 12:25:00 to 12:33:15. At 12:32:00, with the most units inside their band, the collective mode of the loop in the full model is at $+0.007$~s$^{-1}$, a doubling time of 1.7~min, too slow to explain the rise of the last minute on its own. It is about neutral at 12:32:30 and stable again by 12:32:50. The margin rests on the droop slope $K_D$, an assumption fitted to the record: with half the fitted slope, the actual split is unstable at six of the seven instants, at $+0.004$ to $+0.011$~s$^{-1}$. In a full run with half the slope, Granada trips at 12:25:40 and SS runs up to 451~kV, which the record rules out. In the model, the restoring contribution of the control loops thus came only from the droop of the units outside their band. The sign of the response inverts between the pictures: a cut of 100~MW of southern converter output raises SS by 0.6 to 1.0~kV with the units regulating and lowers it by 1.7 to 2.5~kV with the units holding their output. Moving the eight largest units, 6.4 of 20.9~GVA, to continuous control removes the negative eigenvalue ($+0.02$ to $+0.06$~pu), and five units bring it only to about zero.

\begin{table}[!t]
\centering
\caption{Layer~1 Along the Calibrated Case (Model)}
\label{tab:l1}
\setlength{\tabcolsep}{2.5pt}\footnotesize
\begin{tabular*}{\columnwidth}{@{\extracolsep{\fill}}lcccccc@{}}
\toprule
Time & \multicolumn{2}{c}{$\lambda_{\min}$ (pu)} & Units & \multicolumn{3}{c}{Slow loop, max Re (s$^{-1}$)} \\
\cmidrule(lr){2-3}\cmidrule(l){5-7}
 & $J_A$ & $J_N$ & in band & all in band & actual & half droop \\
\midrule
12:24:00 & $-0.11$ & 0.31 & 17 & $+0.037$ & $-0.017$ & $+0.010$ \\
12:26:00 & $-0.10$ & 0.34 & 30 & $+0.031$ & $-0.008$ & $+0.010$ \\
12:27:30 & $-0.08$ & 0.37 & 7 & $+0.025$ & $-0.029$ & $-0.002$ \\
12:29:00 & $-0.09$ & 0.36 & 20 & $+0.026$ & $-0.013$ & $+0.006$ \\
12:31:00 & $-0.09$ & 0.36 & 26 & $+0.026$ & $-0.005$ & $+0.010$ \\
12:32:00 & $-0.10$ & 0.34 & 52 & $+0.030$ & $-0.007$ & $+0.011$ \\
12:32:50 & $-0.08$ & 0.37 & 15 & $+0.024$ & $-0.014$ & $+0.004$ \\
\bottomrule
\end{tabular*}
\par\smallskip\parbox{\columnwidth}{\footnotesize $\lambda_{\min}$: smallest Iberian eigenvalue of $J_R$ (real part) \cite{gao92}, units holding their output ($J_A$) or regulating ($J_N$).}
\end{table}

\paragraph*{In the record and the report}
A system with no restoring force inside the band and a weak one outside it leaves two marks. First, a reactive step should keep acting long after the fast response of the exciters. In the record, the change at SS within 44~s of the two switchings that were followed by 44~s without another is 2.4 and 2.7 times their fast step: the Palos reactor switched off at 12:24:39 raised SS by 3.2~kV within 3~s and by 7.6~kV within 44~s \cite[Fig.~2-62]{entsoe26}. Second, the voltage should sit at an edge rather than inside the band. SS spent 393 of 537~s above 410~kV, the longest stretch 191~s \cite[Figs.~2-62 and 4-78]{entsoe26}. In the report, one unit took several minutes to follow its reactive reference (pp.~211--212).

\subsection{Layer 2: An Edge Too Weak and Too Slow}

\paragraph*{On the model}
Condition (E) of Theorem~\ref{thm:2} is evaluated with the obligation that the controls deliver, not the installed capability.
In the model, all synchronous units in Spain could have absorbed 5.7 to 7.2~Gvar more than they did at every instant, and the converter plants a further 1.5 to 1.6~Gvar at a power factor of 0.98. Weighted by the sensitivity of Granada's 400~kV voltage, this is 0.5 to 0.7~Gvar at Granada itself. The absorption that the droop asks for beyond the edge, at the voltage of the instant, is 0 to 62~Mvar weighted to Granada, less than one reactor, and zero whenever the voltage is inside the band. As SS rose by 9.7~kV from 12:32:00 to 12:32:50, the units absorbed 1,340~Mvar more, worth 116~Mvar at Granada.

\paragraph*{In the record and the report}
The report finds the southern units delivering about a third of their reference absorption at 12:32 and 12:33, and the remaining absorption in the south equal to three reactors of 150~Mvar \cite[Figs.~4-2 and 4-3, p.~216]{entsoe26}. The renewables at fixed inductive power factor absorbed less as they cut their output in the last minute (p.~223). The last minute's rise of 13~kV at SS \cite[Fig.~4-78]{entsoe26}, 22.6~kV per minute at Granada \cite[p.~225, Fig.~4-9]{entsoe26}, outran any response measured in minutes.

\subsection{Layer 3: Bunched Settings and a Protection Staircase}

\begin{figure}[!t]
\centering
\includegraphics[width=0.93\columnwidth]{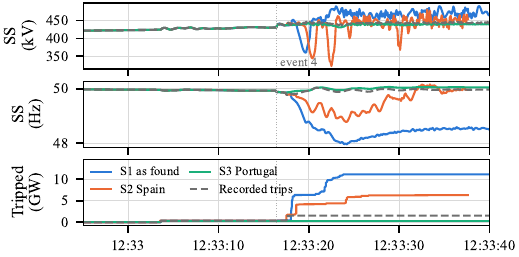}
\caption{The disturbance after the Granada trip with three sets of settings and with relays only on the recorded trips (model): SS voltage, SS frequency, and generation tripped. Dotted: event~4.}
\label{fig:cascade}
\end{figure}

\paragraph*{On the model}
The cascade runs cover the 517 converter and solar thermal plants south of 41$^\circ$N, 12.5~GW. Three of them at Granada keep the Granada relay, and the other 514 carry one overvoltage relay at the settings the report found (S1: 1.089~pu for 1.5~s at 400~kV, 1.10~pu for 1.5~s at 220~kV), at the Spanish requirement (S2: 1.10~pu at 400~kV and 1.15~pu at 220~kV, for 1~s), or at the Portuguese requirement (S3: 1.20~pu for 5~s). Event~4, whose cause is not known, is imposed at its recorded time. At the escape state, 12:33:15, the margins of the relays are 34, 79, and 137~mpu in the median for S1, S2, and S3. The static step of a single trip, from the network block with the machines held, is at most 7~mpu, and with it the certificate admits at most one trip. Event~4 raises the relay voltages by 11 to 51~mpu within 0.5~s, 25~mpu in the median, because the system swings after the loss of active power. With that rise as an estimated step, the first iteration of the certificate passes 190 relays under S1 and 31 under S2, so the certificate cannot exclude a cascade there. Under S3, it passes none, and none trips in the run. The runs agree (Table~\ref{tab:cascade}, Fig.~\ref{fig:cascade}). All impose the recorded pump shedding, Morocco line trips, and HVDC loss after 12:33:19.0. Under S1, 184 plants, 5.9~GW, trip together 1.5~s after event~4. Under S2, 82 plants, 3.8~GW, trip in two waves within 2.6~s of event~4. Under both, the model's Iberia then falls out of step with France, at 12:33:19 to 12:33:20. In the event, out-of-step relays opened the ties at 12:33:21.4. The model has none, so trips continue to the end of the runs. Event~4 raises SS by 10.1~kV at the peak in the model, against 5.0~kV in the record. With only part of it imposed, 424 or 316~MW, the peak is about 8~kV, 3.1 to 3.8~GW trips within 2.7~s under S1 and S2, and Iberia still falls out of step, by 12:33:21 \cite{supp}. The Spanish requirement thus does not prevent the loss of synchronism in the model. A step as small as the recorded one at SS was not run. The Portuguese requirement, under which nothing trips, prevents it. With relays only on the plants of the recorded trips, 1.2~GW trips and the model does not collapse (Fig.~\ref{fig:cascade}, dashed). A common shift of the settings found by $\pm0.005$~pu moves the time and the size of the cascade, not its outcome. A relay reset at 99\,\% does not prevent the loss of synchronism under S1, and one at 100\,\%, a limiting case, prevents it under S2 \cite{supp}.

\begin{table}[!t]
\centering
\caption{The Same Disturbance With Three Sets of Settings (Model)}
\label{tab:cascade}
\setlength{\tabcolsep}{2pt}\footnotesize
\begin{tabular*}{\columnwidth}{@{\extracolsep{\fill}}lccccc@{}}
\toprule
Settings & Median & Relays & \multicolumn{2}{c}{Tripped (GW)} & Lowest \\
\cmidrule(lr){4-5}
 & margin at & over setting & to sepa- & to the & frequency \\
 & escape (mpu) & by event~4 & ration & end & (Hz) \\
\midrule
S1, as found & 34 & 190 & 6.7 & 10.7 & 47.96 \\
S2, Spanish & 79 & 31 & 3.8 & 5.9$^{a}$ & 48.78 \\
S3, Portuguese & 137 & 0 & 0 & 0 & 49.85 \\
S1, $+0.005$~pu & -- & -- & 4.6 & 11.0 & 48.14 \\
S1, $-0.005$~pu & -- & -- & 7.6 & 8.4$^{a}$ & 47.36 \\
\bottomrule
\end{tabular*}
\par\smallskip\parbox{\columnwidth}{\footnotesize Tripped after event~4. Separation: 12:33:21.4, as recorded. $^{a}$To the end of convergence, 12:33:38 (S2) and 12:33:35 (S1, $-0.005$~pu).}
\end{table}

\paragraph*{In the record and the report}
The settings the report found lie within 0.011~pu of each other, a window of 4.4~kV at 400~kV. In the record, event~4 alone raised SS by 5.0~kV within 1~s, from 427.6 to 432.6~kV \cite[Fig.~4-78]{entsoe26}, more than that window. Within 2~s of event~4, about 0.9~GW of plants in Segovia, Seville, Badajoz, Huelva, and C\'aceres tripped (event~5), and the voltage reached 451.4~kV at 12:33:18 (p.~123).

\section{No Evidence of a Saddle Node, a Limit-Induced Bifurcation, or a Singularity in the Model}\label{sec:nosaddle}

A saddle-node bifurcation of the load flow would show as an eigenvalue of the reduced Jacobian moving to zero and the operating point reaching the nose of a Q--V curve. A singularity of the algebraic equations of the dynamic model would show as the network block $G_y$ of the Jacobian becoming singular, and, for an equilibrium crossing it, as an eigenvalue of the reduced model passing through infinity \cite{vsz95}.

\begin{figure}[!t]
\centering
\includegraphics[width=0.93\columnwidth]{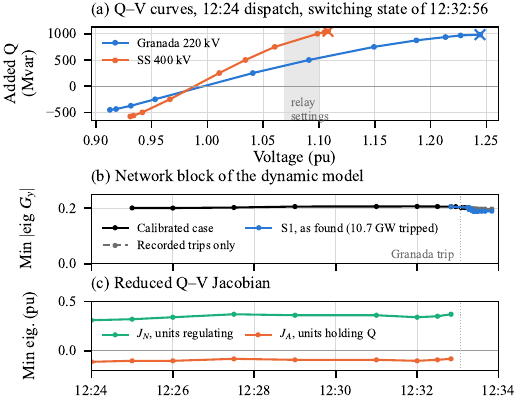}
\caption{Distance to a saddle node and to a singularity (model). (a) Q--V curves at Granada 220~kV and SS. Shaded: relay settings. $\times$: last load flow solution. (b) Smallest Iberian eigenvalue magnitude of $G_y$. (c) Smallest Iberian eigenvalue of $J_N$ and $J_A$.}
\label{fig:qv}
\end{figure}

\paragraph*{No evidence of a saddle node}
In the model, with the units regulating, the smallest Iberian eigenvalue of $J_R$ is 0.31 to 0.37~pu through the event and does not approach zero (Table~\ref{tab:l1}). With the units holding their output, it is negative from the first instant and never crosses zero, so the simulations show no bifurcation of the load flow. A unit at its limit holds its output, so the picture with the units holding also covers exhausted reserves, and it gives a saddle, not a saddle node. The model's operating point is also far from the noses of the Q--V curves (Fig.~\ref{fig:qv}). On the overvoltage side, the load flow solves for up to about 1,000~Mvar of added capacitive injection at Granada 220~kV and at SS, against tens of Mvar in the last minute.

\paragraph*{No evidence of a limit-induced bifurcation}
A limit-induced bifurcation \cite{costas26} would show as an eigenvalue changing sign when a unit reaches a reactive limit. The only modeled unit that reaches one, a pump 28~km from SS, moves the smallest eigenvalue of $J_A$ by $-0.007$ to $-0.008$~pu when held at its limit, away from zero, and the smallest Iberian eigenvalue of $J_N$ stays above 0.29~pu. Neither changes sign. The slow mode of the full model does cross zero near 12:32:00, when the most units are inside the band. This is a change of control mode at the edge of the band, not at a reactive limit, and the mode is too slow to explain the last minute alone.

\paragraph*{No evidence of a singularity}
The model is linearized at 106 instants, 12 of the calibrated case from 12:25:00 and 94 of four cascade runs to 12:33:50, through 10.7~GW of trips. The determinant of $G_y$ keeps its sign at every instant. These are checks at sampled instants, not a proof, and the sufficient condition of Proposition~\ref{prop:1} was not evaluated. The smallest Iberian eigenvalue magnitude of $G_y$ falls by at most 9\% through the trips (Fig.~\ref{fig:qv}), and its smallest Iberian singular value stays at 0.171 to 0.185 (0.143 overall, outside Iberia), also around reactor switchings and trips. The eigenvalues of the reduced model found nearest $\pm300$~s$^{-1}$ stay between $-139$ and $+12$~s$^{-1}$, and none runs out to infinity.

\paragraph*{What moved the voltage}
In the model, the fast changes after 12:33:16 were finite steps caused by discrete trips, each enlarged within the relay delay by the swing that followed the loss of active power, and made nearly simultaneous because many plants had nearly the same threshold and delay. The margin that was used up was the margin of the protection settings above the operating voltage, and what used it up was the surplus, against which only the weak droop of the units outside their band pushed back. In the model, under the studied operating conditions, the reduced-Jacobian eigenvalue, the line indices ($L_{mn}$ and FVSI at most 0.10), and the Q--V margins give no effective warning before the first trip.

\section{What-If Studies}\label{sec:whatif}

\begin{figure*}[!t]
\centering
\includegraphics[width=0.95\textwidth]{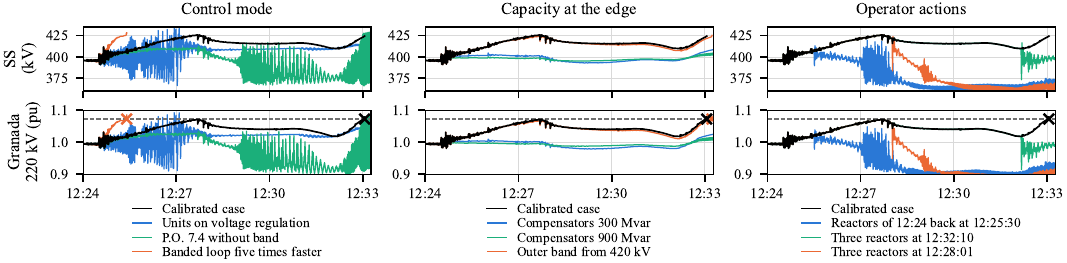}\vspace{-1.5mm}
\caption{What-if studies (model): SS voltage (top) and Granada 220~kV voltage (bottom). $\times$: Granada trip. Dashed: relay setting.}
\label{fig:whatif}
\end{figure*}

Each study changes one element of the calibrated case. All are full runs from 12:24, read up to 12:33:16, before event~4. The equivalent Granada relay leaves little margin, so the highest Granada voltage measures how much a study helps. Table~\ref{tab:whatif} gives the results, and Fig.~\ref{fig:whatif} shows nine of them.

\begin{table}[!t]
\centering
\caption{What-If Studies (Model)}
\label{tab:whatif}
\setlength{\tabcolsep}{2pt}\footnotesize
\begin{tabular*}{\columnwidth}{@{\extracolsep{\fill}}L{3.85cm}ccl@{}}
\toprule
Study & SS 12:32:56 & Gr.~220 & Granada \\
 & (kV) & max (pu) & trip \\
\midrule
Calibrated case & 421.8 & 1.072 & 12:33:03.6 \\
\multicolumn{4}{@{}l}{\emph{Layer 1, inside the band}} \\
Banded loop five times faster & -- & 1.085 & 12:25:24.1 \\
P.O.~7.4 without band & 393.5 & 1.035 & none; swing \\
\multicolumn{4}{@{}l}{\emph{Layer 2, at the edge}} \\
Units on voltage regulation & 414.3 & 1.093 & none; swing \\
Full compliance, slope 5 & 408.9 & 1.069 & none; swing \\
Full compliance, slope 10 & -- & 1.109 & 12:25:06.6 \\
Compensators 300~Mvar & 405.5 & 1.015 & none \\
Compensators 900~Mvar & 402.3 & 1.009 & none \\
Outer band from 425~kV & 421.0 & 1.071 & 2~s later \\
Outer band from 420~kV & 419.6 & 1.069 & 10~s later \\
Outer band from 415~kV & 417.2 & 1.065 & none \\
\multicolumn{4}{@{}l}{\emph{Operator actions}} \\
12:24 reactors back at 12:25:30 & 368.0 & 1.049 & none \\
Three reactors at 12:32:10 & 398.1 & 1.024 & none \\
Three reactors at 12:28:01 & 365.2 & 1.053 & none \\
Four lines open from 12:28:01 & 387.3 & 1.060 & none \\
\multicolumn{4}{@{}l}{\emph{Layer 3, the first relay}} \\
Granada relay delay 5~s & 421.8 & 1.072 & 4~s later \\
\bottomrule
\end{tabular*}
\par\smallskip\parbox{\columnwidth}{\footnotesize SS: 5~s mean. Gr.~220 max: highest Granada 220~kV voltage before the trip or 12:32:50; for the operator actions, after the action. On voltage regulation, 0.76~GW trips at 12:26:56.}
\end{table}

\begin{figure}[!t]
\centering
\includegraphics[width=0.93\columnwidth]{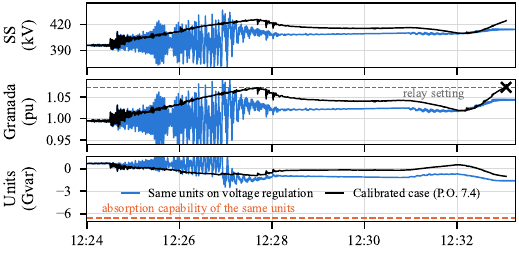}
\caption{The 107 units under P.O.~7.4 (calibrated case) and on voltage regulation (model): SS and Granada 220~kV voltages, and their total reactive output (negative: absorbed) against their capability. $\times$: Granada trip.}
\label{fig:avr}
\end{figure}

\paragraph*{Control mode, not capability}
On plain voltage regulation, the same Spanish units prevent the Granada trip in the model, but not cleanly (Fig.~\ref{fig:avr}). A swing near 0.42~Hz grows to 70~kV peak to peak at SS by 12:27, carries Granada above its setting for up to 0.7~s, short of the relay's 1.0~s, and then dies out, and SS is 414~kV at 12:32:56. The report lists power system stabilizers in Spain on only eight combined cycle units and one pumped storage plant \cite[Table~2-5]{entsoe26}, and no others are added here. In the model, voltage regulation holds the average voltage, but it needs enough damping. The capability was there in Spain but thin in the south. The absorption limits of the 107 units add up to 6.5~Gvar, the six in the south had 0.49~Gvar left at 12:32 \cite{supp}, and in the report the southern units absorbed 74 of the 220~Mvar required \cite[Fig.~4-2]{entsoe26}. In the calibrated case, the 107 units absorbed at most 1.0~Gvar, just before the trip, because inside the band P.O.~7.4 neither used their capability nor required it. In this study, which is not what happened on the day, the units absorb almost nothing until the swing trips 0.76~GW at 12:26:56, including all the plants of event~4. Spain then exports less, the voltage rises, and they absorb up to 1.6~Gvar, a quarter of their capability. The slow rise in the model was a matter of control mode, not of capability. With only 3 to 27 units on regulation, SS swings by about 40~kV in all six runs, unlike the record \cite{supp}. A faster banded loop does the opposite. With five times the gain and four times the ramp, Granada trips at 12:25:24. Full compliance with the droop at a slope of 10 carries Granada over its setting at 12:25:07 by the loop's own swing. At a slope of 5, Granada does not trip, with swings of up to 59~kV at SS \cite{supp}.

\paragraph*{Capacity at the edge, not speed}
Compensators of 300~Mvar or more in voltage control, in three parts at SS, Granada, and Guadame, prevent the trip and hold SS within 393 to 409~kV, without a lasting swing up to the largest size studied, 900~Mvar. An outer band with a response within seconds delays the trip by 2 to 10~s from 425 and 420~kV and past event~4 from 415~kV. It acts late, on units with little margin seen from Granada.

\paragraph*{Operator actions}
Switching back the two reactors of 12:24 at 12:25:30, with the line closings and later reactor connections kept, removes the trip, but the five reactors connected from 12:26:54 then take SS from 397 to 365~kV by 12:29, with a swing of up to 57~kV peak to peak (Fig.~\ref{fig:whatif}). Reopening the four lines from 12:28:01 instead leaves 32~kV at 0.7~Hz \cite{supp}. So, in the model, the actions against the oscillations and against the voltage pulled in opposite directions. Three reactors at 12:32:10 would still have prevented the first trip, but SS swings by 43~kV in the first seconds. Every operator action in the studies that brought the voltage down excited a swing of 26 to 57~kV peak to peak, and in four of the nine operator-action studies of the supplement it was still at 13 to 32~kV at 12:33:05 \cite{supp}. In the model, the swing modes are weakly or negatively damped while the voltage is low, so lowering the voltage also needs damping. Corrective actions must be sized to the margin, staged with a voltage check, and checked for damping. The report's quasi-static simulations from the 12:25 snapshot, also presented in \cite[slides~8--11]{chiaramello26}, point to the same levers. Without the lines closed against the oscillations, SS stays below 390~kV \cite[Fig.~4-111]{entsoe26}, and one 150~Mvar reactor connected just before the Granada trip keeps SS at 411 to 415~kV until 12:33:16 \cite[Fig.~4-113]{entsoe26}.

\begin{table}[!t]
\caption{Fitted Assumptions Changed One at a Time (Full Runs)}\label{tab:robustshort}
\centering\footnotesize\setlength{\tabcolsep}{4pt}\begin{tabular}{lrc}
\hline
Assumption change & Fit SS (kV) & Granada trip \\
\hline
None (calibrated) & 3.1 & 12:33:03.6 \\
Droop slope $-20$\,\% & 30.2 & 12:26:16.2 \\
Droop slope $+20$\,\% & 18.7 & none; swing \\
Pump near SS on P.O.\,7.4 & 25.2 & 12:27:13.6 \\
Reactors $+300$\,Mvar & 27.1 & 12:26:17.5; swing \\
Reactors $-300$\,Mvar & 15.0$^{a}$ & 12:25:40.2 \\
1\,GW back to the center & 27.6 & 12:26:02.2 \\
No aFRR stand-ins & 26.9 & none; swing \\
Granada relay 1.080\,pu & 3.1 & 12:33:13.5 \\
\hline
\end{tabular}
\par\smallskip{\footnotesize None: no Granada trip before event~4 at 12:33:16. $^{a}$To 12:26:10, where the run stops converging.}
\end{table}

\paragraph*{The fitted assumptions}
Table~\ref{tab:robustshort} changes one fitted assumption at a time in a full run of the event. In every case, the natural self-regulation stays negative. The slow loop with the actual split stays stable, except at some instants with the weaker droop, at up to $+0.004$~s$^{-1}$, and without the aFRR stand-ins, at up to $+0.017$~s$^{-1}$. A weaker droop, the pump not regulating, fewer reactors, or generation moved north brings the trip to between 12:25:40 and 12:27:14. With 300~Mvar more reactors, the lower voltage weakens the damping, and a 0.4~Hz swing of up to 82~kV at SS trips Granada at 12:26:17. With the stronger droop, or without the aFRR stand-ins, Granada does not trip, with swings of about 50~kV. Each change but the Granada setting worsens the fit at SS, from 3.1 to between 15 and 30~kV RMS. A higher Granada setting only delays the trip.

\section{Discussion}\label{sec:disc}

The three layers give three checks that an operator can make at any operating point. The first is the sign of the natural self-regulation, the smallest eigenvalue of $J_A$ from the state estimator (symmetric approximation, or the lossy tests after Theorem~\ref{thm:1}), which, in the model, was negative from 12:24 on and would have shown that only the droop outside the band held the voltage. The second is the weighted dynamic margin at the critical buses against the credible surplus, in Mvar that the controls deliver within a minute. The third is the spacing of the protection settings against the dynamic step of a trip, from the compliance records and bounds on the steps. The revised P.O.~7.4 of 2025 \cite{po74rev25} replaces the step obligation by a $Q$--$U$ characteristic outside a band with no requirement inside it, which strengthens the second layer but leaves the first as it was unless its voluntary set-point mode is widely used. The European requirements for generators \cite{rfg} allow wide ranges of overvoltage settings, and the third check shows why their spacing, not only their level, matters.

The broader implication is that compliance with individual voltage-control and ride-through requirements does not, by itself, guarantee adequate system-level voltage resilience. The collective response of resources within and outside voltage-control bands, the dynamic margin available at critical buses, and the coordination of protection settings must be assessed together. As inverter-based resources become a larger share of generation, these system-level properties deserve explicit attention in grid-code design and operational security assessment.
The model has limits, which the supplement states in full. Its network, unit data, and controls are reconstructed from public sources and fitted to the record. The case is calibrated on the record and checked against it, not identified uniquely, and other combinations of the fitted values may fit as well. In the cascade runs, event~4 is imposed, one setting per voltage level stands for the settings of hundreds of plants, ten more plants totaling 201~MW are left out, and the ties to France do not open. The runs show a mechanism consistent with the recorded cascade, not a reproduction of each trip. The sign of the natural self-regulation is robust to the perturbations of Section~\ref{sec:mech}, while the stability of the slow loop rests on the fitted droop slope and is a thin margin in the model, not a fact about the day.

\section{Conclusions}\label{sec:concl}

On a synthetic model calibrated to the voltages of April 28, 2025, the simulated Iberian overvoltage collapse shows a three-layer mechanism consistent with the record. In the model, the natural self-regulation of the lightly loaded network was negative, and the units inside the band of P.O.~7.4 held their output, so the only restoring contribution of the modeled control loops was the droop of the units outside their band. At the edge, the modeled units absorbed 1.3~Gvar more in the last minute, only 0.12~Gvar seen from Granada, and did not stop the rise. Beyond the edge, in the cascade runs, settings bunched within 0.011~pu let the rise after event~4 carry many relays over their settings together. These are findings in the model, which may not reflect in every respect what actually happened. Along the simulated trajectory, the model shows no evidence of a saddle-node bifurcation, a limit-induced bifurcation, or a singularity of the network equations. In the model, the collapse was a staircase of protection operations driven by the fast transients after the trips. The three checks of Section~\ref{sec:disc} can be made online and would give operators a measure of each barrier.

\vspace{-1mm}
\section*{Acknowledgment}
The PMU data used in this paper was provided by RTE France. The author thanks Gilles Torresan of RTE for his helpful comments on this paper. Claude AI and ChatGPT were used in drafting and editing the paper, in assembling the synthetic model, in writing the scripts for the simulations, and in developing and checking the proofs. The author reviewed and verified all content and takes full responsibility for it. The author is a developer of PhaST, which is used for the simulations and modal analysis.


\begin{thebibliography}{10}
\providecommand{\url}[1]{#1}
\csname url@samestyle\endcsname
\providecommand{\newblock}{\relax}
\providecommand{\bibinfo}[2]{#2}
\providecommand{\BIBentrySTDinterwordspacing}{\spaceskip=0pt\relax}
\providecommand{\BIBentryALTinterwordstretchfactor}{4}
\providecommand{\BIBentryALTinterwordspacing}{\spaceskip=\fontdimen2\font plus
\BIBentryALTinterwordstretchfactor\fontdimen3\font minus
  \fontdimen4\font\relax}
\providecommand{\BIBforeignlanguage}[2]{{%
\expandafter\ifx\csname l@#1\endcsname\relax
\typeout{** WARNING: IEEEtran.bst: No hyphenation pattern has been}%
\typeout{** loaded for the language `#1'. Using the pattern for}%
\typeout{** the default language instead.}%
\else
\language=\csname l@#1\endcsname
\fi
#2}}
\providecommand{\BIBdecl}{\relax}
\BIBdecl

\bibitem{entsoe26}
ICS Investigation Expert Panel, ``Grid incident in Spain and Portugal on 28
  April 2025: Final report,'' ENTSO-E, Belgium, Mar. 20, 2026.

\bibitem{ree25}
Red El\'ectrica, ``Blackout in the Spanish peninsular electrical system the
  28th of April 2025,'' Jun. 18, 2025.

\bibitem{alalem25}
A. Alalem Albustami and A. F. Taha, ``The Iberian blackout: A black swan or a
  gray rhino? A protection-aware dynamic voltage security assessment,''
  \emph{Appl. Energy}, vol. 427, Art. no. 129216, 2027.

\bibitem{bialek26}
J. W. Bialek, ``The 2025 Iberian blackout: Will there be more?'' \emph{Current
  Sustainable/Renewable Energy Reports}, vol. 13, no. 1, art. 15, 2026.

\bibitem{rouco26}
L. Rouco, F. M. Echavarren, and E. Lobato, ``The overvoltage-driven blackout of
  the Iberian Peninsula on 28th April 2025,'' \emph{Sustain. Energy Grids
  Netw.}, vol. 45, Art. no. 102125, 2026.

\bibitem{vournas26r}
C. Vournas and T. Van Cutsem, ``A review of overvoltage instability
  mechanisms,'' \emph{Sustain. Energy Grids Netw.}, vol. 47, Art. no. 102475,
  2026.

\bibitem{osc26}
V. Venkatasubramanian, ``The 2025 Iberian blackout: Mechanisms of the
  oscillation episodes,'' submitted to \emph{IEEE Trans. Power Syst.}, 2026.

\bibitem{taylor94}
C. W. Taylor, \emph{Power System Voltage Stability}. McGraw-Hill, 1994.

\bibitem{vancutsem98}
T. Van Cutsem and C. Vournas, \emph{Voltage Stability of Electric Power
  Systems}. Boston, MA, USA: Kluwer, 1998.

\bibitem{kundur04}
P. Kundur \emph{et al.}, ``Definition and classification of power system
  stability,'' \emph{IEEE Trans. Power Syst.}, vol. 19, no. 3, pp. 1387--1401,
  Aug. 2004.

\bibitem{hatzi21}
N. Hatziargyriou \emph{et al.}, ``Definition and classification of power system
  stability: Revisited and extended,'' \emph{IEEE Trans. Power Syst.}, vol. 36,
  no. 4, pp. 3271--3281, Jul. 2021.

\bibitem{dobson89}
I. Dobson and H.-D. Chiang, ``Towards a theory of voltage collapse in electric
  power systems,'' \emph{Syst. Control Lett.}, vol. 13, no. 3, pp. 253--262,
  Sep. 1989.

\bibitem{canizares93}
C. A. Ca\~nizares and F. L. Alvarado, ``Point of collapse and continuation
  methods for large AC/DC systems,'' \emph{IEEE Trans. Power Syst.}, vol. 8,
  no. 1, pp. 1--8, Feb. 1993.

\bibitem{gao92}
B. Gao, G. K. Morison, and P. Kundur, ``Voltage stability evaluation using
  modal analysis,'' \emph{IEEE Trans. Power Syst.}, vol. 7, no. 4, pp.
  1529--1542, Nov. 1992.

\bibitem{vsz92}
V. Venkatasubramanian, H. Sch\"attler, and J. Zaborszky, ``Voltage dynamics:
  Study of a generator with voltage control, transmission, and matched MW
  load,'' \emph{IEEE Trans. Autom. Control}, vol. 37, no. 11, pp. 1717--1733,
  Nov. 1992.

\bibitem{vsz95}
V. Venkatasubramanian, H. Sch\"attler, and J. Zaborszky, ``Local bifurcations
  and feasibility regions in differential-algebraic systems,'' \emph{IEEE
  Trans. Autom. Control}, vol. 40, no. 12, pp. 1992--2013, Dec. 1995.

\bibitem{costas26}
C. Vournas and T. Van Cutsem, ``On overvoltage instability,'' \emph{Electr.
  Power Syst. Res.}, vol. 262, Art. no. 113589, 2027.

\bibitem{supp}
V. Venkatasubramanian, ``Mechanism of the April 28, 2025 Iberian overvoltage
  collapse,'' supplement, included in this arXiv posting, Dec. 2026.

\bibitem{po74}
Red El\'ectrica de Espa\~na, ``P.O.~7.4: Servicio complementario de control de
  tensi\'on de la red de transporte,'' Operating Procedure, Resoluci\'on de 10
  de marzo de 2000, BOE no. 67, Mar. 18, 2000.

\bibitem{haynsworth}
E. V. Haynsworth, ``Determination of the inertia of a partitioned Hermitian
  matrix,'' \emph{Linear Algebra Appl.}, vol. 1, no. 1, pp. 73--81, 1968.

\bibitem{granovetter78}
M. Granovetter, ``Threshold models of collective behavior,'' \emph{Amer. J.
  Sociol.}, vol. 83, no. 6, pp. 1420--1443, 1978.

\bibitem{phast}
Phasor Informatics, ``PhaST: A general purpose transient stability program,''
  technical documentation, 2026.

\bibitem{chiaramello26}
M. Chiaramello, ``Simulation and analysis of the 2025 Iberian blackout: The
  French TSO perspective,'' presented at the IEEE PES General Meeting,
  Montreal, Canada, July 2026.

\bibitem{po74rev25}
CNMC, Resoluci\'on de 12 de junio de 2025 por la que se modifican los
  procedimientos de operaci\'on 3.1, 3.6, 7.4, 9.1 y 14.4 para el desarrollo de
  un servicio de control de tensi\'on (DCOOR/DE/005/24), BOE no. 153, Jun. 26,
  2025.

\bibitem{rfg}
European Commission, ``Commission Regulation (EU) 2016/631 of 14 April 2016
  establishing a network code on requirements for grid connection of
  generators,'' \emph{Off. J. Eur. Union}, L 112, Apr. 27, 2016.

\end{thebibliography}
\end{document}


\title{Mechanism of the April 28, 2025 Iberian Overvoltage Collapse: Supplement. \\ Proofs, Model, and Simulations}
\author{Vaithianathan~``Mani''~Venkatasubramanian,~\IEEEmembership{Fellow,~IEEE}\thanks{V.~Venkatasubramanian is with the School of Electrical Engineering and Computer Science, Washington State University, Pullman, WA 99164 USA, and with Phasor Informatics LLC. Supplement to the paper ``Mechanism of the April 28, 2025 Iberian Overvoltage Collapse.''}}
\maketitle

\begin{abstract}
This supplement supports the paper of the same title. Part~A gives the theory of banded voltage control in full: the natural self-regulation, the stability of the equilibrium inside the band (Theorem~1 and its corollaries), the trapping condition at the edges (Theorem~2), the cascade certificate for the protection staircase (Theorem~3 and its corollaries), the absence of an algebraic singularity on the high side (Proposition~1), a test system, and the proofs. Part~B gives the analysis of the Iberian event on the synthetic model in full: the event in the report, the model and its calibrated case with every element and its source, the reactive balance of the rise, the three layers along the event, the reactive margins, the cascade with three sets of settings, the tests for a saddle node, a limit-induced bifurcation, and a singularity, all what-if studies, with the oscillations that the operator actions excite, and the predictive indices. Appendix~A gives the proofs. All analyses are on the calibrated case of the synthetic model. Its findings are findings in the model, which may not reflect in every respect what actually happened.
\end{abstract}

\begin{center}\large\bfseries Part A: Theory of Banded Voltage Control\end{center}

\section{Banded Voltage Control: Model and Results}\label{sec:theory}

\subsection{The Class of Systems}

Consider a transmission network with buses $\mathcal N$, of which the buses of the external grid hold their voltage, and a set $\mathcal G$ of synchronous units in a region of interest. Each unit $i$ has an exciter that regulates its terminal voltage $V_{t,i}$ to a reference $v_i$. The other injections of the region are converter plants at a fixed power factor and loads. The units are of two kinds.
\begin{itemize}
\item Units $i\in\mathcal C$ are under continuous voltage control. Their reference $v_i$ is fixed, or follows a schedule, so their terminal bus behaves as a PV bus on the time scale of interest.
\item Units $i\in\mathcal B$ are under banded reactive control. A slow outer loop moves the reference toward a reactive power target,
\begin{equation}
\dot v_i = k_i\bigl(q_i^{\mathrm{ref}}(V_{c,i}) - Q_i\bigr), \qquad k_i>0,
\label{eq:loop}
\end{equation}
where $V_{c,i}$ is the voltage at the unit's control point, $Q_i$ its reactive output, and
\begin{equation}
q_i^{\mathrm{ref}}(V) =
\begin{cases}
Q_{0,i}, & V_{\mathrm{lo}} \le V \le V_{\mathrm{hi}},\\
Q_{0,i} - \phi_i(V - V_{\mathrm{hi}}), & V > V_{\mathrm{hi}},\\
Q_{0,i} + \phi_i(V_{\mathrm{lo}} - V), & V < V_{\mathrm{lo}}.
\end{cases}
\label{eq:band}
\end{equation}
\end{itemize}
Inside the band, the unit holds its reactive output $Q_{0,i}$, the value it had when it entered the band. Outside the band, the obligation $\phi_i\ge 0$ is nondecreasing and bounded by the unit's capability. A step of a fixed share of the rating, as in the Spanish procedure of 2000, and a linear droop, as in the European requirements, are both of this form. Part~B represents the step of 2000 by a droop. A droop meets the regularity condition of Theorem~2 when its slope is below the limit at which the loop stops being cooperative. A step does not meet it.

We assume time scale separation. For frozen references, the exciters, the machines, and the network settle to a unique equilibrium, exponentially and much faster than (\ref{eq:loop}). The slow dynamics then act on the references $v_{\mathcal B}$ through the reactive outputs of the banded units on this equilibrium, $Q_{\mathcal B} = h(v_{\mathcal B}, w)$, where $w$ collects the exogenous inputs: schedules, switching, and the output of the converter plants.

\subsection{Natural Self-Regulation}

Let $J$ be the load flow Jacobian of the region, and let $J_R(\mathcal S)$ denote the reduced $Q$--$V$ Jacobian over a set $\mathcal S$ of buses whose voltage magnitudes are free: the active power equations and all angles are eliminated, and the buses not in $\mathcal S$ (the external grid and the units under voltage control) hold their voltage magnitudes. We write
\begin{itemize}
\item $\mathcal P$ for the load and converter buses of the region,
\item $\mathcal T_{\mathcal B}$ and $\mathcal T_{\mathcal C}$ for the terminal buses of the banded and the continuous units,
\item $J_N = J_R(\mathcal P)$, the nominal picture, with every unit on voltage control,
\item $J_A = J_R(\mathcal P\cup\mathcal T_{\mathcal B}\cup\mathcal T_{\mathcal C})$, the set-point picture, with every unit holding its reactive output.
\end{itemize}
Fixing the voltage magnitude of a bus removes its row and column from the $Q$--$V$ block of the load flow Jacobian before the angles are eliminated. Because the angles are eliminated in the same way in both cases, $J_R(\mathcal S)$ is the principal submatrix of $J_A$ on $\mathcal S$.

\textbf{Definition.} For a lossless network, with the voltage deviations in per unit so that $J_A$ is symmetric, the natural self-regulation of the region is $\lambda_{\min}(J_A)$, the smallest eigenvalue of the reduced Jacobian with every unit holding its reactive output. It measures how much reactive power the network itself returns when its voltages rise, and it can be negative. The structure is that of the reverse action of tap changers on the lower branch of a PV curve \cite{vu92,vancutsem98}, here for a reactive set-point loop on the high side. For a region held only through ties of reactance $X$ to a grid at voltage $E$, with net shunt susceptance $B$ and the active power on the ties held, its common-mode value is about $2V(1/X - B) - E/(X\cos\delta)$, which is negative when the charging of a lightly loaded network outweighs the strength of its ties. With losses, $J_A$ is not symmetric and its eigenvalues need not be real, so the definition is restricted to the symmetric case, and the general case uses the lossy tests of Theorem~1 on $M_{\mathcal B}$ and its symmetric part (Appendix).

\emph{Example (one region on its ties).} Lump a region into one bus at voltage $V$, joined through ties of reactance $X$ to a grid at voltage $E$ and angle $-\delta$, with line charging $Q_c = BV^2$. The reactive power the network demands from the units at the bus is $Q(V) = (V^2 - VE\cos\delta)/X - BV^2$. The reduced Jacobian $J_R$ eliminates the angle with the active power $P = VE\sin\delta/X$ held, so $d\delta/dV = -\tan\delta/V$ and
\begin{equation}
\frac{dQ}{dV} = \frac{2V - E/\cos\delta}{X} - 2BV .
\label{eq:example}
\end{equation}
At a fixed angle, the derivative would be $(2V - E\cos\delta)/X - 2BV$, which is not the one that $J_R$ contains. With $V \approx E$, the natural self-regulation is positive if and only if
\begin{equation}
Q_c < S_{\mathrm{sc}}\Bigl(\frac{V}{E} - \frac{1}{2\cos\delta}\Bigr) \approx \frac{S_{\mathrm{sc}}}{2}\,(1 - \tfrac12\delta^2),
\label{eq:rule}
\end{equation}
where $S_{\mathrm{sc}} = VE/X$ is the short-circuit power that the ties bring. The charging of the region must stay below about half the short-circuit power of its ties. Two consequences follow. A region of long lines with weak ties fails the condition at light load. Loading the ties raises $\delta$ and lowers the threshold slightly, and unloading them raises it, so an export cut does not lower the natural self-regulation through this slope. Its effect is through the surplus: corridors unloaded below their natural load generate reactive power and push the voltage toward the edge of the band (Part~B, Section~\ref{sec:mech}).

\subsection{Layer 1: Stability Inside the Band}

\textbf{Lemma 1.} Let $M_{\mathcal B} = \partial h/\partial v_{\mathcal B}$ be the sensitivity of the banded units' reactive outputs to their references on the fast equilibrium. In the symmetric formulation of Theorem~1, the references are taken in per unit of the reference voltage, $\Delta v/v$. Then
\begin{equation}
M_{\mathcal B} = J_R(\mathcal P\cup\mathcal T_{\mathcal B}) \,/\, J_N,
\label{eq:schur}
\end{equation}
the Schur complement of the nominal block in the reduced Jacobian over the load buses and the banded terminals. By the Haynsworth inertia additivity \cite{haynsworth},
\begin{equation}
\operatorname{In} J_R(\mathcal P\cup\mathcal T_{\mathcal B}) = \operatorname{In} J_N + \operatorname{In} M_{\mathcal B}.
\label{eq:haynsworth}
\end{equation}

\emph{Proof.} With the references fixed, the terminal voltages of the banded units equal their references (exciters fast and stiff), and the load buses solve the reduced equations. Partition $J_R(\mathcal P\cup\mathcal T_{\mathcal B})$ into the load block $J_N$, the terminal block, and the coupling blocks. Eliminating the load voltages gives the change of the terminals' reactive injections per change of their voltages, which is the Schur complement. Haynsworth's theorem gives (\ref{eq:haynsworth}). $\square$

\textbf{Theorem 1 (in-band stability).} Assume $J_N \succ 0$ (the region is stable with all units on voltage control) and that the reduced Jacobians are symmetric, which holds for a lossless network when the voltage deviations are taken in per unit of the bus voltage, $\Delta V/V$. The positive diagonal rescaling that this introduces replaces $K$ by $KD_V^{-1}$, which is still diagonal and positive, so Lemma~A3 applies unchanged. The equilibrium of the banded units inside the band is locally exponentially stable if and only if
\begin{equation}
J_R(\mathcal P\cup\mathcal T_{\mathcal B}) = J_A[\overline{\mathcal T_{\mathcal C}}] \succ 0,
\label{eq:thm1}
\end{equation}
the principal submatrix of $J_A$ on all buses except the terminals of the continuous units. Equivalently, $M_{\mathcal B}\succ 0$.

\emph{Proof.} Inside the band, $q^{\mathrm{ref}}$ is constant, so the linearization of (\ref{eq:loop}) is $\dot{\delta v} = -K M_{\mathcal B}\,\delta v$ with $K = \operatorname{diag}(k_i) \succ 0$. The matrix $K M_{\mathcal B}$ is similar to $K^{1/2} M_{\mathcal B} K^{1/2}$, which is symmetric and congruent to $M_{\mathcal B}$. By Sylvester's law of inertia, its eigenvalues are real with the signs of the eigenvalues of $M_{\mathcal B}$. So $-K M_{\mathcal B}$ is Hurwitz if and only if $M_{\mathcal B}\succ 0$, which by the Schur complement criterion for positive definiteness \cite{horn} and $J_N\succ 0$ holds if and only if (\ref{eq:thm1}) holds. $\square$

Appendix~\ref{app:proofs} gives the general, lossy form: the in-band equilibrium is stable for every choice of gains if $M_{\mathcal B}+M_{\mathcal B}^{\top}\succ 0$ and unstable for every choice of gains if $\det M_{\mathcal B}<0$. Within these two tests and within the reduced model of A1, the condition does not depend on the gains $k_i$: these set how fast the band equilibrium is approached or left, not whether. Outside the two tests, the gains can matter, and loops so fast that A1 fails are not covered. Units that share a terminal bus are taken as one banded unit, and reactive sharing modes among them are not covered. With losses, the reduced Jacobians are not symmetric. The sufficient condition on $M_{\mathcal B}+M_{\mathcal B}^{\top}$ still holds, and for given gains the test can be made directly on $-KM_{\mathcal B}$.

\textbf{Corollary 1 (continuous control and in-band stability, and how much is needed).} The comparisons are between principal submatrices of the same $J_A$ at one operating point. A change of control mode can also move the operating point, which the corollary does not cover, and it says nothing about electromechanical oscillations.
\begin{enumerate}
\item If $\mathcal C\subseteq\mathcal C'$, then $\lambda_{\min}(J_A[\overline{\mathcal T_{\mathcal C'}}]) \ge \lambda_{\min}(J_A[\overline{\mathcal T_{\mathcal C}}])$, and the number of negative eigenvalues does not increase (Cauchy interlacing \cite{horn}).
\item If the network self-regulates, $J_A\succ 0$, every arrangement of bands is stable inside the band, including $\mathcal C=\emptyset$.
\item Let $J_N\succ 0$, and let $J_A$ and $J_A[\overline{\mathcal T_{\mathcal C}}]$ be nonsingular. If $J_A$ has $n_-\ge 1$ negative eigenvalues, the in-band equilibrium is stable if and only if the sensitivity block of the continuous units, $(J_A^{-1})[\mathcal T_{\mathcal C}]$, has exactly $n_-$ negative eigenvalues. In particular, at least $n_-$ terminal buses of continuous units are needed ($|\mathcal T_{\mathcal C}|\ge n_-$), and they must be placed where they see the negative modes.
\end{enumerate}

\emph{Proof.} Part 1 is Cauchy's interlacing theorem for principal submatrices. Part 2 follows because every principal submatrix of a positive definite matrix is positive definite. For part 3, apply Haynsworth's theorem to the partition of $J_A$ into $\overline{\mathcal T_{\mathcal C}}$ and $\mathcal T_{\mathcal C}$, and use $J_A/J_A[\overline{\mathcal T_{\mathcal C}}] = \bigl((J_A^{-1})[\mathcal T_{\mathcal C}]\bigr)^{-1}$. Then $\operatorname{In} J_A[\overline{\mathcal T_{\mathcal C}}]$ has no negative part exactly when the inverse of the continuous units' sensitivity block carries all $n_-$ negative eigenvalues of $J_A$. $\square$

\textbf{Corollary 2 (minimum in-band slope).} If, instead of moving units to continuous control, every banded unit is given a slope $s$ inside the band, $q^{\mathrm{ref}}_i = Q_{0,i} - s\,m_i(V_{t,i} - V_{t,i}^0)/V_{t,i}^0$ (deviations in per unit of the voltage, as in Theorem~1) with $m_i$ its rating, then under the symmetry of Theorem~1 the in-band equilibrium is locally exponentially stable if and only if $s > -\lambda_{\min}(D_m^{-1/2} M_{\mathcal B} D_m^{-1/2})$, $D_m = \operatorname{diag}(m_i)$. Every slope above $s^\ast = \max\bigl(0, -\lambda_{\min}(D_m^{-1/2} M_{\mathcal B} D_m^{-1/2})\bigr)$ stabilizes it, and no slope is needed when this eigenvalue is positive. When $s^\ast > 0$, it is an infimum, not a minimum: at $s = s^\ast$ an eigenvalue is zero and the stability is not exponential. This symmetric form is necessary and sufficient. With losses, every slope above $s^\ast_{\mathrm{L}} = \max\bigl(0, -\lambda_{\min}(D_m^{-1/2} \tfrac12(M_{\mathcal B}+M_{\mathcal B}^{\top}) D_m^{-1/2})\bigr)$ stabilizes the in-band equilibrium for every positive diagonal $K$. This form is sufficient and not necessary in general.

\emph{Proof.} The linearization becomes $-K(M_{\mathcal B} + sD_m)$, and $M_{\mathcal B}+sD_m\succ 0$ if and only if $D_m^{-1/2}M_{\mathcal B}D_m^{-1/2} + sI \succ 0$. With losses, $s > s^\ast_{\mathrm{L}}$ makes the symmetric part of $A = M_{\mathcal B}+sD_m$ positive definite, and $V = x^{\top}K^{-1}x$ gives $\dot V = -x^{\top}(A+A^{\top})x < 0$ along $\dot x = -KAx$. $\square$

\subsection{Layer 2: Trapping at the Edges of the Band}

When the band equilibrium is unstable, the voltage leaves it along the unstable mode and reaches an edge of the band. There the obligation $\phi_i$ takes over. Banded operation is still safe if the band, widened by a margin, is a trapping region: no trajectory that starts in it can reach a relay. Let $V_{R}$ be the lowest relay setting on the high side, at the buses where relays act, and let $S$ be the sensitivity of those voltages to the reactive balance of the region with the units in their out-of-band mode. Let the exogenous surplus be bounded, $0\le d(t)\le W$, with rate at most $\dot d_{\max}$, and let the out-of-band obligation be delivered within a response time $T_r$.

The following is a common-mode reading of Theorem~2 under the additional assumptions of Corollary~5 of the Appendix. The precise form is stated there.

\textbf{Theorem 2 (trapping).} Assume the sensitivities $S$ are nonnegative (a reactive surplus anywhere in the region raises every voltage, which holds when the reduced Jacobian of the out-of-band mode, $J_A$ plus the droop of the banded units, is a nonsingular M-matrix) and that the out-of-band loop is cooperative (condition (C) of the Appendix). If
\begin{enumerate}
\item[(E)] edge strength: the obligation available within $\eta$ above the band outweighs the worst surplus, weighted by the sensitivities $S$, $S\bigl(d - \Phi\bigr)\le 0$ for all admissible $d$, where $\Phi$ is the obligation vector of the banded units, and
\item[(M)] relay margin: $V_R - V_R^{\mathrm{hi}} > S\,( \dot d_{\max}\, T_r + \Delta W)$ componentwise, where $V_R^{\mathrm{hi}}$ is the relay voltage when the control voltages reach $V_{\mathrm{hi}}$ and $\Delta W$ is the largest step of the surplus,
\end{enumerate}
then every trajectory that starts with the control-point voltages at or below $V_{\mathrm{hi}}$ keeps the relay voltages below $V_R$ while the control voltages stay above $V_{\mathrm{hi}}$, and on every later excursion above the band (Appendix). The theorem bounds each excursion above the band. It is not a global stability result.

\emph{Proof sketch.} On the slow manifold, the relay voltages move with $S$ times the net surplus, $d$ minus the delivered obligation. Before the obligation is delivered, within $T_r$ of crossing $V_{\mathrm{hi}}$, the voltage can rise at most by $S(\dot d_{\max} T_r + \Delta W)$, which (M) keeps below the margin. After it is delivered, (E) makes the net push nonpositive, so the voltages cannot rise further. A comparison argument on the nonnegative system completes the proof. $\square$

The Appendix states Theorem~2 in its precise form and proves it with Kamke's comparison theorem. The statement above is its reading for one common mode. Corollary~5 of the Appendix proves that for one common mode with $S>0$, where (E) reads $d\le\Phi$, the two inequalities above and the regularity in (C) imply conditions (E) and (M) of the precise form, when the obligation is delivered within $T_r$. A droop delivers its full obligation only at a standing voltage offset above the edge, so for a droop the relay margin must also cover that offset. Whether the assumptions hold on the Iberian model is a separate modeling question, taken up in Part~B. Condition (E) is a statement about sizes in megavars, weighted by sensitivity. Condition (M) is a statement about speed against margin. In the precise form, it is an assumption about the response interval, and Corollary~5 gives the independent bound that makes it checkable for one common mode. Neither depends on what happens inside the band, so a band can be safe even when Theorem 1 fails, at the price of the voltage moving between its edges.

\subsection{Layer 3: The Protection Staircase}

If the trapping region fails, the voltage reaches the relays. Let each relay $r\in\mathcal R$ trip its plant when its voltage stays above a threshold $\theta_r$ for its delay, and let a trip remove the plant's reactive absorption and active output. Assume the trips are far enough apart for the network to settle between them (A3: the delays of 0.2 to 1.5~s are long against the network's settling), so that the relay voltages after a set $\mathcal T$ of trips are a function $V(\mathcal T)$ of that set alone. Each plant has one relay, a relay $r$ is identified with its plant, and a tripped relay does not reclose. The question for an operator is not whether such a cascade is monotone, which it is, but which plants it will take, and whether that can be bounded from data available before the event.

\textbf{Lemma 2 (monotone staircase).} If no trip lowers any relay voltage, the map $F(\mathcal T) = \mathcal T_0 \cup \{r : V_r(\mathcal T)\ge\theta_r\}$ is monotone on the lattice of sets of plants. The final set of trips $\mathcal T^\ast$ is its least fixed point above the initial trips $\mathcal T_0$, reached by $\mathcal T_{k+1} = F(\mathcal T_k)$ in at most $|\mathcal R|$ steps, and it does not depend on the order of the trips. The delays decide when plants trip, not which.

Lemma~2 is the standard property of threshold cascades \cite{granovetter78,watts02}. Reference~\cite{alalem25} defines the same iteration for overvoltage relays on an additive linearized model, shows that it converges to the least fixed point (its Proposition~1), and gives a certificate of no secondary trip (its Corollary~1), which is the case $k=0$ of Corollary~3 below. Theorem~3 adds that the set bounds the actual trips in any order, without an additive model, as long as the step bounds hold up to a voltage ceiling. The count in Corollary~3 for $k\ge1$ and the spacing condition in Corollary~4 are also added here. Lemma~2 becomes useful with bounds on the steps. Let the \emph{escape state} be the operating point at which the check is made, with relay voltages $V^0 = V(\emptyset)$, before any trip, and margins $\mu_r = \theta_r - V^0_r$. Let $\bar s_{rj}\ge 0$ bound the rise of relay voltage $r$ caused by the trip of plant $j$, whatever other plants have tripped before, whenever every relay voltage is at or below a ceiling $V^{c}$:
\begin{equation}\label{eq:stepbound}
V_r(\mathcal T\cup\{j\}) - V_r(\mathcal T)\le\bar s_{rj}.
\end{equation}
The true step may be negative. A plant that exports over a long line at light load raises the voltage when it trips, because the line's reactive losses fall while its charging stays. A plant beside a load lowers it, because the load is then fed from farther away. The bound $\bar s_{rj} = 0$ covers the second kind. The sensitivities $\partial V/\partial Q$ and $\partial V/\partial P$ of the load flow provide a basis for constructing such bounds. A local sensitivity is not by itself a certified upper bound, so the bounds must be verified over the relevant operating range and network configurations, and they are taken as the largest over the range of voltages up to the ceiling. The charging, and with it the step, tends to grow with the voltage, but that every step is largest at the ceiling is not proved here and must be checked. These bounds give a quasi-static certificate, under A3. When the relay delays are short against the swing of the machines that follows a loss of active power, a dynamic peak depends on the states of machines and converters, on the order and timing of the trips, and on the relay timers, not only on the set of tripped plants. The step must then bound the peak of the relay voltage within the delay after the trip, for every admissible history of earlier trips: $V_r(t;H) \le V^0_r + \sum_{j\in H(t)}\bar s_{rj}$ along every history $H$ up to the ceiling. Under this stronger assumption, the fixed-point argument of Theorem~3 applies unchanged, as a conditional dynamic extension. Part~B finds the peak about seven times the static step in the median on the Iberian model. Its runs are a numerical demonstration of the mechanism, and they do not verify such an envelope.

\textbf{Theorem 3 (cascade certificate).} Let $\bar V_r(\mathcal T) = V^0_r + \sum_{j\in\mathcal T}\bar s_{rj}$ and $\bar F(\mathcal T) = \mathcal T_0\cup\{r: \bar V_r(\mathcal T)\ge\theta_r\}$, and let $\bar{\mathcal T}$ be the least fixed point of $\bar F$ above $\mathcal T_0$. If $\bar V(\bar{\mathcal T})\le V^{c}$, then $\mathcal T^\ast\subseteq\bar{\mathcal T}$: the staircase that starts with the trips $\mathcal T_0$ takes no plant outside $\bar{\mathcal T}$, in any order of trips. The theorem does not need the monotonicity of Lemma~2, only the bounds (\ref{eq:stepbound}). It holds for the exogenous state of the check. If the outside rise continues, $V^0$ must be taken at the highest voltage the escape can reach.

The certificate needs the relay settings, which grid-code compliance records hold, and verified bounds on the steps over the configurations that the staircase reaches. State-estimator sensitivities provide a basis for constructing these bounds in the quasi-static case, and the bounds must be verified over the relevant operating range and network configurations. It costs at most $|\mathcal R|$ sparse matrix-vector sums. Two closed-form consequences give design rules. Let $\sigma_k = \max_r$ (sum of the $k$ largest $\bar s_{rj}$ over $j$) bound the rise of any relay voltage after any $k$ trips, and let $C(v) = |\{r\notin\mathcal T_0 : \mu_r\le v\}|$ count the relays within $v$ of their settings.

\textbf{Corollary 3 (margin ladder).} If $C(\sigma_{|\mathcal T_0|+k})\le k$ for some $k\ge 0$, and the step bounds hold up to $V^0 + \sigma_{|\mathcal T_0|+k}$, at most $|\mathcal T_0| + k$ plants trip. In particular, after a single first trip ($|\mathcal T_0| = 1$, $k = 0$) the staircase stops at once when no other relay lies within the largest single step $\sigma_1$ of its setting. With a uniform step bound $\bar s$, $\sigma_k\le k\bar s$, and the condition is implied by $C((|\mathcal T_0|+k)\,\bar s)\le k$: the relays may not crowd near their settings faster than one per step.

\emph{Remark (continuum reading, not part of Corollary~3).} For many small plants with settings of density $f$ (relays per unit of margin), the condition reads as the loop gain condition $f\bar s<1$, and the run-on of the staircase when $f\bar s$ reaches one is a fold of the fixed point equation when the tangency is nondegenerate (Appendix~\ref{app:proofs}). This reading is a heuristic.

\textbf{Corollary 4 (spacing, not raising).} Let the outside rise and the steps move all relay voltages together (one common mode). (a) If the outside rise grows continuously and the distinct margins above the escape voltage are separated by more than the largest rise caused by tripping any subset of the plants at one setting, and the outside rise is held fixed while the plants of one setting trip (otherwise its increase during their trips is added to that largest rise), every trip is isolated: the staircase adds no trip beyond those that the outside voltage rise causes directly. (b) With constant nonnegative steps ($V$ affine and nondecreasing in the trips, so that the monotonicity of Lemma~2 holds) and the outside rise held from the first trip, raising every setting by the same $\Delta$ leaves the set of trips that follows the first trip unchanged. It only raises the voltage at which the first trip occurs.

Corollary~4 is a design result for one common mode. In a network where a trip moves the relay voltages by different amounts, raising the settings can change which plants follow the first trip. Raising the settings can still prevent the first trip, when the outside rise stops below it. With relay delays, the outside rise during the delay must be added before trips are called isolated. Within that scope, Corollary~4 separates the two remedies in grid codes, both bounded by the withstand of the equipment, insulation coordination, and the selectivity of the protection. A higher ride-through level helps only as long as it is not reached. Spreading the settings, or tripping in stages of different levels, arrests the staircase wherever it starts.

\textbf{Proposition 1 (no algebraic singularity on the high side).} The network block of the dynamic model, $G_y$, includes the admittance matrix and the voltage derivatives of the load and source currents. For loads whose constant power parts draw currents that fall with voltage, and for sources represented as current injections, these derivative terms shrink as their bus voltages rise with their powers held. A regional overvoltage need not raise every such bus, and converters whose currents depend on the voltage, and changes of topology, need their own bounds. If the passive part of $G_y$ keeps its smallest singular value above a bound $\sigma_0$ in every configuration that the staircase reaches, and the load and source terms are smaller than $\sigma_0$ in norm at the start, $G_y$ stays nonsingular as long as every relevant bus voltage magnitude is nondecreasing along the staircase. Otherwise, the norm bound must hold uniformly throughout the excursion. In either case, so neither a singularity induced bifurcation nor an impasse \cite{vsz95} can occur in this direction.

\emph{Remark.} The Appendix gives the precise form. On the Iberian model, the determinant of $G_y$ keeps its sign at 106 instants before, during, and after cascades of up to 10.7~GW of trips, and its smallest eigenvalue with a mode in Iberia moves by at most 9\% (Part~B). These sampled checks give no numerical evidence of a singularity along the simulated trajectories. They do not exclude one between the instants.

\emph{Remark (a saddle, not a saddle node).} When the principal submatrix for the actual arrangement of the units, $J_A[\overline{\mathcal T_{\mathcal C}}]$ ($J_A$ itself when every unit is banded), has a negative eigenvalue and no zero eigenvalue, Theorem~1 makes the in-band equilibrium unstable, a saddle when stable directions remain: it has an unstable direction, along which the voltage drifts until an edge of the band holds it. It is not a saddle-node bifurcation. In the model, the equilibrium exists and is isolated, the load flow is regular, and along the simulated event no eigenvalue of $J_R$ was found to pass through zero (Part~B), because the sign of the natural self-regulation is set by the network's charging and the units' control mode, not by the distance to a nose. In the studied operating conditions, the indices based on the saddle node, which measure the distance to the nose of a PV or QV curve, therefore gave no effective warning of this protection-driven rise, and on the high side that nose lies beyond the protection settings (Part~B).

\subsection{What the Three Layers Say Together}

The three layers are successive barriers. Enough continuous control stabilizes the inside of the band and removes the drift (Theorem 1 and Corollaries 1 and 2). A band edge strong and fast enough traps the voltage below the relays against a given surplus (Theorem 2). Protection settings spaced apart arrest the staircase if both give way (Theorem 3 and Corollaries 3 and 4). Each is checked at one operating point.

\section{Illustration on the IEEE 9-Bus System}\label{sec:test}

The network and machine data are those of the three-machine, nine-bus system of \cite{anderson}. Unit G1 plays the part of the voltage-holding external grid and is not part of the region ($\mathcal C=\emptyset$ when G2 and G3 are banded). Units G2 and G3 are under the banded loop (\ref{eq:loop})--(\ref{eq:band}) with $k_i = 0.1$. The exciters are static with gain 25 and time constant 0.1~s, with a speed input of gain 50 that stands in for the stabilizers, and rotor damping. A light-load case is formed with the loads at 30\,\% of their nominal values and the line charging multiplied by a factor $c$, which represents a lightly loaded network of long lines. Loads and converter plants are of constant power. The same settings are used for the eigenvalues and for the time simulations.

\subsection{Layer 1}

\begin{figure}[!t]
\centering
\includegraphics[width=\columnwidth]{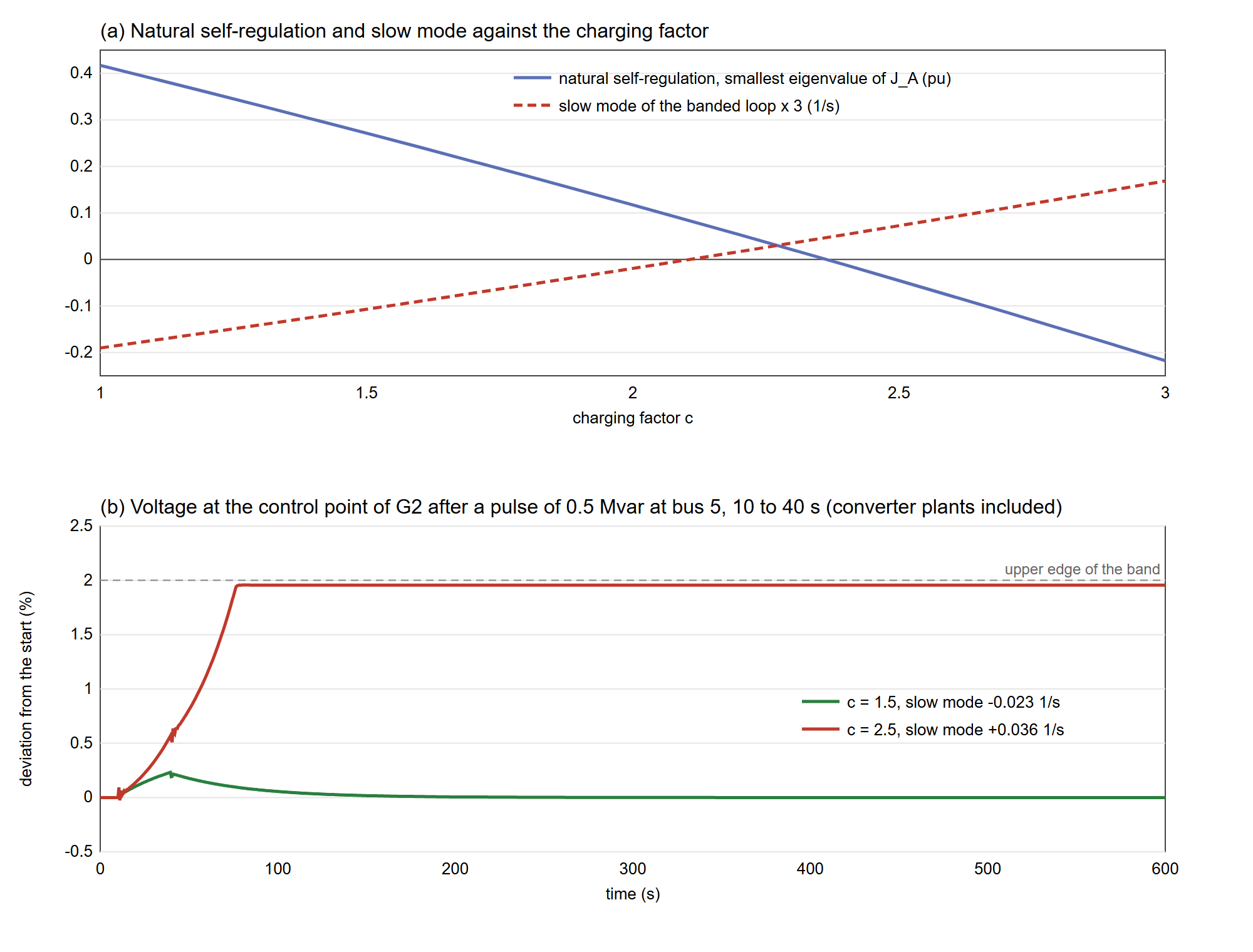}
\caption{Layer~1 on the IEEE 9-bus system. (a) Natural self-regulation $\lambda_{\min}(J_A)$ and the slow mode of the banded loop against the charging factor $c$, without the converter plants. (b) Voltage at the control point of G2 after a capacitive pulse of 0.5~Mvar at bus 5 from 10 to 40~s, with the converter plants. Model results.}
\label{fig:l1}
\end{figure}

As $c$ rises from 1 to 3, the natural self-regulation $\lambda_{\min}(J_A)$ falls from $+0.42$ to $-0.22$, and the slow mode of the banded loop, the eigenvalue of the linearized dynamic model with the largest participation of the loop states, moves from $-0.063$ to $+0.056$~s$^{-1}$ (Fig.~\ref{fig:l1}a). The natural self-regulation changes sign between $c = 2.3$ and 2.4, and the slow mode between $c = 2.0$ and 2.2, close to the crossing that Theorem~1 predicts. The difference between the two crossings comes from the finite exciter gain, which Theorem~1 neglects (Remark in the Appendix). At $c = 2.5$, the three units absorb 66 to 103~Mvar and the bus voltages are 1.04 to 1.07~pu. Above $c = 2.7$, an electromechanical mode also becomes unstable. Fig.~\ref{fig:l1}a follows the slow mode to $c = 3$, and the time simulations stay below 2.7.

Fig.~\ref{fig:l1}b shows what the sign means in time, with the nine converter plants of the time simulations included, which move the crossing of the slow mode down to about $c = 1.9$. A capacitive pulse of 0.5~Mvar at bus 5, held for 30~s, is the only disturbance. At $c = 1.5$, the voltage returns to its start within about two minutes. At $c = 2.5$, it keeps rising after the pulse has ended, reaches the upper edge of the band, 2\,\% above the start, at about 77~s, and is held there by the edge obligation. From then on, nothing in the voltage shows the instability. The system rests at the edge of its band with no margin left there, which is the situation that Layer~2 governs.

\begin{table}[!t]
\centering
\caption{Layer 1 on the IEEE 9-Bus System, Load 30\,\%, Charging $\times 2.5$, Without the Converter Plants}
\label{tab:l1}
\setlength{\tabcolsep}{3pt}
\begin{tabular}{@{}lccc@{}}
\toprule
Units & $\lambda_{\min}(J_A[\overline{\mathcal T_{\mathcal C}}])$ & $n_-\bigl((J_A^{-1})[\mathcal T_{\mathcal C}]\bigr)$ & Slow mode, \\
 & & & real part (s$^{-1}$) \\
\midrule
G2, G3 banded & $-0.045$ & 0 of 1 & $+0.024$ \\
G2 continuous & $+1.512$ & 1 of 1 & $-0.18$ \\
G3 continuous & $+1.447$ & 1 of 1 & $-0.20$ \\
\bottomrule
\multicolumn{4}{@{}p{0.95\columnwidth}@{}}{\footnotesize $k$ of $n$: $k$ negative eigenvalues of the continuous units' block against $n = n_-(J_A)$. The block is empty with both units banded.}
\end{tabular}
\end{table}

Table~\ref{tab:l1} checks Corollary~1. With both units banded, $J_A$ has one negative eigenvalue and the continuous set is empty, so the in-band equilibrium is unstable. Moving either unit to continuous control puts the negative eigenvalue into its sensitivity block, and the in-band equilibrium becomes stable, as part~3 of the corollary predicts. An in-band slope (Corollary~2) of $s = 0.5$, 1, 2, and 4 per unit of reactive power on the rating per unit of voltage gives slow modes of $-0.032$, $-0.090$, $-0.213$, and $-0.507$~s$^{-1}$, so in this small system a modest slope is enough. With one unit continuous, the slow mode is a slightly oscillatory pair, its frequency 0.03 to 0.05~Hz, because the remaining loop couples to the exciter of the continuous unit.

\subsection{Time Simulations}

The time simulations use the same light-load case with $c = 2.5$. Nine converter plants of 10~MW are added, three at each of buses 5, 6, and 8, at a fixed power factor of 0.98, each with an overvoltage relay of 1~s delay that resets below 98\,\% of its setting. The banded loop has $k_i = 0.1$, a ramp limit of 0.005~pu/s on the exciter reference, and above the band an obligation $Q_0 - \min(k_d(v-v_{\mathrm{hi}}),\,\gamma)$ of slope $k_d$ capped at $\gamma$ of the rating. The units carry an underexcitation limit at $-0.74$ of their rating and a speed input to the exciter of gain 50. A reactive surplus is applied as capacitive shunts at buses 5 and 8, ramped from zero at 20~s to its final value at 320~s. The simulations start at the upper edge of the band. The equations are integrated by Heun's method with a step of 20~ms and a Newton solution of the network at every stage.

\begin{figure}[!t]
\centering
\includegraphics[width=\columnwidth]{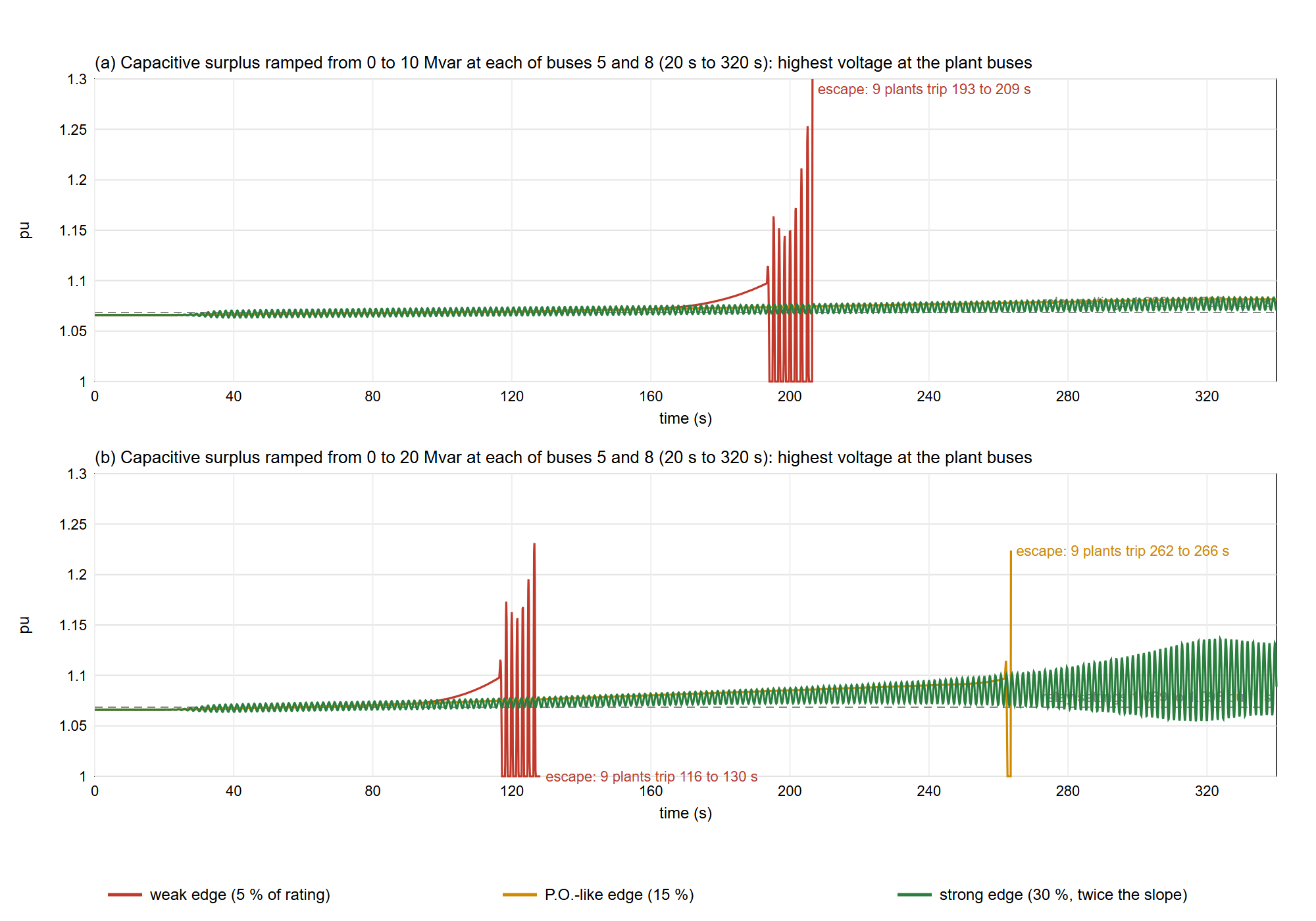}
\caption{Layer 2 on the IEEE 9-bus system. Highest voltage at the plant buses for a surplus ramped to (a) 10~Mvar and (b) 20~Mvar at each of buses 5 and 8, with three edge strengths. Dashed: the lowest relay setting. Each relay compares its own bus voltage with its own setting, 1.069 to 1.096~pu with 1~s delay. Model results.}
\label{fig:l2}
\end{figure}

\emph{A condition on the speed of the loop.} Without the underexcitation limit and the speed input, the strong edges of Fig.~\ref{fig:l2} produced a growing 0.6~Hz oscillation as the surplus pushed G3 toward $-0.76$ of its rating. With the slow loop held, no oscillation appeared, and lowering $k_i$ only delayed its onset. The band edge raises the gain of the loop by the factor $k_d$, and the loop then drives the units into the region where their electromechanical mode is undamped. The theory of Section~\ref{sec:theory} assumes that the loop is slow against the electromechanical modes and that the units stay inside their stable underexcited range. Both are design conditions in their own right. Part~B meets the same effect at scale: converter plants on fast voltage control with gains chosen for their own short-circuit ratio, about 23 in the median, saw a collective ratio near 1 and created an oscillation of their own.

\emph{Layer 2.} Fig.~\ref{fig:l2} compares three edges. Weak: $\gamma = 5\,\%$, $k_d = 10$. P.O.-like: $\gamma = 15\,\%$, $k_d = 10$. Strong: $\gamma = 30\,\%$, $k_d = 20$. G3 starts at $-0.73$ of its 128~MVA rating, against its limit of $-0.74$, so the edge strength is in effect that of G2: 9.6, 28.8, and 57.6~Mvar for the three edges. Against a surplus of 20~Mvar, the weak edge fails (9.6 < 20): the voltage leaves the band, reaches the relays, and all nine plants trip between 193 and 209~s. The P.O.-like and strong edges hold the highest plant voltage at 1.082 and 1.084~pu. Against 40~Mvar, the P.O.-like edge fails too (28.8 < 40), with all plants tripped between 262 and 266~s, while the strong edge holds (57.6 > 40). The escapes begin when the ramped surplus reaches about 11.5, 12.8, and 32~Mvar, just above the edge strengths of 9.6, 9.6, and 28.8~Mvar. This agrees with condition (E) of Theorem~2 with the limit counted. The theorem is only sufficient, but here the condition is close to sharp. No relay sees its own setting exceeded for its delay in the runs that hold. The edge that holds at 40~Mvar carries a 0.6~Hz swing that grows to 0.08~pu peak to peak by the end of the ramp, the condition on loop speed above showing again as G2 is driven deep into absorption.

\begin{figure}[!t]
\centering
\includegraphics[width=\columnwidth]{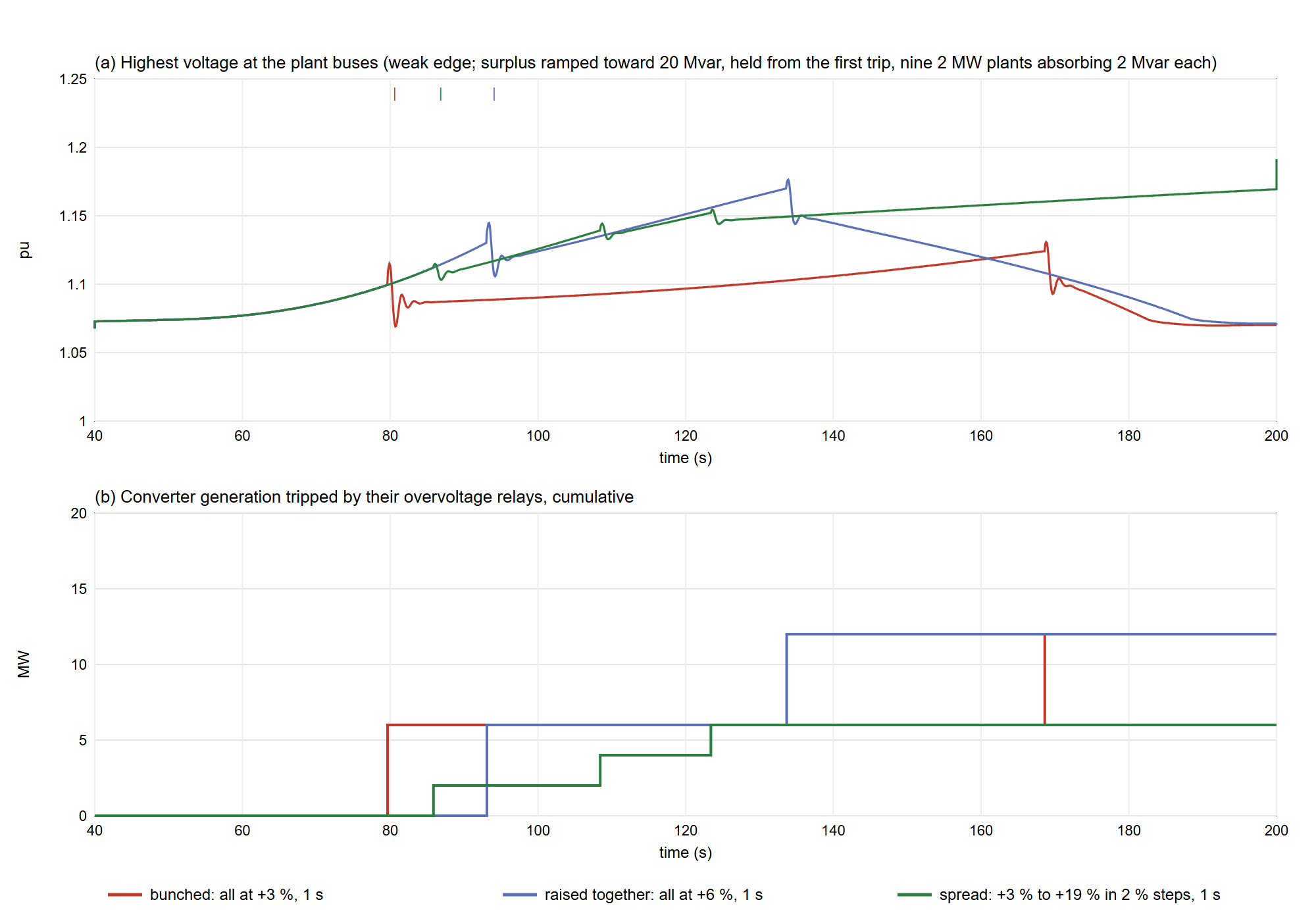}
\caption{Layer 3 on the IEEE 9-bus system. The weak edge with the surplus ramped toward 20~Mvar and held from the first trip. Nine plants of 2~MW absorbing 2~Mvar each, with three sets of relay settings. (a) Highest voltage at the plant buses (ticks: first trip). (b) Generation tripped. Model results.}
\label{fig:l3}
\end{figure}

\emph{Layer 3.} For Fig.~\ref{fig:l3}, the surplus is held at its value at the first trip, so that whatever follows comes from the trips and the slow dynamics, and the plants are reduced to 2~MW absorbing 2~Mvar each, so that a trip changes the balance of reactive power as much as that of active power. The surplus is ramped at 20~Mvar at each of buses 5 and 8 from 20~s to 320~s, as in Fig.~\ref{fig:l2}. With these plants, the weak edge escapes earlier, at 80~s. With all settings 3\,\% above the initial voltages, the plants of bus 8 trip at 80~s and those of bus 5 at 169~s. Raised together to 6\,\%, the same six plants trip, at 93 and 134~s. Raising the settings changes when they trip, not which, consistent with Corollary~4(b), although here no staircase forms. Spread from 3 to 19\,\% in steps of 2\,\%, the plants trip one at a time at 86, 108, and 123~s, and six remain at 200~s, with the voltage still rising. In this system, each trip lowers the voltage at first (Fig.~\ref{fig:l3}a), because the plants stand beside the loads and their loss is made up from the machines, so the bound of (\ref{eq:stepbound}) is $\bar s = 0$ and the certificate of Theorem~3 admits no staircase. The later trips are caused by the continuing escape of the weak edge, which Layer~2 governs. The positive steps that make a staircase belong to plants that export over long lines at light load, which Part~B examines in the south of the Iberian system. The 9-bus case therefore does not show a staircase, and it does not test Corollaries~3 and~4(a).

\section{A Design Procedure}\label{sec:design}

Table~\ref{tab:design} turns the three layers into checks that an operator or a grid code writer can make at an operating point. Each needs data an operator already holds: a state estimate, the control modes of the units, the edge obligations and their response times, and the protection settings of the plants. The checks are ordered, and each one bounds what the next must handle. A system that fails Layer~1 rests at the edge of its band, so Layer~2 must hold there with the surplus that can arrive. A system that fails Layer~2 reaches the protection, so Layer~3 must arrest the staircase.

\begin{table*}[!t]
\centering
\caption{Checks of Banded Voltage Control at an Operating Point}
\label{tab:design}
\setlength{\tabcolsep}{4pt}\footnotesize
\begin{tabular}{@{}L{1.4cm}L{3.6cm}L{4.4cm}L{3.3cm}L{4.2cm}@{}}
\toprule
Layer & Data & Computation & Passes if & Remedies \\
\midrule
1. Inside the band & State estimate, control mode of each unit & Inertia of the Schur complement $M_{\mathcal B}$ (Lemma~1), or $\lambda_{\min}$ of $J_A$ on the part left free by the continuous units & All eigenvalues positive (Theorem~1) & Continuous control of units that see the negative mode (Corollary~1), a slope inside the band (Corollary~2) \\
2. At the edge & Edge obligations the capability and response time of each unit, the credible surplus, and the relay margin & Upper solution of the cooperative system above the band & Conditions (C), (E), and (M) (Theorem~2) & Capacity in voltage control: compensators, converter plants tuned to the collective short-circuit ratio, and reactors under automatic control \\
3. Beyond the edge & Protection settings of the plants, dynamic step of the largest credible loss & Bounded iteration of the certificate (Theorem~3) & Final set within what the system can lose & Settings above the escape voltage, spread by more than one step (Corollaries~3 and~4) \\
Speed & Gains of the loops and the plants' controllers & Time constants against the electromechanical modes & Loops slow, units in their stable range & Lower gains, tuning to the collective strength \\
\bottomrule
\end{tabular}
\end{table*}

\emph{Look ahead to Part~B.} Part~B applies the procedure to the Iberian system on April 28, 2025, on a synthetic dynamic model that reproduces within 3.1~kV RMS the recorded voltages of three sites from 12:24 to the first trip. All three layers fail in the model. The equilibrium inside the band of P.O.~7.4 would have been unstable at every instant examined if all units had been inside the band, with about a third of the capacity under the procedure on continuous control enough to restore it. The edge was too weak and too slow for the surplus released by unloading corridors and cuts of renewable output. The protection settings lay within 0.01~pu of each other, and, in the model, the dynamic step of a single loss carried 190 of 514 relays over their settings at once. Along the simulated event, the model shows no evidence of a saddle node or a singularity of the network equations. The remedies sort by layer as Table~\ref{tab:design} suggests.

\begin{center}\large\bfseries Part B: The Iberian Event on the Synthetic Model\end{center}
\section{The Voltage Event in the Expert Panel's Report}\label{sec:event}

This section summarizes what the final report \cite{entsoe26} establishes about the period from 12:20 to 12:33:27. In this supplement, ``the report'' is this final report. ``The record'' is the measured voltages at three 400~kV sites in southern Spain, north-west Spain, and southern France, and the frequency in southern France. The voltages in Spain are redrawn from Figs.~2-62, 4-78, and 4-5 of the report, and the values in France are PMU data. Page, figure, and table numbers are those of the final report. Times are CEST. Values read from the report's figures are marked as read by eye. Three 400~kV sites are denoted by region: SS (southern Spain), NWS (north-west Spain), and SF (southern France, at the HVDC terminal). Plant, line, and reactor names from the report's tables of events and actions are kept. Table~\ref{tab:seq} lists the main events. The oscillation episodes that preceded the overvoltage collapse are investigated in a companion paper \cite{osc26}, which develops the underlying stability mechanisms and examines them through large-scale dynamic simulations. The paper that this supplement accompanies addresses a distinct but related phenomenon: the subsequent rise in transmission voltages and the cascading operation of overvoltage protection. Although the operator actions taken to mitigate the oscillations contributed to the conditions for the voltage rise, the mechanisms governing the overvoltage collapse are fundamentally different from those governing the preceding oscillations.

\begin{table*}[!t]
\centering
\caption{Sequence of Events From 12:20 to 12:33:27 (Final Report)}
\label{tab:seq}
\begin{tabular}{@{}lL{10.4cm}l@{}}
\toprule
Time & Event & Report \\
\midrule
12:20:00 & Spain to France exchange reduced from 1,500 to 1,000~MW (countertrading of 500~MW) & \cite[Fig.~4-5, p.~222]{entsoe26} \\
12:21:21 to 12:22:10 & Pe\~naflor 400~kV reactor off. Lines Pinilla--Romica~2 and Pinilla--Rocamora~1 (400~kV) in & \cite[Table~2-2, Fig.~4-5]{entsoe26} \\
12:24:30, 12:24:39 & Morata 400~kV reactor~4 and Palos 220~kV reactor~1 off & \cite[Fig.~4-5]{entsoe26} \\
12:24 & Export program to France 1,000~MW, actual exchange 866~MW & p.~47 \\
12:25:23, 12:26:01 & Lines Guadame--Cabra~3 and Tordesillas--Galapagar (400~kV) in & \cite[Fig.~4-5]{entsoe26} \\
12:25 to 12:29 & Spanish load rises temporarily, the third such rise of the day, each after an oscillation & p.~42 \\
12:25 to 12:29 & Voltage rise: 24 alarms at 430~kV and one at 435~kV (12:27:46) & p.~219 \\
12:26 & Order to start a combined cycle unit with a stabilizer in Andalusia. It did not connect in time & p.~220 \\
12:26:54 to 12:28:01 & Five reactors on (Vitoria, Pe\~naflor, Guadame 220~kV, Guadame 400~kV, Morata), about 700~Mvar. No reactor switched after 12:28 & \cite[Fig.~4-5, Fig.~2-81]{entsoe26} \\
12:28 & Exchange with France 190~MW against a program of 1,000~MW & p.~47 \\
from 12:29 & Downward aFRR in Spain, up to 0.4~GW. Voltage ``largely decreasing'' & p.~223, p.~224 \\
12:30:00 & Spain to Portugal exchange reduced from 2,259 to 2,000~MW. Scheduled cut of 0.4 to 0.5~GW in the export to Portugal & \cite[Fig.~4-5, p.~223]{entsoe26} \\
12:27 to 12:32:48 & Output of Spanish renewables above 5~MW falls by about 0.9~GW, about 0.5~GW of it after 12:32:00 & \cite[p.~224, Fig.~4-7]{entsoe26} \\
12:31:32 & Voltage set point of the Spanish HVDC converter lowered from 412 to 409~kV & \cite[Fig.~4-5]{entsoe26} \\
12:32:00 & Voltages within range: SS 409.1~kV, a south-eastern 400~kV node 397.1~kV, the Spanish HVDC terminal 405.4~kV & p.~224 \\
12:32:00 to 12:32:57 & Event~1: net load rise of 317~MW on distribution grids (rooftop solar dropping out, voltage dependent load). Events 2a and 2b: 208~MW of wind and solar plants above 1~MW cut or tripped, cause unknown & Table~3-1, p.~13 \\
12:32:12 to 12:32:56 & Granada 400~kV rises from 400.6 to 417.2~kV, 22.6~kV per minute & \cite[p.~225, Figs.~4-8 to 4-10]{entsoe26} \\
12:32:57.220 & Event~3: Granada 400/220~kV evacuation transformer trips on 220~kV overvoltage (242.9~kV, setting 110\%, instantaneous). 355~MW of solar, wind, and solar thermal lost & p.~122, p.~130 \\
12:33:01 & First 430~kV alarm after 12:30, 15~s before event~4 & p.~219 \\
12:33:16.443 & Event~4a: Badajoz evacuation line trips, cause unknown, 582~MW. Event~4b: Badajoz solar, 145~MW & Table~3-1, p.~122 \\
12:33:17 to 12:33:18 & Event~5: about 930~MW of wind and solar in Segovia, Seville, Badajoz, Huelva, and C\'aceres. Maximum 451.4~kV (1.128~pu) at 12:33:18 & p.~123 \\
12:33:18 to 12:33:20 & Cascading trips of conventional and renewable units (from event 6, at least 2,600~MW before 12:33:20). Frequency down to 48.5~Hz & p.~123, p.~130 \\
12:33:19.62 & Loss of synchronism with Continental Europe & p.~130 \\
12:33:21.407 to 12:33:21.535 & Out-of-step relays open the ac ties to France & pp.~182--186 \\
12:33:27 & Blackout of the Iberian Peninsula & p.~128 \\
\bottomrule
\end{tabular}
\end{table*}

\subsection{The Starting Point at 12:24}

At 12:24, the system had just come through the second oscillation episode. To raise the damping of the 0.2~Hz interarea mode, the operators had cut the export to France by 500~MW and closed 400~kV lines that had been open for voltage control, and they had switched reactors off against the low voltages of the swings (p.~207, p.~222). The report notes that both kinds of action raise the reactive power production of the grid (p.~32 and p.~207). The lines Guadame--Cabra~3 and Tordesillas--Galapagar followed at 12:25:23 and 12:26:01. In the half hour before, the operators had been fighting falling voltages during the oscillations, and the switching sequence of Table~2-2 consists only of reactors off and lines in.

Spain was exporting about 866~MW to France (p.~47), about 2,600 to 2,900~MW to Portugal, and several hundred megawatts to Morocco. Solar output was near its daily peak, about 17~GW of utility solar ran at a power factor near 0.994 inductive \cite[Fig.~2-87]{entsoe26}, and few conventional units were on line in the south. Of the 43 shunt reactors of the Spanish transmission grid that the operator controls (Table~2-7 also lists one capacitor), 13 were connected at 12:32:00 (Table~2-7, p.~86). At the blackout, 7,700~Mvar of reactors were connected and 5,600~Mvar were not, with a particularly low fraction in service in the south (p.~207).

\subsection{Voltage Control in Spain}

The conventional units of 30~MW and above provide voltage control under P.O.~7.4 \cite{po74}. As read by the national regulator (pp.~88--90), the units must generate at least 15\% of their maximum active power in reactive power when the 400~kV voltage is below 405~kV, must absorb at least 15\% above 410~kV, and have no requirement inside the band. Compliance is tested on five-minute samples. A unit complies when 75\% of the samples of an hour are within 2.5~kV of the set point or at the mandatory limit. The procedure sets no response speed. The report finds that several units reached their reactive reference in fewer than 75\% of the samples of the morning, explains some cases by manual settings and slow ramps (pp.~211--212), and shows that the units under P.O.~7.4 in the south absorbed 74 of a reference of 220~Mvar at 12:32 and 185 of 517~Mvar at 12:33 \cite[Figs.~4-2 and 4-3, p.~216]{entsoe26}. It states that the remaining absorption in the south at 12:33 was numerically equal to connecting three 150~Mvar reactors. Renewable plants ran at a fixed power factor, mostly inductive, under the rules of the time. Only one STATCOM was in service.

\subsection{The Rise, the Correction, and the Last Minute}

The voltage history has three phases. From 12:25 to 12:29, the voltages rose across Spain. The report counts 24 alarms at 430~kV and one at 435~kV at 12:27:46 (p.~219). The record at SS shows 398~kV at 12:24, 412~kV at 12:26, and 419~kV at 12:27:30 \cite[Fig.~2-62]{entsoe26}. The Spanish load rose for a few minutes, as it had after each oscillation of the day (p.~42), and the exchange with France fell from 866 to 190~MW by 12:28 while its program stayed at 1,000~MW (p.~47). The report links the load rise in part to small solar generation on low voltage networks that disconnected on overvoltage and reconnected after four minutes (Section~4.3.3.2, Table~4-22). The operators switched five reactors on between 12:26:54 and 12:28:01.

From 12:29 to 12:32, the voltage was largely decreasing (p.~224). Downward balancing reserve, the scheduled cut of the export to Portugal, and set point reductions of renewables lowered the Spanish generation. By 12:32:00, the voltages were within range, with 409.1~kV at SS.

From 12:32:00, the voltage rose steeply. The renewables above 5~MW lost about 0.5~GW more by 12:32:48, together with more downward reserve. Plants above 1~MW in the north and south of Spain cut or tripped 208~MW for reasons that are not known, and the distribution grids drew 317~MW more as embedded solar dropped out (Table~3-1). At Granada, the 400~kV voltage rose from 400.6 to 417.2~kV between 12:32:12 and 12:32:56. At 12:32:57.220, the evacuation transformer of Granada tripped on a 220~kV overvoltage of 242.9~kV against a setting of 110\%, and 355~MW of renewable generation was lost. The first 430~kV alarm after 12:30 came at 12:33:01, 15~s before the next trip, leaving no time for a manual action (p.~219). From 12:33:16, the trips followed one another within seconds. The maximum voltage was 451.4~kV at 12:33:18, the frequency fell to 48.5~Hz, and the peninsula lost synchronism at 12:33:19.6 and separated from France at 12:33:21.5.

\subsection{The Report's Account of the Mechanism}

The report attributes the collapse to an overvoltage cascade. Its account of the rise (pp.~207--226) has five parts:
\begin{enumerate}
\item The lines closed and the reactors opened against the oscillations raised the reactive production of the grid.
\item The load and flow changes after the oscillation, with embedded solar disconnecting, moved the voltage between 12:25 and 12:29.
\item The renewables at fixed inductive power factor absorbed less reactive power as they reduced their active power, and the changed set points moved flows within Spain.
\item Embedded solar dropped out and voltage dependent load changed in the last minute.
\item The conventional units did not provide the dynamic voltage control that the situation required. Few reactors were in service in the south, and the units followed P.O.~7.4 references without real-time set points.
\end{enumerate}
The report's quasi-dynamic simulation starts from a state estimator snapshot at 12:25 (Section~4.4.3.1, p.~304) and is compared with this paper's model in Section~\ref{sec:reportsim}. Its recommendations (Chapter~9) are grouped in \cite[slide~13]{chiaramello26} in five areas: voltage control, the damping and monitoring of oscillations, protection settings, the system defense plan, and restoration. Recommendation~11 asks for further analysis of the voltage-related disconnection and reconnection of small PV inverters (p.~296).

\subsection{Open Questions}\label{sec:questions}

The report and the record leave the following questions, which this paper takes up on the synthetic model.
\begin{enumerate}
\item[Q1.] Why did the voltage rise by about 14~kV in the last minute after it had been within range at 12:32:00? Which part of the rise came from which source of reactive power?
\item[Q2.] Why did the absorption capability that existed, in units, renewables, and the 5,600~Mvar of reactors not connected, not hold the voltage?
\item[Q3.] What role did the actions against the oscillations play, and was the system set up for the rise by 12:24?
\item[Q4.] Why were the voltages highest in the south and center while they stayed lower in the north west and Portugal, and what did that mean for the trips?
\item[Q5.] Which actions or controls would have stopped the rise, and how early would they have had to act?
\item[Q6.] Could the reactive margins, the load flow Jacobian, sensitivities, Thevenin equivalents, or a dynamic state estimator have warned the operators, and how far ahead?
\end{enumerate}

\section{Synthetic Model and the Calibrated Case}\label{sec:model}

\subsection{The Synthetic Model}

The model is the synthetic model of the Continental European synchronous area described in \cite{osc26}. It is built only from public, openly licensed data. The network comes from the PyPSA-Eur data set based on OpenStreetMap, completed for Turkiye and North Africa. Units come from the JRC open power plants database and the Global Energy Monitor trackers. The Iberian dispatch, the exchanges, and the operating mode of the HVDC link between Spain and France are set from the public facts in the report. Line parameters are not public. The model has 8,657 buses, 8,216 lines, 3,406 transformers, and 6,725 loads. Its dynamic data hold 1,196 synchronous machines, 3,504 converter plants, and 730 dynamic loads, in about 12,700 model records with 58,623 states. Overvoltage relays are modeled on 93 plants in the calibrated case and on 514 more in the cascade runs. Synchronous machines use GENROU and GENSAL models with exciters of IEEE Std~421.5. Converter plants use the generic REGCA1 and REECA1 models. Each of the 952 wind and solar plants of Iberia has a plant controller that sends the active and reactive references to its inverters. It holds the measured active power at the schedule, and the reactive power at the plant's power factor of 12:24, with slow integral loops (assumption). The inverters are grid-following. The VSC link INELFE-1 is represented by its two converters with their damping controls.

\subsection{The Calibrated Case}

This paper uses one case of that model, called the calibrated case below. It is a single continuous simulation from 12:24:00 to the trip of the Granada transformer, the first trip of a grid element in the report's cascade (event~3 of Table~3-1). The report considers the incident to start at 12:32:00 (p.~29). Its detailed dynamic simulation starts at the Badajoz trip of 12:33:16 (Section~4.4.2.1.2, p.~299), and its quasi-dynamic simulation from the 12:25 snapshot (Section~4.4.3.1, p.~304). The calibrated case is fitted to and judged against the record of three 400~kV sites, SS, NWS, and SF (Section~\ref{sec:event}), and against the report's data for the angle from SS to the Spanish terminal of the HVDC link, the exchanges, the regional balances, the reactive exchange with the distribution networks, and the short-circuit levels. The companion paper \cite{osc26} uses a different case, tuned to the two oscillation episodes before 12:24. The two cases share the network and most of the units. They are two different models. They differ in the load flow at 12:24 and in the dynamic data of some machines and controls (Section~\ref{sec:tricky}).

\begin{figure*}[!t]
\centering
\includegraphics[width=\textwidth]{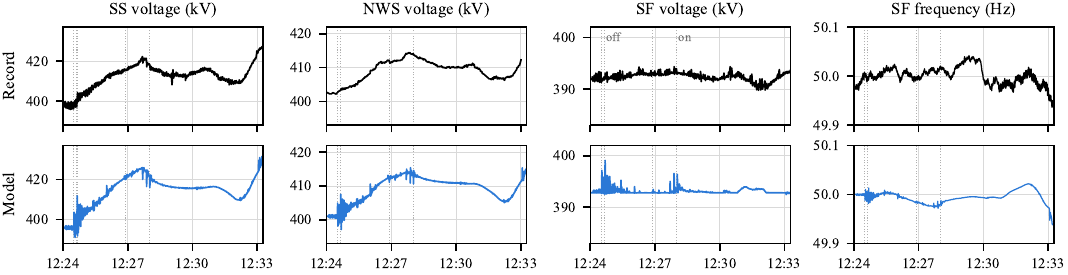}
\caption{Voltages at SS, NWS, and SF and frequency at SF from 12:24:00 to 12:33:16, record (top) and calibrated case (bottom), on identical axes. The records at SS and NWS are redrawn from Figs.~2-62 and 4-78 (SS) and Fig.~4-5 (NWS) of the final report \cite{entsoe26}. Dotted lines: the two reactors switched off at 12:24:30 and 12:24:39 and the first and last of the five switched on from 12:26:54.}
\label{fig:fit}
\end{figure*}

Table~\ref{tab:fit} and Fig.~\ref{fig:fit} compare the calibrated case with the record. The root mean square error from 12:24:00 to 12:32:57 is 3.1~kV at SS, 1.0~kV at NWS, and 1.2~kV at SF. Over the last minute alone, 12:32:00 to 12:32:57, it is 0.7~kV at SS. The records at SS and NWS are redrawn from the final report. SS comes from the vector curves of \cite[Fig.~2-62]{entsoe26} (to 12:30:00, every 0.1~s) and \cite[Fig.~4-78]{entsoe26} (from 12:30:00, every 1~s). NWS is traced from the picture of \cite[Fig.~4-5]{entsoe26}, where one pixel is 0.2~kV and 0.9~s. The angle from SS to the Spanish terminal of the HVDC link (REF in \cite[Fig.~3-13]{entsoe26}) is compared over the last minute, the only period for which the report plots it. Traced from the picture of \cite[Fig.~3-13]{entsoe26}, it is 74.2, 69.6, and 64.8$^\circ$ at 12:32:02, 12:32:30, and 12:32:50, against 75.1, 71.8, and 66.0$^\circ$ in the model. The angles at the other sites are not compared. The exchanges with France, Portugal, and Morocco follow the report's curves \cite[Figs.~2-55, 2-24, and 2-25a]{entsoe26} with root mean square errors of 198, 95, and 64~MW (Section~\ref{sec:exch}). The Granada transformer trips at 12:33:03.6 in the model and at 12:32:57 on the day (Section~\ref{sec:tricky}). Section~\ref{sec:claims} states what the remaining differences mean for the results.

\begin{table*}[!t]
\centering
\caption{Calibrated Case and Record (kV)}
\label{tab:fit}
\begin{tabular}{@{}lcccccc@{}}
\toprule
 & \multicolumn{2}{c}{SS} & \multicolumn{2}{c}{NWS} & \multicolumn{2}{c}{SF} \\
\cmidrule(lr){2-3}\cmidrule(lr){4-5}\cmidrule(l){6-7}
Time & Model & Record\rte & Model & Record & Model & Record \\
\midrule
12:25:00 & 404.4 & 403.7 & 403.9 & 404.0 & 393.0 & 392.1 \\
12:26:00 & 412.0 & 412.0 & 407.4 & 408.2 & 392.8 & 392.7 \\
12:27:30 & 424.9 & 418.8 & 413.6 & 412.4 & 392.8 & 393.0 \\
12:29:00 & 416.3 & 412.3 & 411.4 & 411.1 & 393.1 & 392.6 \\
12:30:00 & 415.6 & 413.6 & 410.9 & 410.0 & 392.8 & 392.0 \\
12:31:00 & 416.3 & 413.5 & 410.5 & 409.8 & 393.6 & 392.5 \\
12:32:00 & 410.1 & 409.2 & 406.1 & 406.7 & 393.5 & 390.3 \\
12:32:40 & 415.9 & 416.7 & 407.7 & 408.3 & 392.8 & 392.4 \\
12:32:50 & 419.8 & 420.2 & 409.6 & 410.0 & 392.8 & 392.6 \\
12:32:57 & 422.1 & 422.1 & 410.8 & 410.9 & 392.8 & 392.9 \\
\midrule
RMS error, 12:24:00 to 12:32:57 & \multicolumn{2}{c}{3.1} & \multicolumn{2}{c}{1.0} & \multicolumn{2}{c}{1.2} \\
\bottomrule
\multicolumn{7}{@{}l@{}}{\footnotesize Two-second means centered on each time. Records: SS from \cite[Figs.~2-62 and 4-78]{entsoe26}, NWS from \cite[Fig.~4-5]{entsoe26}, SF from PMU data.}
\end{tabular}
\end{table*}

\subsection{The Load Flow at 12:24}

The 12:24 load flow was built in four steps, each checked against the report.

\paragraph*{Location of generation}
The report gives the balance of each region \cite[Fig.~2-41]{entsoe26}, not the location of the units within a region. With the report's regional totals and a generation pattern taken from the plants' ratings, the model's SS--SF angle was 43$^\circ$, too small for the wide angle that the report describes, around 80$^\circ$ from SS to the Spanish terminal of the HVDC link (p.~253), while the short-circuit levels of the southern nodes matched the report's Table~4-26. A uniformly weaker southern network would widen the angle but lowers those short-circuit levels to 0.71 to 0.82 of the report's, so the network was kept and the gap was read as a flow. Within each region's total, 2,000~MW of solar and wind output was moved from the northern part of the south-west area (Madrid, Extremadura, western La Mancha) to Andalusia, and 740~MW and 536~MW from the east and the north-west areas to Andalusia, bringing those areas to the report's balances. Andalusian solar was spread by rating at 61\% of it, the average of the south-west area. These are assumptions. With them, the model's SS--SF angle at 12:24 is 61.8$^\circ$, and the angle from SS to the Spanish terminal of the HVDC link is 75$^\circ$. Moving more generation into Andalusia widens the SS--SF angle further, to 68.9$^\circ$ with 1,300~MW more, but the east--centre--west inter-area mode of the model then loses its damping (Section~\ref{sec:tricky}), so the case keeps the smaller shift.

\paragraph*{Reactive exchange with the distribution networks}
The report measures the reactive power that the Spanish distribution networks injected into the transmission network, 1,000 to 1,870~Mvar, and its slope, about 30~Mvar more absorption for each kilovolt of the 400~kV voltage \cite[Fig.~4-84, p.~292]{entsoe26}. Each Spanish load is therefore split into a gross reactive load of 6,000~Mvar in all that varies with the square of the voltage, which gives the measured slope, and a held reactive source of 9,700~Mvar that does not vary with it, which sets the level. The model's net exchange at 12:24 is 1,450~Mvar into the transmission network. No capacitors outside the report's inventory are assumed.

\paragraph*{Topology}
The Cartelle--Lindoso interconnection with Portugal is in service with both circuits, as its trips in the report show (Table~3-1, p.~120). The states of the 400 and 220~kV lines and of the transformers between them in Spain and Portugal at 12:24 follow the report's diagram of the network at 12:32 \cite[Fig.~2-4]{entsoe26} and its lists of open and closed lines (Tables~2-2, 2-3, and 2-9 to 2-12). The pumps of La Muela are connected to the 400~kV node through their own step-up transformers.

\paragraph*{Checks}
The short-circuit levels at the nodes of Table~4-26 are 1.08 times the report's in the median, 1.12 at Guillena and Bienvenida. At the eight 400~kV nodes, they are within 12\,\% of the report's but for Mes\'on, where the ratio is 1.23, and at 220~kV they range from 0.72 at Eliana to 1.31 at Mes\'on. The fitted case has SS at 395.9~kV against 398.3~kV in the record \cite[Fig.~2-62]{entsoe26} and NWS at 401.0~kV against about 402.7~kV \cite[Fig.~4-5]{entsoe26}. The two lines that close at 12:25:23 and 12:26:01 are present as open switchable branches.

\subsection{Dynamic Models of the Voltage Event}

\paragraph*{Plant reactive power control under P.O.~7.4}
Each of the 107 Spanish synchronous units under P.O.~7.4 in service at 12:24, conventional units, pumped storage, and embedded synchronous generation, carries a slow plant controller that moves its voltage reference. With $v_h$ the high side voltage, $q_e$ the unit's reactive output, and $q_0$ and $v_{h0}$ their values at the start of the run, the controller is
\begin{align}
d(v) &= \max(0, v - V_{\mathrm{HI}}) + \min(0, v - V_{\mathrm{LO}}), \label{eq:po74d}\\
q_{\mathrm{ref}} &= q_0 - K_D\,\bigl(d(v_h) - d(v_{h0})\bigr), \label{eq:po74qref}\\
\frac{dv_{\mathrm{ref}}}{dt} &= \mathrm{clamp}\bigl(K_I\,(q_{\mathrm{ref}} - q_e),\,\pm R_{\max}\bigr), \quad |v_{\mathrm{ref}}| \le V_{\mathrm{lim}}, \label{eq:po74int}
\end{align}
with the band $V_{\mathrm{LO}} = 1.0125$ and $V_{\mathrm{HI}} = 1.025$~pu, which is 405 to 410~kV at 400~kV, $K_I = 0.02$, $R_{\max} = 0.005$~pu/s, and $V_{\mathrm{lim}} = 0.1$~pu. The excursion is counted from its value at 12:24, and the reference starts from the unit's output at 12:24. Inside the band, $d(v_h) = 0$, so the target is $q_0 + K_D\,d(v_{h0})$. It is the output of 12:24 for a unit that starts inside the band and is offset by the excursion of 12:24 for one that starts outside it. Its derivative with respect to $v_h$ is zero inside the band in both cases, which is what Theorem~1 of Part~A uses, with $Q_{0,i} = q_0 + K_D\,d(v_{h0})$. The control point is a 400~kV bus for 18 units, a 220~kV bus for 77, and the terminal for 12. At 220~kV, the same band in per unit, 222.75 to 225.5~kV, is an assumption, while the set points of the report are 225 to 230~kV (p.~91). The slope is $K_D = 2.7$ for the conventional, combined cycle, nuclear, hydro, and thermosolar units and 2.25 for the pumped storage and embedded units. Inside the band, the controller holds this target, so that small voltage changes get only the answer of the excitation system to a reference that drifts back toward the old reactive output. Outside the band, the unit's reactive reference moves with the voltage at the slope $K_D$. The structure follows the regulator's reading of P.O.~7.4 (p.~90). The procedure specifies no response inside the band. Holding the reactive output there is one implementation that it permits, not one that it prescribes, and the model assumes it for all 107 units. The gains are assumptions, chosen on the record. The response is a knife edge: $K_D = 2.25$ let the voltage overshoot and trip Granada at 12:26:50, and $K_D = 3.0$ held the voltage near 404~kV and removed the rise. A slope of 2.5 to 2.7 reproduces the record. These trials were made on the model before its final changes. On the calibrated case, changes of the slope by $\pm20$\,\% give the same picture (Table~\ref{tab:robustdyn}). This partial response is in line with the report's finding that the southern units delivered about a third of their reference absorption at 12:32 and 12:33 \cite[Figs.~4-2 and 4-3]{entsoe26}.

\paragraph*{A pump near SS in voltage control}
The pump of the pumped storage plant tied to the Guillena 220~kV node, 28~km from SS, has no reactive range in the load flow (it is pumping 258~MW at zero reactive power), so a P.O.~7.4 controller on it does nothing. In the calibrated case, it regulates its terminal voltage with its exciter, and an under-excitation limit of the integral kind caps its absorption at 30~Mvar more than at 12:24 \cite{ieee4215}. With it, SS follows the record's reaction to the reactor switchings: the two reactors switched off at 12:24:30 and 12:24:39 raise SS by 9.9~kV in the model and 8.7~kV in the record, and the five reactors of 12:26:54 to 12:28:01 lower it by 3.9~kV against 2.2~kV \cite[Fig.~2-62]{entsoe26}. Without the pump in voltage control, the voltage rises too far, and Granada trips at 12:27:14 (Table~\ref{tab:robustdyn}). Without the limit, in an earlier trial, the pump held SS at its 12:24 value and the voltage sagged 3 to 9~kV below the record after 12:28 \cite[Figs.~2-62 and 4-78]{entsoe26}. The control mode and the limit are assumptions. They stand for the voltage support near SS that the model lacks, much as an equivalent stood for the support near NWS in an earlier version of the case.

\paragraph*{Loads}
Loads in Spain and Portugal draw
\begin{equation}
P = P_0 \Bigl(\frac{V}{V_0}\Bigr)^{0.79}(1 + \Delta f), \qquad Q = Q_0 \Bigl(\frac{V}{V_0}\Bigr)^{2} - Q_h,
\label{eq:load}
\end{equation}
with frequency in per unit and $Q_h$ the held source of the distribution network. The exponent 0.79 is the report's load model~2 (Table~4-25, p.~293). Loads elsewhere are 40\% constant power, 30\% constant current, and 30\% constant impedance in active power and constant impedance in reactive power. With (\ref{eq:load}), the Spanish load falls when the voltage falls. A step of 1~MW in Spanish generation therefore moves the export by more than 1~MW once the voltages settle. This is a loop between export, voltage, and load that appears in the report's curves \cite[Figs.~2-21 and 4-84]{entsoe26}, and it returns in Section~\ref{sec:mech}.

\paragraph*{Tap changers}
All transformers that feed the distribution loads carry tap changers with a band of 0.99 to 1.01~pu, a first step 65~s after the voltage leaves the band and further steps every 35~s, steps of 0.625\%, and a voltage lag of 3~s. These are typical values and are assumptions. Delays of 90/60~s and 120/60~s changed the voltage at SS by less than 0.2~kV RMS.

\paragraph*{Embedded solar that trips on overvoltage}
Every Spanish load carries embedded solar equal to 18.8\% of its active power, which is the report's 4,447~MW of producing solar below 1~MW set against the Spanish load (Section~4.3.3.2). A part of it trips when the load bus voltage stays above a threshold for a time, in four stages from 1.02~pu for 5~s to 1.065~pu for 1~s, and reconnects four minutes after the voltage is back below the threshold, (the stages are an assumption; the four-minute reconnection and the link to high transmission voltage are the report's, pp.~281 to 288). A trip raises the net load at constant power and unity power factor. The stage settings and shares are assumptions. The report's 317~MW net load increase of event~1 is not scheduled, because the load model and these trips produce it.

\paragraph*{Stabilizers}
The stabilizer settings in Spain, Morocco, France, and the other countries were tuned to bring the damping of the main electromechanical modes toward the values in the report and the estimates from the PMU record. These settings, like the other machine and control parameters that the report does not give, are assumptions. The match is not exact. At 12:24, two modes of the model, at 0.37 and 0.62~Hz, have slightly negative damping. They stay small in the calibrated case and become positively damped by 12:26, as the voltage rises. In the model, the swing modes are damped while the voltage is high and weakly or negatively damped while it is low, which agrees with the swings that follow when the voltage is brought down (Section~\ref{sec:whatif}). A case that stays at the 12:24 state does not stay quiet (Section~\ref{sec:layers}).

\paragraph*{The HVDC link}
The converter at Santa Llogaia controls its ac voltage, its set point from 12:05 (V-mode, report p.~258, set point in Table~2-2). The converter at Baixas is also in voltage control in the model, as an equivalent of the voltage support of the French network near Baixas, which the model's network lacks. The two converters run at 1,000~MW toward France. Their damping controls have the structure of the report (Table~4-8). The gain on active power is the report's 2,500~MW/Hz per link, 5,000~MW/Hz for the two links together. The gains on reactive power and the filter time constants are tuned in the model (assumption).

\paragraph*{Overvoltage relays}
The plants of trip events 3 to 5 of Table~3-1, 93 units of the model at Granada, Badajoz, Segovia, Huelva, and Seville (substations in Table~3-3, p.~144), carry an overvoltage relay on the node named in the report. A relay trips its unit when the voltage stays above a stage threshold for its time, plus 50~ms, and a stage that has picked up resets only when the voltage falls below 95\% of its threshold (99\% for the Granada relays). With this reset, a relay that the first swing after event~4 carries over its setting stays picked up while the voltage swings back. Settings come from Section~3.2.1.3 of the report where it gives them and are assumptions otherwise. The Granada relay is discussed in Section~\ref{sec:tricky}.

\subsection{Load-Frequency Control and the Exchanges}\label{sec:exch}

The simulation program has no automatic generation control. Without it, the exchanges of Spain and Portugal drift with their net load. On the day, the aFRR acted throughout the event (for Spain \cite[Fig.~2-25b]{entsoe26}). The calibrated case therefore carries stand-ins for the aFRR of each area, as piecewise-linear changes of generation set from the model's error against the report's exchange figures. In Spain, the change acts on 35 gas, hydro, and combined cycle units north of latitude 39$^\circ$N, so as not to touch the voltage-critical south, in proportion to their output. The ramps of the generation schedule between 12:26:40 and 12:29 are timed on the record of SS (assumption). The change in Spain follows the knots 0, $-36$, $-86$, $-214$, $-215$, $-158$, $-158$~MW at 12:24:30 to 12:27:30 in steps of 30~s, then $-60$, $-2$, $-42$, $-152$, $-135$, and $-122$~MW at 12:28, 12:29, 12:30, 12:31, 12:32, and 12:32:40. In Portugal, the change is $+180$~MW from 12:24:30 to 12:30 and is removed by 12:31:30. These stand-ins are assumptions in the form and in the units chosen. They are the smallest changes found that keep the exchange with France inside the reading band of the report's curve \cite[Fig.~2-55]{entsoe26}.

\begin{figure}[!t]
\centering
\includegraphics[width=\columnwidth]{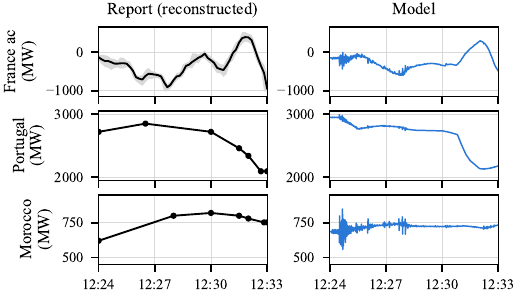}
\caption{Exchanges from Spain on the three interconnections from 12:24:00 to the Granada trip: the report's figures as reconstructed (left; ac flow to France from \cite[Fig.~2-55]{entsoe26} with its reading band shaded, Portugal from \cite[Fig.~2-24]{entsoe26}, Morocco from \cite[Fig.~2-25a]{entsoe26}) and the calibrated case (right), on identical axes. The HVDC link to France carries a further 1,000~MW.}
\label{fig:flows}
\end{figure}

Table~\ref{tab:exch} compares the exchanges and Fig.~\ref{fig:flows} the flows to France.

\begin{table}[!t]
\centering
\caption{Exchanges of Spain, Calibrated Case and Report (MW)}
\label{tab:exch}
\setlength{\tabcolsep}{1.6pt}
\begin{tabular}{@{}lcc lcc lcc@{}}
\toprule
\multicolumn{3}{c}{France} & \multicolumn{3}{c}{Portugal} & \multicolumn{3}{c}{Morocco} \\
\cmidrule(lr){1-3}\cmidrule(lr){4-6}\cmidrule(l){7-9}
Time & Model & Rep. & Time & Model & Rep. & Time & Model & Rep. \\
\midrule
12:25:00 & 808 & 702 & 12:24:00 & 2,949 & 2,722 & 12:24:00 & 686 & 622 \\
12:27:30 & 453 & 218 & 12:26:30 & 2,809 & 2,850 & 12:26:30 & 728 & 732 \\
12:29:00 & 684 & 748 & 12:30:00 & 2,735 & 2,720 & 12:30:00 & 722 & 820 \\
12:31:00 & 789 & 793 & 12:31:30 & 2,264 & 2,460 & 12:31:30 & 723 & 800 \\
12:32:00 & 1,280 & 1,384 & 12:32:00 & 2,141 & 2,340 & 12:32:00 & 714 & 780 \\
12:32:50 & 645 & 465 & 12:32:40 & 2,151 & 2,095 & 12:32:40 & 723 & 758 \\
\midrule
RMS & \multicolumn{2}{c}{198} & & \multicolumn{2}{c}{95} & & \multicolumn{2}{c}{64} \\
\bottomrule
\multicolumn{9}{@{}p{0.95\columnwidth}@{}}{\footnotesize Report: France \cite[Fig.~2-55]{entsoe26}, Portugal \cite[Fig.~2-24]{entsoe26}, and Morocco \cite[Fig.~2-25a]{entsoe26}. France: ac and HVDC, 10~s means, the HVDC at 1,000~MW in both; the RMS is of the ac flow. Portugal and Morocco read from figures that span 9:00 to 12:33, so their times are uncertain by about 30~s and their values by about 30~MW.}
\end{tabular}
\end{table}

\subsection{The Switching Schedule}

The schedule applies the events of Table~\ref{tab:seq} at their report times: the reactor trips of 12:24:30 and 12:24:39, the two line closings, the five reactors of 12:26:54 to 12:28:01, and the exchange changes. Its other elements follow. Assumptions are named.
\begin{itemize}
\item The aFRR stand-ins of Spain and Portugal of Section~\ref{sec:exch}.
\item The temporary rise of the net Spanish load from 12:25 to 12:29:30 is not scheduled. The report attributes about 69\% of it to embedded solar dropping out (Table~4-22), and the load model and the embedded solar trips produce it in the run.
\item Pumped storage in Spain rises by 283~MW between 12:24 and 12:32, linearly, balanced by Spanish solar. The timing and the total are assumptions. The report gives the pumping shed at 12:33, 2,756~MW (Table~3-9).
\item The renewables above 5~MW lose 400~MW from 12:27 to 12:32, balanced by generation in France, which stands for the downward balancing reserve and the schedule changes.
\item The schedule change of 12:30 raises Portuguese generation by 650~MW against French generation (the model's value and split are assumptions, and the report gives a change of 0.4 to 0.5~GW, p.~223).
\item The Spanish load rises by 300~MW from 12:29:30 to 12:32:00, from \cite[Fig.~2-12]{entsoe26} read by eye (assumption on its spread over 463 loads and its shape).
\item The renewables above 5~MW lose 500~MW more from 12:32:00 to 12:32:48, not balanced, as on the day (p.~224). The report notes events 2a and 2b in the same period. The units are taken south of latitude 39$^\circ$N (assumption), and 78.8~MW of it comes from three generators at Granada's 400~kV substation between 12:32:24 and 12:32:48 \cite[p.~226, Fig.~4-11]{entsoe26}.
\item The reactive absorption at the Granada substation falls from 165 to 96~Mvar between 12:32:12 and 12:32:56 \cite[p.~226, Fig.~4-9]{entsoe26}. This is applied as four capacitive steps of 17.25~Mvar on the Granada 220~kV node, an equivalent of the plants' reduced absorption.
\end{itemize}
The generation losses from event~3 onward are produced by the relays and not scheduled. Event~4 is imposed only in the cascade runs that say so (Section~\ref{sec:cascade}).

\subsection{The Simulation}

All load flows, time runs, sensitivities, and modal scans use PhaST, a general purpose transient stability program \cite{phast}. The calibrated case is one continuous run from 12:24:00. It uses the trapezoidal rule at 120 steps per second and stores its full state at twelve instants from 12:25:00 to 12:33:15, so that studies of a later stretch can restart from a stored state with a changed schedule. The sensitivities and the modal analysis of Sections~\ref{sec:layers} and \ref{sec:predict} are computed at stored states with the slow controls held at their values at that instant. The runs past the Granada trip (Section~\ref{sec:cascade}) are full runs from 12:24:00 that store the state at up to 27 instants, from 12:32:50 to 12:33:50.

\subsection{What Made the Event Hard to Simulate}\label{sec:tricky}

The first runs of the voltage event failed in instructive ways. They are described here because the same difficulties will meet anyone who simulates an overvoltage event.

\paragraph*{Voltage regulators that are too good}
In the first runs, every synchronous unit held its terminal voltage with its exciter, as planning models usually assume. The voltage at SS rose by 1~kV between 12:25 and 12:27:30 against 15~kV in the record \cite[Fig.~2-62]{entsoe26}. The model fits the record only if the units followed reactive references under P.O.~7.4, slowly and incompletely, in line with the report (pp.~211--212, Figs.~4-2 and 4-3). The plant controller (\ref{eq:po74qref})--(\ref{eq:po74int}) was added for that reason.

\paragraph*{The band rule is a cliff}
A first version applied the regulator's band rule literally: hold the reactive output inside 405 to 410~kV and absorb at least 15 to 30\% of the maximum active power above 410~kV. With full compliance, the voltage at SS never passed about 406~kV, against 419~kV at 12:27:30 in the record \cite[Fig.~2-62]{entsoe26}. With no response at all, it ran away within 20~s of the 12:24:30 reactor trip. The record sits between the two. The droop form with a dead band was adopted because it keeps the band of the procedure and lets the degree of response be set by one slope, and that slope is a knife edge (above).

\paragraph*{Regional gains move the level, not the shape}
Tuning the reactive response by region moved the voltages of the region for the whole run, and the shape stayed. A southern slope of 1.5 or 2 times the others' lowered SS at 12:27:30 to 416 or 411~kV, close to the record's 419~kV, but lowered it at 12:30 to 404 or 399~kV against 414~kV \cite[Fig.~2-62]{entsoe26}. Moving part of the distribution networks' reactive source to the 220~kV side of their transformers in Andalusia made SS stiffer against the reactor switchings but raised its level, and with three quarters moved the case lost its operating point. The shape of the voltage follows the events and the local support. The level follows the slow controls.

\paragraph*{A ringing hidden by the averages}
An earlier version of the case matched the 30~s means of the record well and still carried an oscillation of 0.56~Hz and 30 to 39~kV peak to peak at SS from 12:27 on, which a 10~s high-pass of the voltage showed. A modal scan located it in the integral loops of the plants that follow the forced oscillation of the first episode. The oscillation also biased the mean voltage at SS. Removing it cut the SS error from 8.6 to 3.5~kV before any other change. The calibrated case has none of these loops, because its inverters hold their power through the plant controllers above.

\paragraph*{A wider angle costs the damping}
Moving 1,000 to 1,300~MW more generation into Andalusia brought the SS--SF angle to 68$^\circ$ in the load flow, with capacitors in Andalusia to hold the voltages at the report's levels. Every such case was unstable from a flat start: an oscillation of 0.22 to 0.28~Hz, the east--centre--west inter-area mode, grew from about 12~s on and was carried by the Moroccan hydro units. The real system carried around 80$^\circ$ from SS to the Spanish terminal of the HVDC link (p.~253), so the model represents something too weakly, most likely the Moroccan system, whose units and controls are not public. The calibrated case keeps the smaller shift, with 75$^\circ$ to that terminal at 12:24.

\paragraph*{A relay that sees a transient the model cannot}
The Granada transformer tripped on a 220~kV voltage of 242.9~kV, 1.104~pu, against an instantaneous setting of 110\%. The report notes that the steady 220~kV voltage was lower and that a transient on one phase lasting a few milliseconds reached the setting (p.~146). A phasor model cannot reproduce a transient of 5~ms on one phase, so the calibrated case uses an equivalent definite-time stage fitted to the model. The model's Granada 220~kV voltage is 1.0639~pu, 234.1~kV, at the recorded trip time. But the same node peaks at 1.0718~pu at 12:27:45, on the crest of the model's rise, which is 5 to 6~kV high at SS. A setting that would trip at 12:32:57.2 is therefore exceeded at 12:27 already. The equivalent is set just above that crest, 236~kV or 1.0727~pu for 1.0~s with a reset at 99\%. The voltage reaches it at 12:33:02.6, and the transformer trips at 12:33:03.6, 6~s after the record. The time of the first trip is therefore calibrated and is not an independent prediction of the model. The result is the mechanism of the rise, which does not depend on this setting (Table~\ref{tab:robustdyn}). In the what-if studies (Section~\ref{sec:whatif}), this setting leaves the case little margin, so they report the peak Granada voltage against it as well as the trip.

\paragraph*{The same base, different machine data}
A case built for the oscillation episodes, with the same network and loads, lost most of the rise when it was run through the voltage event. A comparison of the two dynamic data files, one group of records at a time, located the difference in the data of the synchronous machines and their controls and not in the simulation program. A model tuned well for one phenomenon can be quietly wrong for another, and each paper of this study carries its own calibrated case.

\paragraph*{Scans and time runs disagree}
A sensitivity or an eigenvalue computed at a stored state freezes the slow controls, the band of P.O.~7.4, the tap changers, and the relays at their values at that instant. In the time run, they move. The rule adopted, as in the companion paper, was that the static tools suggest and the time runs decide. Section~\ref{sec:predict} returns to this point.

\subsection{What the Model Can and Cannot Claim}\label{sec:claims}

The calibrated case reproduces the voltages of the three sites with RMS errors of 3.1~kV or less from 12:24:00 to 12:32:57, and the last minute at SS within 0.7~kV. It does so with one tuned plant controller, with named equivalents for the voltage support near SS, for the Granada relay, for the French network near Baixas, for the location of generation within the regions, and for the aFRR of Spain and Portugal, and with inputs for the events whose cause is not known. It can show which sources of reactive power drove the rise in the model and what would have stopped it there, and it can test whether a given index would have warned on the model. It cannot show that a named plant behaved in a given way. Its findings are findings in the model, which may not reflect in every respect what actually happened.

Four limits are stated here and carried through the paper. First, SS runs up to 6~kV above the record around 12:27:30, and the five reactors of 12:26:54 to 12:28:01 lower it by 3.9~kV against 2.2~kV \cite[Fig.~2-62]{entsoe26}. Second, the generation pattern within the regions is an assumption. The angle between the south and the north is checked only from SS to the Spanish terminal of the HVDC link and only over the last minute. At 12:24, it is 75$^\circ$ in the model, below the 80$^\circ$ or so that the report gives for the conditions before the oscillations. Third, the Granada trip comes 6~s late, at 12:33:03.6. Fourth, after the Granada trip the runs of Section~\ref{sec:cascade} depend on assumed relay settings and on a phasor model during a loss of synchronism, without out-of-step relays. They are used to test the nature of the cascade, not to reproduce it.

\section{The Mechanism of the Fast Ascent}\label{sec:mech}

This section answers questions Q1 to Q4. It first writes the reactive balance that any explanation must satisfy, then identifies the sources of the surplus, shows on counterfactual runs that, in the model, the control mode of the synchronous units decided how far the voltage rose, and closes with the positive feedback of the last minute.

\subsection{The Reactive Balance of a Region}

Take a region of the network, here mainland Spain, and sum the reactive power at its buses. At every instant
\begin{equation}
Q_{\mathrm{G}} + Q_{\mathrm{C}} + Q_{\mathrm{ch}}(V) = Q_{\mathrm{L}}(V) + Q_{\mathrm{sh}}(V) + Q_{\mathrm{X}}(I) + Q_{\mathrm{tie}},
\label{eq:balance}
\end{equation}
where $Q_{\mathrm{G}}$ is the output of the synchronous units, $Q_{\mathrm{C}}$ that of the converter plants and the HVDC converters, $Q_{\mathrm{ch}}$ the charging of lines and cables, $Q_{\mathrm{L}}$ the reactive load including the distribution networks, $Q_{\mathrm{sh}}$ the absorption of the connected reactors less the output of capacitors, $Q_{\mathrm{X}} = \sum 3 I^2 X$ the series reactive losses of lines and transformers, and $Q_{\mathrm{tie}}$ the reactive export over the ties. Charging, reactors, and impedance loads vary with $V^2$. Series losses vary with the square of the current. The rest are set by controls.

An event that raises the left side or lowers the right side at a given voltage creates a surplus $\Delta Q_s$. The voltage then rises until the terms that grow with the voltage absorb it. To first order,
\begin{gather}
\Delta V \approx \frac{\Delta Q_s}{K_Q}, \nonumber\\
K_Q = \frac{\partial (Q_{\mathrm{L}} + Q_{\mathrm{sh}} + Q_{\mathrm{X}} + Q_{\mathrm{tie}} - Q_{\mathrm{ch}})}{\partial V} - \frac{\partial (Q_{\mathrm{G}} + Q_{\mathrm{C}})}{\partial V},
\label{eq:stiff}
\end{gather}
where the derivatives are taken with the controls in the state they are actually in. The quantity $K_Q$ is the reactive stiffness of the region, in Mvar per kV. A unit that regulates its voltage contributes a very large term to $K_Q$, because it absorbs whatever the network surplus requires until it reaches a limit. A unit that holds its reactive output contributes nothing. A unit under the controller (\ref{eq:po74qref}) contributes nothing inside the band and a term proportional to $K_D$ outside it, and that term arrives only at the rate $R_{\max}$. The passive terms are modest. A reactive load of $Q_{L0}$ contributes $2Q_{L0}/V$ at first, and nothing once the tap changers have restored the distribution voltage. Connected reactors contribute $2Q_{\mathrm{sh}}/V$, and line charging subtracts $2Q_{\mathrm{ch}}/V$. At a given power transfer, the current falls as the voltage rises, so the series losses subtract about $2Q_{\mathrm{X}}/V$, and the tie export depends on the neighbors' voltages as well. In the estimates below, $Q_{\mathrm{X}}$ and $Q_{\mathrm{tie}}$ are held at their values at the instant, and their changes with the flows are counted in the surplus $\Delta Q_s$, as in the balance of Fig.~\ref{fig:balance}.

\begin{example}
The report gives short circuit powers of about 5.5 to 17.5~GVA at the Spanish 400~kV pilot nodes \cite[Fig.~2-91]{entsoe26}. For a local surplus $\Delta Q$ at a node of short circuit power $S_k$, the voltage rises by about $\Delta V/V \approx \Delta Q/S_k$. With $S_k = 7.5$~GVA, a surplus of 300~Mvar raises the voltage by 4\%, or 16~kV at 400~kV. That is the rise at Granada from 12:32:12 to 12:32:56 (400.6 to 417.2~kV). The short circuit power assumes that the voltage sources behind the machines hold their internal voltage. If the machines also hold their reactive output, the effective stiffness is lower still and the same rise needs a smaller surplus.
\end{example}

\subsection{Voltage Control by Reactive Set Point Makes the Network Softer}

The following proposition makes the last remark precise. Linearize the load flow, eliminate the angles with $\Delta P = 0$, and write the reduced reactive power equations as
\begin{equation}
\Delta Q = J_R\,\Delta V, \qquad J_R = J_{QV} - J_{Q\theta}J_{P\theta}^{-1}J_{PV},
\label{eq:jr}
\end{equation}
over the buses whose voltages are free. A bus of a unit that regulates its voltage is not in this set. A bus of a unit that holds its reactive output is.

\setcounter{proposition}{2}\begin{proposition}\label{prop:soft}
Let $J_R$ over the load buses $L$ and the generator buses $G$ be symmetric and positive definite. Then, for every load bus $k$, the voltage sensitivity $\partial V_k/\partial Q_k$ with the units of $G$ holding their reactive output is at least as large as with the same units holding their voltages. The inequality is strict if and only if $A_{GL}A_{LL}^{-1}e_k\ne 0$, in the partition of the proof, that is, if a reactive injection at bus $k$ changes the reactive output of the units of $G$ when they hold their voltages.
\end{proposition}

\begin{IEEEproof}
Partition $J_R$ into the blocks $A_{LL}$, $A_{LG}$, $A_{GL}$, and $A_{GG}$. With the units regulating voltage, $\Delta V_G = 0$ and the sensitivities of the load buses are $A_{LL}^{-1}$. With the units holding reactive output, $\Delta Q_G = 0$ and the sensitivities are the $LL$ block of $J_R^{-1}$, which is $(A_{LL} - A_{LG}A_{GG}^{-1}A_{GL})^{-1}$. Since $A_{GG}^{-1}$ is positive definite, $A_{LL} - A_{LG}A_{GG}^{-1}A_{GL} \preceq A_{LL}$, and the inverse reverses the order. The diagonal entries of the larger matrix are at least those of the smaller. For the strict part, the Woodbury identity gives $(A_{LL} - A_{LG}A_{GG}^{-1}A_{GL})^{-1} - A_{LL}^{-1} = A_{LL}^{-1}A_{LG}\,C^{-1}A_{GL}A_{LL}^{-1}$, with $C = A_{GG} - A_{GL}A_{LL}^{-1}A_{LG}$ the Schur complement of $A_{LL}$ in $J_R$, which is positive definite. The $k$th diagonal entry of the difference is $x^{\top}C^{-1}x$ with $x = A_{GL}A_{LL}^{-1}e_k$, which is positive if and only if $x\ne 0$.
\end{IEEEproof}

\emph{Observations:} The symmetry assumption holds approximately for transmission networks with a high ratio of reactance to resistance near a flat angle profile. It is used here only to make the sign of the effect certain. The size of the effect is computed on the model in Section~\ref{sec:predict}. The proposition says that a fleet that controls reactive power instead of voltage turns its buses from voltage sources into load buses from the point of view of a surplus, and that every bus near them becomes more sensitive. When $J_A$ is indefinite, as on the Iberian model, the sensitivity with the units holding their output is not bounded below in this way and can change sign (Section~\ref{sec:layers}). The proposition therefore gives the direction of the effect for a positive definite $J_A$ only. On the model, the same surplus produced a much larger rise than a planning model with voltage regulating units would predict (Section~\ref{sec:predict}).

\subsection{Where the Surplus Came From}

\begin{figure}[!t]
\centering
\includegraphics[width=\columnwidth]{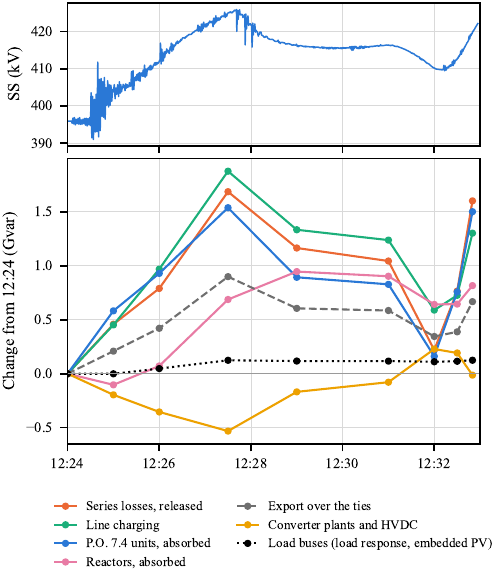}
\caption{Reactive balance of mainland Spain in the calibrated case, change from 12:24 of the terms of (\ref{eq:balance}) at the nine stored states, signed so that a positive change adds to the surplus (series losses released, charging) or absorbs it (units under P.O.~7.4, reactors, export). Upper panel: the voltage at SS (model).}
\label{fig:balance}
\end{figure}

In the model, the surplus that drove the rise had five sources. Their sizes are computed from (\ref{eq:balance}) at the nine stored states of the calibrated case, from the bus voltages, taps, and switched shunts, with the output of the units as the residual of each bus, and shown in Fig.~\ref{fig:balance}. The balance closes within rounding once the change of reactive power at the load buses, the load response and the embedded solar, is counted. From 12:24 to 12:27:30, the series reactive losses fell by 1.69~Gvar as the corridors unloaded, and the line charging rose by 1.88~Gvar with the voltage. The units under P.O.~7.4 absorbed 1.54~Gvar more, the reactors 0.69~Gvar, and the export over the ties took 0.90~Gvar. By 12:32:50 the same terms are 1.60, 1.30, 1.50, 0.82, and 0.67~Gvar. The unloading of the corridors, item~2 below, was the largest source in the model, apart from the charging that the higher voltage itself brings.

\paragraph*{1. The actions against the oscillations, 12:20 to 12:26}
Three reactors of about 400~Mvar in all were switched off and four 400~kV lines were closed (Table~\ref{tab:seq}). A 400~kV line generates about 60~Mvar per 100~km at nominal voltage. The closings alone therefore added a few hundred megavars of charging, less the losses of the flow they took. The operators took these actions to support the falling voltages of the oscillation episodes and to raise the damping. When the oscillation ended, the surplus they created remained, and only part of it was taken back by the five reactors of 12:26:54 to 12:28:01. By 12:24, in the model, the system was set up for a rise (Q3).

\paragraph*{2. Corridors that unloaded below their natural load}
The net reactive power absorbed by a line is
\begin{equation}
Q_{\mathrm{line}} = \frac{P^2 X}{V^2} - B V^2, \qquad \frac{\partial Q_{\mathrm{line}}}{\partial P} = \frac{2PX}{V^2},
\label{eq:qline}
\end{equation}
for a short line with series reactance $X$, total susceptance $B$, and a flow $P$ near unity power factor. It absorbs above the surge impedance loading $P_{\mathrm{SIL}} = V^2\sqrt{B/X}$ and generates below it. Every megawatt that leaves a loaded corridor releases reactive power.
\begin{example}
A 400~kV circuit of 300~km with 0.3~$\Omega$/km and 3.8~$\mu$S/km has $X = 90~\Omega$, a charging of 182~Mvar, and a natural load of 570~MW. At 700~MW, it absorbs a net 94~Mvar. At 400~MW, it generates a net 92~Mvar. A double circuit corridor that unloads from 1,400 to 800~MW thus moves by 372~Mvar from absorbing to generating, at constant voltage.
\end{example}
On April 28, the long corridors from the south west carried the solar output toward the center, the north, Portugal, and France. The fall of the exchange with France from 866 to 190~MW between 12:24 and 12:28, the cut of the export to Portugal at 12:30, and the cut of southern renewables in the last minute all unloaded these corridors. The report notes the effect (p.~223), and the steepest rise of the last minute is at the Andalusian end of them \cite[Figs.~4-8 to 4-10]{entsoe26}.

\paragraph*{3. Renewables at fixed power factor}
A plant at a fixed inductive power factor absorbs $Q = P\tan\varphi$. A cut $\Delta P$ removes the absorption $\Delta P\tan\varphi$. Utility solar in Spain ran near a power factor of 0.994 \cite[Fig.~2-87]{entsoe26}, with $\tan\varphi \approx 0.11$. The cut of about 0.9~GW from 12:27 to 12:32:48 removed about 100~Mvar of absorption directly. The direct effect is therefore modest. The larger effect of the same cuts is through item~2, because the cuts were concentrated in the south and unloaded the corridors. In the model, the net reactive output of the converter plants and the HVDC converters changes by at most 0.53~Gvar from its value at 12:24, against 1.69~Gvar for the series losses (Fig.~\ref{fig:balance}).

\paragraph*{4. Load, tap changers, and embedded solar}
At a high voltage, the loads absorb more reactive power, which helps, but the tap changers restore the distribution voltage within one to two minutes and take the help away. The disconnection of embedded solar raises the net load drawn from the transmission grid. More load draws more current through the transformers and the lines, which absorbs reactive power. It also changes the balance of active power and therefore the flows on the corridors. The net effect on the voltage depends on where the load is and where the balancing generation is. In the model, the net change at the load buses adds at most 0.13~Gvar of surplus (Fig.~\ref{fig:balance}). In the calibrated case, the net load rise of 12:25 to 12:29 and of the last minute is produced by the load model and the embedded solar trips, not scheduled (Section~\ref{sec:model}).

\paragraph*{5. The plants that tripped}
The Granada plants absorbed about 160~Mvar at 12:24 and about 96~Mvar at 12:32:56 \cite[Fig.~4-9]{entsoe26}. Their trip removed that absorption and their 355~MW of output, which further unloaded the corridors out of Andalusia. Each later trip of a plant at a fixed inductive power factor did the same.

\subsection{The Control Mode Decided the Outcome}

The counterfactual runs of Table~\ref{tab:cf} separate the capability of the units from the way they were controlled. They are full runs of the calibrated case from 12:24 with the same events and schedule, and only the plant controllers of the Spanish synchronous units are changed. In ``AVR only'' (W1 of Section~\ref{sec:whatif}), all 107 controllers of the form (\ref{eq:po74qref})--(\ref{eq:po74int}) are removed, so every unit regulates its terminal voltage. In ``full compliance'' (W2b), every controller has a slope $K_D$ of 5, with the integral gain five times and the rate limit four times those of the calibrated case, as a stand-in for units that apply the band rule of P.O.~7.4 fully and quickly (assumed form).

\begin{table}[!t]
\centering
\caption{Voltage at SS Under Three Forms of Unit Control (kV)}
\label{tab:cf}
\setlength{\tabcolsep}{3pt}
\begin{tabular}{@{}lcccc@{}}
\toprule
Time & Record & Calibrated & AVR only & Full compl. \\
\midrule
12:25:00 & 403.9 & 403.6 & 399.4 & 400.7 \\
12:27:30 & 419.0 & 424.8 & 410.6 & 402.5 \\
12:32:00 & 409.6 & 410.2 & 409.2 & 395.9 \\
12:32:56 & 421.9 & 421.8 & 414.3 & 408.9 \\
Granada trip & 12:32:57.2 & 12:33:03.6 & none$^{*}$ & none$^{*}$ \\
\bottomrule
\multicolumn{5}{@{}p{0.95\columnwidth}@{}}{\footnotesize Full runs of the calibrated case from 12:24. $^{*}$No Granada trip to 12:33:16, the time of event~4, which is not imposed in these runs. AVR only: 0.76~GW trips at 12:26:56. 5~s means. Record: \cite[Figs.~2-62 and 4-78]{entsoe26}.}
\end{tabular}
\end{table}

With every Spanish unit on plain voltage regulation (AVR only), the Granada relay does not trip, and after 12:28:20 the voltage at SS stays between 408 and 415~kV to 12:33:16. Before that, a swing near 0.42~Hz carries SS between 366 and 437~kV and trips 0.76~GW, including the plants of event~4 (Section~\ref{sec:whatif}). Full and fast compliance with the band rule at a slope of 5 keeps Granada's 220~kV node at or below 1.069~pu, and nothing trips. SS swings by 45 to 59~kV peak to peak at 0.46~Hz from 12:26:45 to 12:32:15, between 367 and 427~kV, and the swing dies out in the last minute (Section~\ref{sec:whatif}). The two differ from the calibrated case only in the plant controllers. The record lies between full compliance and no response, close to the calibrated case. The report's figures of the units' delivered absorption, about 35\% of the reference in the south at 12:32 and 12:33, place it at the same point as the model.

The conclusion, in the model, is that the units had the capability to hold the voltage, and that their under excitation limiters would not have stopped them. Their control mode and the degree of compliance with it decided how far the voltage rose. This answers Q2 for the synchronous fleet. For the reactors, the answer is simpler: 5,600~Mvar were not connected, and switching them is a manual action that takes minutes per device (Section~\ref{sec:whatif}).

\subsection{Why the South and the Center Rose Most}

The rise was largest in the south west and the center, smaller in the north west and Catalonia, and smallest in Galicia and Portugal \cite[Figs.~2-72 to 2-80, 3-2, and 3-6]{entsoe26}. The model has the same order within Spain. By 12:27:30, the 400~kV buses rose by 27 to 30~kV on average in the center, the south east, and the south west, by 13 to 15~kV in the north west and Galicia, and by 7~kV in Catalonia. Portugal rises by 18~kV in the model. Three features of the operating point explain it in the model. The south had the most solar and the fewest synchronous units on line, so the reactive stiffness $K_Q$ of (\ref{eq:stiff}) was lowest there. The south had a particularly low fraction of its reactors connected (p.~207). The corridors that unloaded start in the south west, so the surplus of item~2 appeared there. Portugal and the north west had more hydro and gas units on line and their voltages were lower to begin with. The same features also explain why some southern buses were low while others were high at 12:32, for example a south-eastern 400~kV node at 397.1~kV and SS at 409.1~kV (p.~224). A voltage profile that is uneven within a region means that a single regional set point, or a single regional action, cannot correct it. It needs local actions at the buses that are high (Section~\ref{sec:whatif}).

\subsection{The Last Minute: A Positive Feedback Through Protection}

At 12:32:00, the voltages were within range. The last minute then added three effects in quick succession. The renewables above 5~MW lost about 0.5~GW in 48~s, mostly in the south, which unloaded the corridors (item~2) and removed absorption (item~3). The plants of events 2a and 2b cut or tripped. The voltage rose at 22.6~kV per minute at Granada. In the model, the P.O.~7.4 controls, with their band and their slow ramp, did not respond within the minute, and no reactor was switched.

From 12:32:57, in the model, the rise fed itself through the protection. Let the trip of a plant $j$ remove the reactive absorption $\Delta Q_j\ge 0$ and the active output $\Delta P_j\ge 0$, both counted as positive amounts removed. The voltage at the relay of the next plant $r$ then moves by
\begin{equation}
\Delta V_r \approx S^{Q}_{rj}\,\Delta Q_j - S^{P}_{rj}\,\Delta P_j,
\label{eq:cascade}
\end{equation}
where $S^{Q}_{rj} = \partial V_r/\partial Q_j$ and $S^{P}_{rj} = \partial V_r/\partial P_j$ are sensitivities of the load flow to the injections at $j$, with the controls in their actual mode. For a plant at the sending end of a loaded corridor, $S^{P}_{rj}<0$, so the second term is positive. It carries the corridor unloading of item~2. When $\Delta V_r$ exceeds the distance of relay $r$ to its threshold, $r$ trips and the step repeats. The cascade continues as long as each trip pushes at least one more relay over its threshold. In the record \cite[Fig.~4-78]{entsoe26}, SS rose by 2.7~kV in the 3~s after the Granada trip, and in the model by 3.1~kV. The plants of Badajoz, Segovia, Huelva, and Seville followed within 20~s. Equation (\ref{eq:cascade}) is the basis of the margin proposed in Section~\ref{sec:predict}: the distance of each relay from its threshold, divided by the sensitivity of its voltage to the next expected loss of absorption.

\begin{figure}[!t]
\centering
\includegraphics[width=\columnwidth]{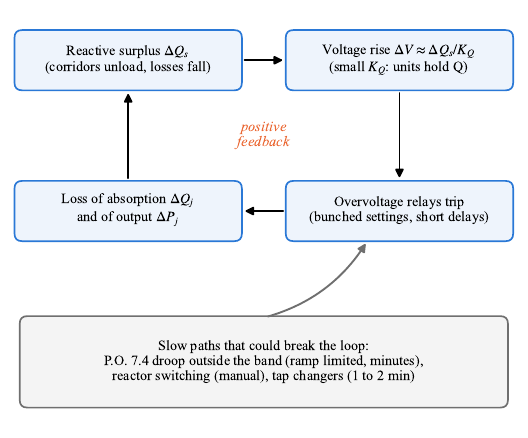}
\caption{The positive feedback of the last minute. Each trip removes reactive absorption and unloads the corridors, which raises the voltage at the next relay.}
\label{fig:loop}
\end{figure}

\subsection{Summary of the Mechanism}

The model simulations show no evidence of a loss of load flow solvability during the voltage event. The model's network was far from any nose of its PV curves, and the network equations kept their solution through the cascade that followed (Section~\ref{sec:cascade}). It was a slow accumulation of a reactive surplus that the voltage controls did not absorb, followed by a positive feedback through overvoltage protection. The surplus came from actions that were right for the oscillations and wrong for the voltage, from corridors that unloaded below their natural load, and from renewables that cut their output at fixed power factor. The units that could have absorbed it were controlling their reactive output to slow references, so the network was much softer than a model with voltage regulating units would show. The protection of converter plants and of a transformer, set close to the operating voltage, turned the soft, high voltage into a cascade. These are findings in the model, which may not reflect in every respect what actually happened.

\section{The Three Layers}\label{sec:layers}

This section evaluates the indicators of the three tests of Part~A on the calibrated case. It does not verify all the sufficient conditions of the theorems. All numbers are results of the synthetic model.

\subsection{Layer 1: Negative Self-Regulation, Restored Only by the Droop Outside the Band}

\emph{Computational convention.} All numbers of this subsection come from the full lossy network, not from a lossless approximation. $J_R$ is the reduced $Q$--$V$ Jacobian of the whole network at the stored state, in per unit of reactive power per unit of voltage magnitude on 100~MVA, with the loads at constant power, as in Q--V modal analysis \cite{gao92}. It is not symmetric. The value reported as $\lambda_{\min}$ is the real part of its smallest-magnitude eigenvalue whose mode lies mainly (more than half its participation) in Iberia. The analytical results of Part~A are exact for the symmetric, lossless case, so these eigenvalues are their numerical counterpart, not an application of the theorems. The direct evidence on stability is the slow loop itself, $-K(M_{\mathcal B} + \dots)$, whose eigenvalues are computed on the nonsymmetric loop matrix with the actual split of the units in and out of their band.

In the model, at 12:24, the 400~kV network carried 13.5~Gvar of line charging and the 220~kV network 3.7~Gvar, at light flows. The reduced Jacobian $J_R$ with every unit under P.O.~7.4 holding its reactive output has one negative eigenvalue, $-0.11$~pu on a base of 100~MVA, the lossy counterpart of a negative natural self-regulation in Part~A. Its mode is spread over the whole Spanish network (participation of Iberia 0.99). The eigenvalue stays between $-0.08$ and $-0.11$~pu at every instant examined from 12:24 to 12:32:50 (Table~\ref{tab:l1track}). With the units regulating their voltages instead, the smallest Iberian eigenvalue of $J_R$ is $+0.31$ to $+0.37$~pu over the same instants. The sign of the response changes with the picture: a cut of 100~MW of southern converter output raises the voltage at SS by 0.6 to 1.0~kV with the units regulating and lowers it by 1.7 to 2.5~kV with the units holding their reactive output.

By Theorem~1 of Part~A, the equilibrium of the units would be unstable if they were all inside their band. Linearized with all 107 units inside the band, the slow loop of P.O.~7.4 has its slowest mode at $+0.024$ to $+0.037$~s$^{-1}$, a doubling time of 19 to 29~s. Linearized with all units on the droop, the same mode is stable, $-0.022$ to $-0.031$~s$^{-1}$.

Along the calibrated case, the units are never all inside. Each unit's band applies to the voltage of its own control point, and these voltages are spread: 7 to 52 of the 107 units are inside the band at the instants of Table~\ref{tab:l1track}, and the others below or above it, on the droop. With this actual split, the droop acting only on the units outside the band, the slowest mode of the slow loop is $-0.005$ to $-0.029$~s$^{-1}$, a time constant of 35~s to 3.5~min. The linearization of the full dynamic model agrees at ten of twelve instants from 12:25:00 to 12:33:15: searched near zero, it finds no unstable slow mode. The exceptions are 12:32:00, when the most units are inside their band, and 12:32:30. At 12:32:00, it has one real mode at $+0.007$~s$^{-1}$, a doubling time of 1.7~min. It is the collective mode of the loop: the references of all 107 units move in the same direction in its eigenvector. The same mode is at $-0.004$~s$^{-1}$ at 12:31:00 and about neutral, at $+0.0004$~s$^{-1}$, at 12:32:30. The full model thus places it 0.001 to 0.014~s$^{-1}$ above the reduced loop, which leaves out the tap changers, the embedded solar, and the limits of the ramps. At the rate of 12:32:00, a departure grows by a half in one minute. The rise of the last minute follows the surplus, but how much of the surplus projects onto this mode was not computed, so the mode may have added to the rise. The stability rests on the droop slope $K_D$, an assumption fitted to the record (Section~\ref{sec:model}). With half the fitted slope, the actual split is unstable at eight of the nine instants, at $+0.004$ to $+0.012$~s$^{-1}$, and with a quarter at all nine, at $+0.011$ to $+0.024$~s$^{-1}$.

So, in the model, the rise did not start from an unstable equilibrium, although the slow loop came close to one around 12:32:00. The band removed the restoring force of the network and of the units inside it, and the only restoring contribution of the modeled control loops left was the droop of the units outside their band. On the fitted case, that force kept the slow loop stable by a small margin. In the linearizations of the full model, the loop became marginal or weakly unstable for a short time around 12:32:00, and let the voltage follow the surplus with time constants of 35~s to 3.5~min. Layer~2 is where that force proved too weak and too slow.

\begin{figure}[!t]
\centering
\includegraphics[width=\columnwidth]{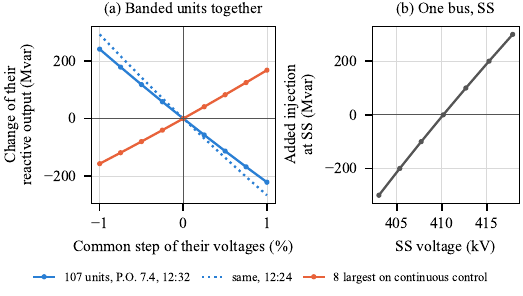}
\caption{Collective and single-bus Q--V curves at states of the calibrated case (model, full load flows). (a) Change of the total reactive output of the 107 units under P.O.~7.4 when their terminal voltages are stepped together, the other machines regulating, at 12:32:00 and 12:24:00, and of the other 99 with the eight largest on continuous control. (b) Added reactive injection at SS against its voltage at 12:32:00, the units holding their output.}
\label{fig:cqv}
\end{figure}

\emph{The lower side of the Q--V curve.} In simple terms, the negative eigenvalue means that, seen from the units under P.O.~7.4 holding their output, the model's network operated on the lower side of its Q--V curve. Fig.~\ref{fig:cqv}(a) shows it with full load flows at states of the calibrated case. The terminal voltages of the 107 units are stepped together, the other machines regulate, and each load flow is solved. Raising their voltages by 1\,\% lowers the reactive power the units must supply, by 221~Mvar at 12:32:00 and 267~Mvar at 12:24:00, and lowering them raises it. On the normal side of a Q--V curve, a higher voltage needs more reactive support, not less. With the eight largest of these units on continuous control, the other 99 see the normal side again, $+168$~Mvar per 1\,\%, as Theorem~1 and Corollary~1 of Part~A predict. At a single bus, the curve is on the normal side: at SS, 100~Mvar of added injection raises the voltage by 2.5~kV (Fig.~\ref{fig:cqv}(b)). The lower side shows only when the units are taken together, which is why single-bus Q--V curves and indices gave no warning in the model.

\emph{Robustness of the sign.} Table~\ref{tab:robust} perturbs the 12:24 case one factor at a time, solves the load flow, and evaluates the smallest eigenvalue of $J_A$. It stays negative in every case, at $-0.10$ to $-0.15$~pu, while the smallest Iberian eigenvalue with the units regulating stays at $+0.26$ to $+0.33$~pu.

\begin{table}[!t]
\centering
\caption{Robustness of the Natural Self-Regulation at 12:24 (Model)}
\label{tab:robust}
\setlength{\tabcolsep}{3pt}\footnotesize
\begin{tabular*}{\columnwidth}{@{\extracolsep{\fill}}lcc@{}}
\toprule
Case (Spain) & $\lambda_{\min}(J_A)$ & $\lambda_{\min}(J_N)$ \\
 & pu & Iberian, pu \\
\midrule
Calibrated case & $-0.11$ & 0.31 \\
Load $\mp5$\,\% & $-0.11$ / $-0.11$ & 0.30 / 0.31 \\
Line charging $\mp5$\,\% & $-0.11$ / $-0.11$ & 0.29 / 0.32 \\
Line reactance $\mp5$\,\% & $-0.10$ / $-0.12$ & 0.33 / 0.27 \\
Solar and wind $-3$ / $+2$\,\% & $-0.10$ / $-0.12$ & 0.33 / 0.28 \\
Three more reactors, south & $-0.11$ & 0.29 \\
Constant-admittance loads & $-0.15$ & 0.26 \\
Pump near SS on P.O.~7.4 & $-0.11$ & 0.31 \\
\bottomrule
\end{tabular*}
\par\smallskip\parbox{\columnwidth}{\footnotesize One factor at a time on the 12:24 load flow, solved with taps and switched shunts fixed. Load: active and reactive power of the Spanish loads. Line charging and reactance: Spanish lines. $\pm10$\,\% load and line changes did not converge from the 12:24 state and are not given.}
\end{table}

\emph{Robustness of the mechanism in full runs.} The static test above holds the operating point of 12:24. Table~\ref{tab:robustdyn} changes one fitted assumption at a time and runs the whole event: the droop slope $K_D$ of all 107 units by $\pm 20$\,\%, the pump near SS back under P.O.~7.4 (its under-excitation limiter removed, as before the voltage control was fitted), 150~Mvar more or less fixed reactor at SS and at Granada 400~kV in the 12:24 operating point with the load flow solved again, 1~GW of converter output moved from Andalusia back to the center, the exchange-tracking stand-ins for the aFRR of Spain and Portugal removed, and the equivalent Granada relay at 1.080~pu instead of 1.0727~pu. Layer~1 is evaluated at the instants of Table~\ref{tab:l1track} before the Granada trip, since after it the network has lost the tripped units. In every case, $J_A$ stays negative, at $-0.08$ to $-0.18$~pu. The slow loop with the actual split stays stable except at some instants of two cases. It grows at up to $+0.004$~s$^{-1}$ with the weaker droop, and, without the exchange tracking, at $+0.017$~s$^{-1}$ at 12:31:00 and $+0.008$~s$^{-1}$ at 12:32:00. The changes that weaken the reactive support (weaker droop, the pump not regulating, less reactor, generation moved north) bring the trip to 12:25:40 to 12:27:14. Where the run reaches 12:28:30, SS is then 27 to 30~kV higher. More reactors also bring the trip earlier, to 12:26:17, but in another way. The slow loop stays stable, at $-0.016$~s$^{-1}$ or below, but the lower voltage weakens the damping of the swing modes, and a swing near 0.4~Hz of up to 82~kV peak to peak at SS carries Granada over its setting. With the stronger droop, and without the exchange tracking, Granada stays below its setting to 12:33:16, but SS swings by about 50~kV peak to peak. Without the exchange tracking, SS ranges from 365 to 416~kV, which the record does not show. A relay at 1.080~pu changes nothing before the trip and delays it by 10~s. Every change but the relay setting worsens the fit, from 3.1~kV RMS at SS to 15 to 30~kV.

\begin{table*}[!t]
\caption{Robustness of the mechanism to the fitted assumptions. One assumption changed at a time on the calibrated case, full run of the event. Layer~1 at the instants of Table~\ref{tab:l1track} before the Granada trip: smallest eigenvalue of the reduced Q--V Jacobian with the P.O.\,7.4 units holding their output ($J_A$, 100\,MVA base) and the largest real part of the slow P.O.\,7.4 loop with the actual split of the units inside and outside their band. Fit: RMS error of the SS 400\,kV voltage against the record \cite[Figs.~2-62 and 4-78]{entsoe26}, 12:24 to 12:32:57. None: no trip to 12:33:16. $^{a}$To 12:26:10, where the run stops converging. $^{b}$With a swing at SS (text).}\label{tab:robustdyn}
\centering\small\begin{tabular}{lrrrrl}
\hline
Assumption change & Fit SS & $J_A$ range & Slow loop & Units & Granada trip \\
 & (kV) & (pu) & (1/s) & in band & \\
\hline
None (calibrated case) & 3.1 & $-0.11$ to $-0.08$ & $-0.0048$ & 7--52 of 107 & 12:33:03.6 \\
P.O.\,7.4 droop slope $K_D\times0.8$ & 30.2 & $-0.11$ to $-0.09$ & $+0.0044$ & 16--39 of 107 & 12:26:16.2 \\
P.O.\,7.4 droop slope $K_D\times1.2$ & 18.7 & $-0.13$ to $-0.09$ & $-0.0127$ & 1--48 of 107 & none$^{b}$ \\
Pump near SS on P.O.\,7.4, not in voltage control & 25.2 & $-0.11$ to $-0.10$ & $-0.0021$ & 17--35 of 107 & 12:27:13.6 \\
Reactors $+300$\,Mvar (SS, Granada 400\,kV) & 27.1 & $-0.11$ to $-0.08$ & $-0.0159$ & 8--17 of 107 & 12:26:17.5$^{b}$ \\
Reactors $-300$\,Mvar (SS, Granada 400\,kV) & 15.0$^{a}$ & $-0.10$ & $-0.0075$ & 19--34 of 107 & 12:25:40.2 \\
1\,GW of Andalusian generation back to the center & 27.6 & $-0.09$ to $-0.08$ & $-0.0066$ & 12--40 of 107 & 12:26:02.2 \\
aFRR stand-ins (exchange tracking) removed & 26.9 & $-0.18$ to $-0.10$ & $+0.0169$ & 0--48 of 107 & none$^{b}$ \\
Granada relay 1.080\,pu instead of 1.0727\,pu & 3.1 & $-0.11$ to $-0.08$ & $-0.0048$ & 7--52 of 107 & 12:33:13.5 \\
\hline
\end{tabular}
\end{table*}

\emph{Stabilizer gains, half the droop, and the relay settings.} Six more full runs answer three questions (Table~\ref{tab:sens2}). The case depends on the stabilizer gains outside Iberia, which are an assumption (Section~\ref{sec:model}), in both directions. With half the gains, a swing at 0.22~Hz of the east-center-west mode grows from the start and reaches 63~kV peak to peak at SS by 12:25:08, when a crest lasts long enough to trip Granada. SS then stays at 444 to 450~kV. With one third of the gains, a swing at 0.23~Hz reaches 60~kV by 12:25:10, Granada's voltage stays over its setting for 1~s at 12:25:12, and the run stops converging at 12:25:52. With double the gains, a swing at 0.37~Hz reaches 68~kV within the first 40~s. Granada's voltage stays over its setting for 1~s near 12:26:10, SS rises to about 444~kV, and the run stops converging at 12:29:08. The record shows none of these swings, and the fit is lost in all three runs. The smallest eigenvalue of $J_A$ stays negative with half and with double the gains, so the sign of Layer~1 does not depend on these gains. The rest of the voltage event cannot be judged from runs that swing this much. It can be studied only with gains that keep the inter-area modes damped.

With half the fitted droop slope, the slow loop with the actual split is unstable at 12:24 and 12:25, at $+0.010$ and $+0.012$~s$^{-1}$, as the theory predicts. In the full run, Granada trips at 12:25:40, seven minutes before the record, and SS then runs up to 451~kV. The record rules out a droop that weak. Together with Table~\ref{tab:robustdyn}, this separates three statements. The negative eigenvalue of $J_A$ is robust in the model. The size of the stability margin and the time of the first trip depend on the droop slope. A slope 20\,\% away from the fitted one already misses the record by 19~kV RMS or more at SS.

The cascade case S1 (settings found, event~4 imposed; Section~\ref{sec:cascade}) was run with all overvoltage settings except the Granada equivalent shifted by $\pm 0.005$~pu, which keeps their spacing. With $+0.005$~pu, the first wave is smaller, 142 units and 4.6~GW by 12:33:19 instead of 5.9~GW. No further plant trips by 12:33:21.4, against 6.7~GW in all for S1 by then, and the total to 12:34 is 11.0~GW, against 10.7~GW. With $-0.005$~pu, 2.8~GW trips before event~4. The frequency passes 49~Hz at 12:33:18.1 instead of 12:33:19.4, and 7.6~GW has tripped after event~4 by 12:33:21.4 and 8.4~GW by 12:33:35, where the run stops converging. The lowest frequencies are 48.14 and 47.36~Hz, against 47.96~Hz for S1. Iberia loses synchronism in all three runs. In the model, a common shift of the settings moves the time and the size of the cascade, not its outcome.

\begin{table*}[!t]
\caption{Stabilizer Gains, Half the Droop, and Shifted Relay Settings (Model, Full Runs)}\label{tab:sens2}
\centering\footnotesize\setlength{\tabcolsep}{4pt}
\begin{tabular*}{\textwidth}{@{\extracolsep{\fill}}>{\raggedright\arraybackslash}p{5.0cm}r>{\raggedright\arraybackslash}p{4.3cm}l>{\raggedright\arraybackslash}p{4.0cm}@{}}
\hline
Change & Fit SS & Layer 1 before the trip & Granada trip & Outcome \\
 & (kV) & & & \\
\hline
None (calibrated case) & 3.1 & $J_A$ $-0.11$ to $-0.08$, loop stable & 12:33:03.6 & as calibrated \\
Stabilizers outside Iberia, double gains & -- & $J_A$ negative & near 12:26:10$^{b}$ & 77~kV swing at SS, SS to 444~kV, stops at 12:29:08 \\
Stabilizers outside Iberia, half gains & 31.3 & $J_A$ $-0.11$ to $-0.09$, loop stable & 12:25:08 & 63~kV swing at SS before the trip, then SS to 450~kV \\
Stabilizers outside Iberia, one third of the gains$^{a}$ & -- & -- & near 12:25:12$^{b}$ & inter-area mode unstable, stops at 12:25:52 \\
P.O.\,7.4 droop slope $\times 0.5$ & 31.4 & $J_A$ $-0.11$ and $-0.10$, loop unstable ($+0.010$ and $+0.012$~s$^{-1}$) & 12:25:40 & SS to 451~kV after the trip \\
Cascade S1, settings $+0.005$~pu & -- & as S1 & 12:33:03.6 & 4.6~GW by 12:33:19, 11.0~GW in all, 48.14~Hz \\
Cascade S1, settings $-0.005$~pu & -- & as S1 & 12:33:03.6 & 2.8~GW before event~4, 8.4~GW after it to 12:33:35, 47.36~Hz \\
\hline
\end{tabular*}
\par\smallskip\parbox{\textwidth}{\footnotesize Swing: largest at SS, peak to peak. $^{a}$One half in Morocco. $^{b}$Read from the voltage at the relay.}
\end{table*}

\begin{table*}[!t]
\centering
\caption{Layer~1 Along the Calibrated Case (Model)}
\label{tab:l1track}
\setlength{\tabcolsep}{3pt}\footnotesize
\begin{tabular*}{\textwidth}{@{\extracolsep{\fill}}lcccccccc@{}}
\toprule
Time & \multicolumn{2}{c}{Smallest eigenvalue of $J_R$ (pu)} & Units & \multicolumn{4}{c}{Slow loop, slowest mode (s$^{-1}$)} & $dV_{\mathrm{SS}}/dQ$ \\
\cmidrule(lr){2-3}\cmidrule(lr){5-8}
 & units hold Q & units regulate & in band & all in band & actual split & half droop & all on droop & kV/100~Mvar \\
\midrule
12:24:00 & $-0.11$ & 0.31 & 17 & $+0.037$ & $-0.017$ & $+0.010$ & $-0.022$ & 2.60 \\
12:25:00 & $-0.10$ & 0.32 & 35 & $+0.034$ & $-0.010$ & $+0.012$ & $-0.025$ & 2.51 \\
12:26:00 & $-0.10$ & 0.34 & 30 & $+0.031$ & $-0.008$ & $+0.010$ & $-0.027$ & 2.40 \\
12:27:30 & $-0.08$ & 0.37 & 7 & $+0.025$ & $-0.029$ & $-0.002$ & $-0.031$ & 2.07 \\
12:29:00 & $-0.09$ & 0.36 & 20 & $+0.026$ & $-0.013$ & $+0.006$ & $-0.030$ & 2.16 \\
12:31:00 & $-0.09$ & 0.36 & 26 & $+0.026$ & $-0.005$ & $+0.010$ & $-0.030$ & 2.22 \\
12:32:00 & $-0.10$ & 0.34 & 52 & $+0.030$ & $-0.007$ & $+0.011$ & $-0.027$ & 2.48 \\
12:32:30 & $-0.09$ & 0.35 & 49 & $+0.028$ & $-0.009$ & $+0.009$ & $-0.029$ & 2.42 \\
12:32:50 & $-0.08$ & 0.37 & 15 & $+0.024$ & $-0.014$ & $+0.004$ & $-0.031$ & 2.26 \\
\bottomrule
\end{tabular*}
\par\smallskip\parbox{\textwidth}{\footnotesize $J_R$: reduced Jacobian of the whole network at the run's state, loads at constant power; ``hold Q'': the units under P.O.~7.4 as PQ buses; ``regulate'': all synchronous units as PV buses. Smallest Iberian eigenvalue, 100~MVA base. Units in band: of 107, by the voltage of their control point. Slow loop: the slowest mode of (\ref{eq:po74int}) linearized with all units inside the band (Theorem~1), with the actual split (the droop on the units outside the band), with the actual split and half the fitted droop, and with all units on the droop. $dV/dQ$ at SS with the units holding Q.}
\end{table*}

The magnitude depends on the case. On an earlier version of the calibrated case, with an SS--SF angle of 43$^\circ$ instead of 61.8$^\circ$ and a faster loop ($K_I = 0.03$), the same eigenvalue was $-0.14$ to $-0.15$~pu and the slow mode $+0.04$ to $+0.08$~s$^{-1}$. The sign is the same on both. The calibrated case starts at 12:24, and the states before the oscillation episodes are not part of it.

\emph{What would have restored it.} By Corollary~1 of Part~A, moving the largest units to continuous voltage control removes the negative eigenvalue from the sensitivity block of the units left banded. On the calibrated case, with the largest units taken by rating from the 107 in service (20.9~GVA), three units (3.1~GVA) leave it at $-0.01$ to $-0.04$~pu, five units (4.8~GVA) bring it to $-0.01$ to $+0.03$~pu, and eight units (6.4~GVA) move it to $+0.02$ to $+0.06$~pu at all nine instants. On the earlier version, the switch also came at 6.4~GVA. In the model, about a third of the capacity under P.O.~7.4 on continuous control would have made the equilibrium inside the band stable. By Corollary~2, a uniform slope inside the band does the same with all units inside it: the smallest stabilizing slope is 1.2 to 1.9\,\% of the unit's rating per 1\,\% of voltage at the nine instants, well below the fitted droop outside the band.

\emph{The revised procedure of 2025.} The revision \cite{po74rev25} replaces the step obligation by a $Q$--$U$ characteristic for synchronous units of up to $\pm30\,\%$ of $P_{\max}$ outside a target band of 400 to 405~kV, with no requirement inside it, and adds a voluntary mode with a voltage set point and no dead band. Nothing changes inside the band, so with all units inside it the slow loop is unchanged, $+0.024$ to $+0.037$~s$^{-1}$. With the band of 400 to 405~kV and a characteristic that reaches its full range 10~kV outside the band (a slope of 12 per unit of rating, an assumption, against the fitted 2.7), the actual split puts 6 to 31 units inside the band, and the slow loop decays at $-0.052$ to $-0.091$~s$^{-1}$, a time constant of 11 to 19~s, against 35~s to 3.5~min under the procedure of 2000. The revision strengthens the edge (Layer~2) and with it the restoring force of Layer~1, but leaves the band without restoring force unless the voluntary set-point mode is taken up widely.

\emph{The record supports the picture.} Along the calibrated run, the voltage spent most of the event at or above the upper edge of the band, where Layer~2 decides. Two what-if runs bracket the role of the band (Section~\ref{sec:whatif}). With a faster loop on the same units, the voltage leaves the band sooner. With the band closed to a point, Granada does not trip, although a swing grows at the end of the run. Two runs with no exogenous event at all, no switching and no change of generation or exchange, test whether the loop drifts by itself. In these two runs, the HVDC link also keeps the control mode it had before 12:09, with ac emulation. In both runs, a swing at 0.61~Hz grows from the start, as the negative damping at 12:24 predicts (Section~\ref{sec:model}). It turns into a swing at 0.38~Hz that reaches about 60~kV peak to peak by 12:26:30. The swing does not need the loop, because it grows with the loop held as well. With the P.O.~7.4 loop held ($K_I = 0$, N2), the 30~s mean of SS stays at 394 to 396~kV to the end. With the loop active (N1), it stays within 1~kV of its start until 12:25:30, before the swing is large, and then falls to 373~kV while the swing lasts. In the model, the loop does not raise the mean voltage by itself. Under a large swing, it lowers it. In the calibrated case, the rise of the voltage damps it. The rise of the calibrated case is driven by the exogenous surplus, as the restated Layer~1 implies. With the five largest units on continuous control and the full schedule (VC5), the fit to the record \cite[Figs.~2-62 and 4-78]{entsoe26} is worse. The root mean square error at SS is 20.0~kV against 3.1~kV, SS swings by 40 to 56~kV peak to peak from 12:28, and it is 408.7~kV at 12:32:56. Granada does not trip by 12:33:16. Six further runs put only part of the 107 units on continuous control and leave the others in the band: the three nuclear units (3.1~GVA), the eight largest units (6.4~GVA), the nine pumped storage units (3.4~GVA), the 25 nuclear and conventional units (7.8~GVA), and two random sets of 27 units (6.1 and 5.8~GVA). All six fit the record about as poorly as VC5, with root mean square errors at SS of 16.8 to 19.6~kV. In all six, SS swings by about 40 to 45~kV peak to peak in a typical 10~s window from 12:28, at 0.38 to 0.45~Hz, and Granada does not trip by 12:33:16. In the model, even 3~GVA on continuous control is enough to excite a swing that the record does not show, so the record favors banded operation of nearly all the units. This holds for these arrangements and this model, whose swing damping at low voltage may itself be part of the result.

\subsection{Layer 2: The Edge Was Too Weak and Too Slow}

In the model, above the band, the response came from the droop of P.O.~7.4 and a slow set-point loop, a response over minutes. The converter plants were at fixed power factor and gave nothing. Section~\ref{sec:margins} shows how far the absorption margins of the responding units were used by the last minute. The what-if runs (Section~\ref{sec:whatif}) test the layer.
\begin{itemize}
\item \emph{A faster loop is worse.} With the gain of the P.O.~7.4 loop five times higher and its ramp limit raised fourfold (W13a), Granada trips at 12:25:24.1, more than seven minutes earlier than in the calibrated case. Scaling all the gains of the loop together does not change the sign of its modes, so the earlier trip is a nonlinear effect, most likely of the higher ramp limit and the faster movement of the references across the band, and not an instability of the slow loop.
\item \emph{Removing the band stabilizes.} With the band closed to a point at 407~kV and the droop always active (W13b), Granada does not trip. A swing near 0.6~Hz then grows to 65~kV peak to peak at SS by the end.
\item \emph{More capacity at the edge holds the voltage.} Static compensators of 300 to 900~Mvar in total at SS, Granada, and Guadame (W9) prevent the trip, with SS at 402 to 406~kV at 12:32:56 against 422~kV in the calibrated case. All units on their own voltage regulators (W1) prevent the Granada trip too, with a swing of up to 70~kV and 0.76~GW of other trips. A fast outer band on the units above 415 to 425~kV (W8) helps little: Granada trips 2 to 17~s later than in the calibrated case.
\item \emph{Full compliance needs a moderate slope.} The droop of P.O.~7.4 at a slope of 5 with a faster loop (W2b) prevents the trip, with swings of up to 59~kV at SS. At a slope of 10, the same loop oscillates at SS by up to 70~kV peak to peak and carries Granada over its setting at 12:25:07, which is the condition on the speed and gain of the loop of Part~A.
\end{itemize}

\subsection{Layer 3: The Settings Let the Staircase Run}

Section~\ref{sec:cascade} reruns the minute after the Granada trip with three sets of overvoltage settings. With the settings the report found (S1, 1.089~pu for 1.5~s at 400~kV and 1.10~pu for 1.5~s at 220~kV), 5.9~GW trips 1.5~s after event~4, Iberia falls out of step, and 10.7~GW has tripped in all. With the Spanish requirement of 1.10~pu at 400~kV and 1.15~pu at 220~kV for 1~s (S2), 3.8~GW trips before Iberia falls out of step, and 5.9~GW in all by 12:33:38, where the run stops converging. With the Portuguese requirement of 1.20~pu for 5~s and 1.25~pu for 0.1~s (S3), nothing trips. The settings of S1 lie within about 0.01~pu of each other, less than the rise of 11 to 51~mpu that a single trip event causes (below), so Corollary~3 of Part~A is violated from the first trip. The settings of S3 are not reached at all, which is the case Corollary~4 describes: a higher level protects as long as it is not reached, but it does not by itself space the settings.

\emph{The certificate on the model.} The certificate of Theorem~3 of Part~A is evaluated at 12:33:15 (555~s), after the Granada trip and before event 4, the trip of the Badajoz plants imposed at 12:33:16.443. The three runs are identical up to then. The margins of the 514 relays to their lowest stage are at least 2.2~mpu and 34~mpu in the median for S1, 79~mpu in the median for S2, and 137~mpu for S3. With steps from the network block of the linearized model, the machines' states held and the injections of 12:24 (an assumption), the certificate admits one trip (25~MW) for S1, also with the step increased by a quarter, and none for S2 and S3. By the loss of synchronism, the runs trip 5.9~GW for S1 and 3.8~GW for S2. The static step is far too small. Event 4 raises the voltages of the relays by 11 to 51~mpu within 0.5~s, 25~mpu in the median, against at most 7~mpu for the largest static step of a single unit. The rise comes from the swing of the system after the loss of active power, which a network solution with the machines held does not contain.

With the measured rise as the step, the first stage of the certificate is close to the runs. Under S1, event 4 carries 190 relays over their settings, and 184 units, 5.9~GW, trip between 12:33:18.0 and 12:33:18.4, 1.5~s after event 4. Under S2, it carries 31, and 32 units (1.4~GW) trip in the first wave at 12:33:17.6 to 12:33:17.8, after the 1~s stage, followed by 50 units (2.4~GW) a second later. Under S3, it carries none, in line with the run, in which none trips. These are first-wave estimates from the step of one disturbance. They are not verified bounds over all histories, timings, operating states, and configurations, and the first wave of S1, 5.9~GW, is the result of this run, not a bound on the cascade. For the Iberian model, the step bound of the certificate must therefore be the dynamic peak within the relay delay, as Part~A states. On the model, it is more than three times the largest static step in the median, and up to seven times.

\emph{The dynamic step by group.} To measure the step directly, the run with relays only on the recorded trips is restarted from its state at 12:33:15, before event 4, and the 514 relay plants are tripped one geographic group at a time, ten groups of 0.4 to 4.1~GW, with no other event. Within 1.5~s, the delay of the first stage, the trip of one group raises the voltages at the relays of the other groups by 9 to 47~mpu in the median and by at most 84~mpu, 10 to 87~mpu per GW tripped and 31~mpu per GW in the median over the groups. Event~4, 0.73~GW, gave 34~mpu per GW, so the restarts agree with it. The five groups of the south west, 0.4 to 2.2~GW each, raise the other relays by 35 to 47~mpu in the median, against a median margin of 34~mpu under the settings found. With these steps, under S1 the trip of any of them would carry many relays of the other groups over their settings, while the groups in the east and the south east, 9 to 10~mpu, would carry few.

The network block of the dynamic model stays far from singular through all of these runs (Section~\ref{sec:nosaddle}).

\subsection{Summary}

At 12:24, all three conditions failed on the model. The natural self-regulation of the lightly loaded network was negative, and the units inside the band held their output, so the only restoring contribution of the modeled control loops was the droop of the units outside their band, a thin margin on the fitted case. The edge obligation was too weak and too slow for the surplus of the last minutes. The protection settings were bunched below the voltage that an escape would reach. The layers act as successive barriers, and the what-if runs show their different reach. Meeting Layer~2, with compensators, with all units on voltage control, or with the droop without a band, prevents the trip, the last two with large swings. A faster loop inside the band makes it come sooner. Meeting Layer~3 with the Portuguese settings stops the staircase after the Granada trip.

\section{Reactive Margins From 12:24 to 12:32:57}\label{sec:margins}

Voltage security on the low side is usually stated as a reactive reserve: the extra reactive power that the generators near a load center can still produce before they reach their limits. On the high side, the corresponding quantity is the absorption reserve. This section defines it in three layers and follows it through the event.

\subsection{Three Layers of Absorption Margin}

For a unit $i$ with reactive output $Q_i$, define
\begin{align}
M^{\mathrm{cap}}_i &= Q_i - Q^{\mathrm{cap}}_{\min,i}(P_i, V_i), \label{eq:mcap}\\
M^{\mathrm{req}}_i &= Q^{\mathrm{req}}_{i}(V_i) - Q_i, \label{eq:mreq}\\
M^{\mathrm{dyn}}_i(\tau) &= \min\bigl(M^{\mathrm{cap}}_i,\; \textstyle\int_0^{\tau} \dot Q_i^{\max}\,dt\bigr). \label{eq:mdyn}
\end{align}
The capability margin $M^{\mathrm{cap}}$ is the distance to the under excitation limit or, for a converter plant, to its reactive limit at its present output. The requirement margin $M^{\mathrm{req}}$ is the distance to the absorption that P.O.~7.4 requires at the present voltage. With absorption counted negative, it is positive when a unit absorbs more than required and negative when it absorbs less, which the report shows for the southern units at 12:32 and 12:33 \cite[Figs.~4-2 and 4-3]{entsoe26}. The dynamic margin $M^{\mathrm{dyn}}(\tau)$ is an estimate of the part of the capability that the unit's control would deliver within a time $\tau$, given its control mode and rate limits. It is the deliverable absorption under the assumed controls, not a guaranteed reserve: a rate limit bounds how fast a control can act, not what it will deliver. For a unit in plain voltage regulation, it is taken equal to $M^{\mathrm{cap}}$ within a second, although such a unit uses only as much of it as the voltage asks for. For a unit under the controller (\ref{eq:po74qref})--(\ref{eq:po74int}), it is zero inside the band and limited by $R_{\max}$ outside it. For a plant at a fixed power factor, it is zero.

The same three layers apply to the reactors. The capability is all reactors installed and not connected. The dynamic margin within $\tau$ is the reactors that the operators would switch within $\tau$. For manual switching and a $\tau$ of one minute, it is close to zero.

The margins are summed by region and by class of device. Region sums are weighted by the voltage sensitivity of the bus where the absorption would act to the bus whose voltage matters, so that 100~Mvar in Galicia is not counted as help for Granada:
\begin{equation}
M_{k}(\tau) = \sum_i \frac{S^{Q}_{ki}}{S^{Q}_{kk}}\,M^{\mathrm{dyn}}_i(\tau),
\label{eq:mweighted}
\end{equation}
where $S^{Q}_{ki} = \partial V_k/\partial Q_i$ from (\ref{eq:jr}) and $k$ is the bus of interest, for example the 400~kV node of Granada.

\subsection{The Margins Through the Event}

Table~\ref{tab:margins} gives the capability margin and the reactive output of each class of device in mainland Spain and in the south, at 12:24, 12:27:30, 12:29, 12:32, and 12:32:50, from the calibrated case. The south is taken as the units south of latitude 38.5$^\circ$N, without the weighting of (\ref{eq:mweighted}). The capability of a synchronous unit is its lower reactive limit in the load flow. The capability of a converter plant is a power factor of 0.98 inductive at its present output, as in the report (assumption). The HVDC converters and the reactors not connected are not in the table. The report gives 5,600~Mvar of reactors not connected at the blackout.

\begin{table*}[!t]
\centering
\caption{Capability Margin and Reactive Output in Mvar, Mainland Spain and South (Calibrated Case)}
\label{tab:margins}
\begin{tabular}{@{}lccccc ccccc@{}}
\toprule
 & \multicolumn{5}{c}{Capability margin $M^{\mathrm{cap}}$} & \multicolumn{5}{c}{Reactive output $Q$ (negative = absorption)} \\
\cmidrule(lr){2-6}\cmidrule(lr){7-11}
Device class & 12:24 & 12:27:30 & 12:29 & 12:32 & 12:32:50 & 12:24 & 12:27:30 & 12:29 & 12:32 & 12:32:50 \\
\midrule
Synchronous units, P.O.~7.4 (58) & 3,329 & 2,254 & 2,745 & 3,200 & 2,242 & 451 & $-623$ & $-132$ & 323 & $-636$ \\
Embedded synchronous (50) & 3,898 & 3,403 & 3,586 & 3,866 & 3,453 & 236 & $-258$ & $-76$ & 204 & $-208$ \\
Converter plants (906) & 1,649 & 1,508 & 1,527 & 1,649 & 1,517 & $-1,313$ & $-1,524$ & $-1,439$ & $-1,290$ & $-1,319$ \\
Total Spain & 8,875 & 7,166 & 7,858 & 8,714 & 7,212 & $-626$ & $-2,405$ & $-1,647$ & $-763$ & $-2,163$ \\
\midrule
South, synchronous (6) & 528 & 317 & 414 & 490 & 329 & 66 & $-144$ & $-48$ & 28 & $-133$ \\
South, converter plants (219) & 736 & 751 & 737 & 731 & 670 & $-486$ & $-494$ & $-486$ & $-483$ & $-453$ \\
Total south & 1,264 & 1,068 & 1,151 & 1,221 & 999 & $-420$ & $-638$ & $-534$ & $-455$ & $-586$ \\
\bottomrule
\multicolumn{11}{@{}p{0.97\textwidth}@{}}{\footnotesize Number of units in parentheses. Converter capability at a power factor of 0.98 of the present output (assumption). The dynamic margin $M^{\mathrm{dyn}}$ within 60~s and the margins weighted to Granada are in Table~\ref{tab:wmargins}. Requirement margins $M^{\mathrm{req}}$ are given in the text. The 58 units include the pump near SS, which is not under P.O.~7.4. Units are located by their connection node, and three units without a location are left out.}
\end{tabular}
\end{table*}

The report gives the bounds of the picture, and the model agrees with them. The capability was large. In the model, the synchronous units and converter plants in Spain could have absorbed 7.2 to 8.9~Gvar more than they did at every instant, the synchronous units 5.7 to 7.2~Gvar and the converter plants 1.5 to 1.6~Gvar at a power factor of 0.98. The report puts the unused capability of the renewables in the south alone at 1,107~Mvar at 12:32 and 1,002~Mvar at 12:33 \cite[Figs.~4-2 and 4-3, p.~216]{entsoe26}. The reactors not connected amounted to another 5,600~Mvar. The requirement margin of the southern units was negative at 12:32 and 12:33, with 74 of 220~Mvar and 185 of 517~Mvar delivered \cite[Figs.~4-2 and 4-3]{entsoe26}.

The course of the margins follows the control mode. Between 12:24 and 12:27:30, the 58 transmission units move from producing 451~Mvar to absorbing 623~Mvar, and their capability margin falls by 1.1~Gvar. Between 12:29 and 12:32, as the voltage falls back into the band, they drift back to producing 323~Mvar, so that at 12:32 their capability margin is almost what it was at 12:24. The absorption gained at 12:27:30 has been given back before the last minute begins. In the last minute they absorb again, by 1.0~Gvar within 50~s, but their capability margin at 12:32:50 is still 2.2~Gvar. The embedded synchronous units follow the same course on a smaller scale. The converter plants absorb a steady 1.3 to 1.5~Gvar, and in the south their absorption falls from 483 to 453~Mvar in the last minute while their capability falls from 731 to 670~Mvar as their output falls, which is the loss of absorption with active power that a fixed power factor implies. In the model, at 12:32:50, the system had absorption capability of several gigavars and, in the south alone, about 1~Gvar. What it lacked was a control that would have used enough of it, where it counted, within the minute.

Table~\ref{tab:wmargins} takes the two further steps of (\ref{eq:mdyn}) and (\ref{eq:mweighted}). The dynamic margin within 60~s is read from the control modes of the calibrated case (assumption, as the controls themselves), at the voltage of the instant. It is the absorption that the droop asks for beyond the edge at that voltage, not the absorption that the units add while the voltage goes on rising. A unit under P.O.~7.4 contributes nothing while the voltage at its controlled bus is inside the band. Above the band, it contributes the absorption beyond the edge that its slope $K_D$ asks for at the present voltage, up to its capability, because its rate limit allows that within a minute. The converter plants at a fixed power factor contribute nothing. The weights $S^{Q}_{ki}/S^{Q}_{kk}$ are taken from the reduced Jacobian of Section~\ref{sec:predict} at the same instant, with the units under P.O.~7.4 regulating their voltages.

\begin{table}[!t]
\centering
\caption{Capability and Dynamic Margins (60~s), Unweighted and Weighted to Granada 400~kV and SS, in Mvar (Calibrated Case)}
\label{tab:wmargins}
\setlength{\tabcolsep}{3pt}
\begin{tabular}{@{}lccccc@{}}
\toprule
 & 12:24 & 12:27:30 & 12:29 & 12:32 & 12:32:50 \\
\midrule
$M^{\mathrm{cap}}$, Spain & 8,875 & 7,166 & 7,858 & 8,714 & 7,212 \\
\quad to Granada & 735 & 531 & 593 & 665 & 508 \\
\quad to SS & 1,303 & 946 & 1,065 & 1,172 & 913 \\
$M^{\mathrm{dyn}}(60~\mathrm{s})$, Spain & 11 & 745 & 323 & 30 & 267 \\
\quad to Granada & 0 & 62 & 21 & 2 & 26 \\
\quad to SS & 0 & 117 & 38 & 5 & 53 \\
\bottomrule
\multicolumn{6}{@{}p{0.95\columnwidth}@{}}{\footnotesize ``to Granada'', ``to SS'': weighted by (\ref{eq:mweighted}), weights from the reduced Jacobian at each instant. Dynamic margin from the P.O.~7.4 slopes above the band only (assumption).}
\end{tabular}
\end{table}

Weighting changes the picture by an order of magnitude. Seen from Granada's 400~kV node, the 7 to 9~Gvar of capability in Spain is worth 510 to 740~Mvar of capability at Granada itself, and seen from SS about 0.9 to 1.3~Gvar. The dynamic margin is smaller again. With the voltages inside the band at 12:24 and 12:32, the droop asked for almost nothing at the voltage of the instant, and at the peaks of 12:27:30 and 12:32:50, when the units above the band were responding, 26 to 62~Mvar weighted to Granada, well under one reactor. The units absorb more only as the voltage rises. From 12:32:00 to 12:32:50, the 107 units absorbed 1,340~Mvar more, which is 116~Mvar weighted to Granada and 186~Mvar weighted to SS, and SS rose by 9.7~kV. In the model, the capability on the map was large, the capability that counted for Granada was about half a gigavar, and the part of it that the droop asked for at the voltage of the instant was small throughout. This is the thin system that the predictive indices of Section~\ref{sec:predict} must detect, and on the model it was thin from 12:24 on.

\subsection{What the Margins Say}

On the model, the margins separate three questions that a single reserve number mixes. Was there capability? Yes, by a wide amount. Was it required? Partly, and the requirement was not fully met. Was it available within the time the event allowed? Only in part, and only after the voltage had risen. A monitoring display that showed only the capability margin would have shown a comfortable system until the first trip. A display of the dynamic margin weighted to the critical buses, (\ref{eq:mweighted}), would have shown a thin system from 12:24 on. This is the first ingredient of the predictive indices of the next section.

\section{The Cascade After the Granada Trip}\label{sec:cascade}

Within 22~s of the Granada trip, Spain lost a further 2.6~GW of generation, most of it to overvoltage protection (events 4 to 6b of Table~3-3 of the report, to 12:33:19), and 2.4~s later it separated from Continental Europe. The voltages and the flows changed in fractions of a second. Changes this fast suggest that the network equations themselves may have lost their solution. Section~\ref{sec:nosaddle} tests that question on the runs of this section and finds no evidence in the model that they did. This section shows what did decide the cascade.

\subsection{The Runs}

The calibrated case ends at the Granada trip because after it the record is shaped by trips whose causes and settings are only partly known (Section~\ref{sec:model}). The runs of this section continue the same case from 12:24 to 12:34:00 and change only what happens after the Granada trip. No generation loss after the Granada trip is scheduled, except event~4 where it is imposed, so that the relays decide. The runs do impose the recorded loss of load and the recorded trips of lines at their recorded times, whatever the frequency is in the run: 2.5~GW of pump shedding in Spain and Portugal from 12:33:19.0 to 12:33:21.2, the trips of the two lines to Morocco at 12:33:20.2 and 12:33:20.5, and the loss of the HVDC link at 12:33:24.0. These come after the first waves of trips. They affect the totals, the swings, and the lowest frequencies in Table~\ref{tab:cascade}. They are model results with labeled assumptions, and they are not fitted to the record after the Granada trip.

\subsection{Relays of the Recorded Trips Only}

In the first two runs, only the plants of events 3 to 5 carry overvoltage relays, at the settings of Section~\ref{sec:model}. In run~E1, nothing else is imposed. In run~E2, event~4, the Badajoz trip whose cause the report could not establish, is imposed at its recorded time of 12:33:16.443 as the loss of the 20 plants behind the Badajoz node. Table~\ref{tab:cascade} summarizes both.

Neither run collapses. In E1, the voltage after the Granada trip creeps up at SS, from 426.1~kV at 12:33:05 to 430.3~kV at 12:33:15, against 425.5 and 427.0~kV in the record \cite[Fig.~4-78]{entsoe26}, and the relays of events 4 and 5 trip at 12:33:19.2 to 12:33:20.8, about 3~s after the record's event~4, taking 1.3~GW. In E2, the imposed loss raises SS by 10.1~kV within 0.5~s, from 430.4 to 440.5~kV, against 427.6 to 432.6~kV within 1~s in the record \cite[Fig.~4-78]{entsoe26}, and the relays of event~5 take 1.2~GW within 1.5~s. The frequency stays at or above 49.77~Hz in both, and the ties to France stay closed. Each trip is a finite step of the voltage, and the cascade stops because the next relay's margin is larger than the step. The step of event~4 at SS in the model is about twice the recorded one. Runs S1 to S3 below start from the same step, and S1 and S2 are repeated with a smaller one.

\begin{table}[!t]
\centering
\caption{Runs Past the Granada Trip (Model)}
\label{tab:cascade}
\setlength{\tabcolsep}{2.5pt}\footnotesize
\begin{tabular}{@{}lccccc@{}}
\toprule
Run & Event 4 & Relays & Tripped & Lowest & Out of \\
 & & & (GW) & freq. (Hz) & step \\
\midrule
E1 & relay & events 3--5 & 1.3 / 1.3 & 49.86 & no \\
E2 & imposed & events 3--5 & 1.2 / 1.2 & 49.77 & no \\
S1 & imposed & as found & 6.7 / 10.7 & 47.96 & 12:33:19.1 \\
S2 & imposed & Spanish & 3.8 / 5.9$^{d}$ & 48.78 & 12:33:19.8 \\
S3 & imposed & Portuguese & 0 / 0 & 49.85 & no \\
\midrule
Record & 12:33:16.4 & & 1.9$^{a}$ & $<$48.0$^{b}$ & 12:33:21.4$^{c}$ \\
\bottomrule
\multicolumn{6}{@{}p{0.95\columnwidth}@{}}{\footnotesize Tripped: by overvoltage relays after the Granada trip, not counting event~4 where it is imposed, to 12:33:21.4, when Iberia separated on the day, and to 12:34:00. Out of step: when the model's Iberia loses synchronism with France. The model has no out-of-step relays on the ties, so the trips after that time are not a prediction. $^{a}$Events 5a1 to 6b of Table~3-3 of the report, to 12:33:19. Event~4 was a further 0.73~GW. $^{b}$The load shedding stage of 48.0~Hz operated at 12:33:22.1 (p.~119). $^{c}$Separation by out-of-step relays. $^{d}$To 12:33:38, where the run stops converging.}
\end{tabular}
\end{table}

\subsection{The Settings the Report Found}

The report gives the Spanish requirements and the settings it found at the plants (Section~3.2.1, pp.~140 to 157). At 400~kV, plants commissioned before April 2019 had to stay connected up to 435~kV (1.0875~pu) and could disconnect above it. Plants under the RfG and Order TED 749/2020 had to stay connected for 20 to 60 minutes between 435 and 440~kV and could disconnect above 440~kV (1.10~pu), and their temporary overvoltage requirement is 1.20~pu for 50~ms. The settings found at the plants that tripped were close to the lowest of these limits, for example 1.089~pu with 1.5~s and 1.1385~pu with 0.2~s at TS2--Badajoz, 1.09~pu with 1~s at Seville, and 1.10~pu with 1.5~s and 1.15~pu with 0.2~s at Huelva (220~kV). Many of the trips came at 432 to 449~kV, and the report finds that a number of them diverge from the requirements. For comparison, the Portuguese requirement asks plants at 300 to 400~kV to stay connected for 20 minutes between 1.05 and 1.10~pu and to withstand 1.20~pu for 5~s and 1.25~pu for 100~ms (p.~144).

Runs S1 to S3 cover the 517 converter plants and solar thermal units south of 41$^\circ$N, 12.5~GW. Three of them at Granada keep the Granada relay of the calibrated case, and the other 514 carry one overvoltage relay, measured at the plant's connection node of 220 or 400~kV. The three runs differ only in the settings:
\begin{itemize}
\item S1, as found: 1.089~pu for 1.5~s and 1.1385~pu for 0.2~s at 400~kV, 1.10~pu for 1.5~s and 1.15~pu for 0.2~s at 220~kV.
\item S2, the Spanish requirement: 1.10~pu for 1~s and 1.20~pu for 0.05~s at 400~kV, 1.15~pu for 1~s and 1.20~pu for 0.05~s at 220~kV.
\item S3, the Portuguese requirement: 1.20~pu for 5~s and 1.25~pu for 0.1~s at both levels.
\end{itemize}
S1 to S3 are representative setting scenarios. A requirement fixes the voltages and times that a plant must withstand, not the settings of each plant, and S1 stands for the settings of hundreds of plants by one per voltage level. The plant relays reset when the voltage falls below 95\,\% of the setting. Four further runs reset them at 99 and 100\,\% under S1 and S2. Under S1, a reset at 99\,\% trips 146 plants with 4.7~GW in the first wave, against 184 plants with 5.9~GW, and the loss of synchronism comes at 12:33:19.3 instead of 12:33:19.1, with 10.5~GW tripped to 12:34. A reset at 100\,\% trips 30 plants with 1.5~GW in the first wave, but a second wave at 12:33:19.9 brings the total to 4.0~GW when the run stops converging at 12:33:20.3, with the frequency still above 49.6~Hz. Under S2, the simulation with a reset at 99\,\% follows the 95\,\% case until numerical convergence fails at 12:33:19.5. A reset at 100\,\% trips only 0.2~GW in the first wave, the system does not lose synchronism by 12:34, and 4.4~GW trips more slowly after the imposed events of 12:33:19 to 12:33:21. In the model, the swings that follow each trip bring relay voltages below the setting for an instant, and a reset at the setting restarts their timers, so fewer relays complete their delays. The reset ratio materially affects the propagation of the cascade in the model. The loss of synchronism persists under S1 with a reset at 99\,\%, whereas the limiting case of a reset at 100\,\% substantially reduces the first wave and prevents the loss of synchronism under S2. Under S1 at 100\,\%, the stop of the run at 12:33:20.3 prevents a definite conclusion. The relays of the Granada plants are kept as in the calibrated case, and event~4 is imposed at its recorded time in all three. Ten more plants, totaling 201~MW, are left out of all three runs (assumption). At their nodes, the model is above 1.087~pu at 400~kV or 1.098~pu at 220~kV before 12:33:16, while the record has every 400~kV node below 435~kV until then (p.~126), so these are places where the model runs high, and the settings of S1 would trip them before event~4. Two units that are kept, 30~MW together, still trip in S1 before event~4.

\begin{figure*}[!t]
\centering
\includegraphics[width=0.5\textwidth]{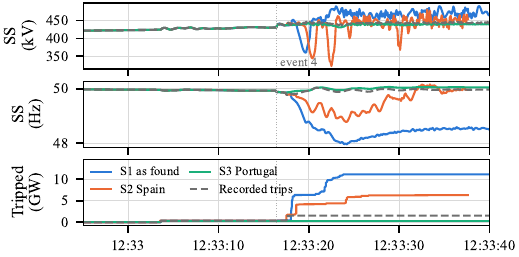}
\caption{The same disturbance after the Granada trip with four sets of overvoltage protection settings (model). Event~4 is imposed at its recorded time in all runs. (a) Voltage at SS 400~kV. (b) Frequency at SS. (c) Generation tripped by overvoltage relays after the Granada trip.}
\label{fig:cascade}
\end{figure*}

Fig.~\ref{fig:cascade} shows the result. With the settings found, the first wave of trips comes 1.5~s after event~4, the delay of the first stage. It takes 184 units, 5.9~GW, between 12:33:18.0 and 12:33:18.4, because many plants with the same threshold see the voltage above it at the same time. Iberia then falls out of step with France at 12:33:19.1. The voltage at SS swings between 360 and 490~kV by 12:33:26 as the frequency drops, and the swings trip a further 4.8~GW through both stages, most of it between 12:33:21 and 12:33:25. The frequency at SS falls to 47.96~Hz at 12:33:24. With the Spanish requirement, the first stage of 1~s trips 32 units, 1.4~GW, at 12:33:17.6 to 12:33:17.8, and 50 units, 2.4~GW, follow at 12:33:18.4 to 12:33:19.0. Iberia falls out of step at 12:33:19.8, and the slipping that follows trips 2.1~GW more, 5.9~GW in all to 12:33:38, where the run stops converging. The frequency falls to 48.78~Hz. With the full event~4, the Spanish requirement thus lowers the first loss from 5.9 to 3.8~GW, but the loss of synchronism follows in both runs. With the Portuguese requirement, nothing trips after event~4, Iberia stays in step, the voltage at SS is at or below 444~kV, and the lowest frequency is 49.85~Hz.

\subsection{A Smaller Event 4}

Event~4 raises SS by about twice the recorded step. Runs S1 and S2 were therefore repeated from 12:33:16 with only part of event~4 imposed: its largest plant, 424~MW (part~a), or its other 19 units, 316~MW (part~b). The rest of event~4 stays in service with its own relays. Nothing else is changed. Table~\ref{tab:ev4part} gives the results.

\begin{table}[!t]
\centering
\caption{Runs With Part of Event 4 Imposed (Model)}
\label{tab:ev4part}
\setlength{\tabcolsep}{2.5pt}\footnotesize
\begin{tabular}{@{}lccccc@{}}
\toprule
Run & Imposed & \multicolumn{2}{c}{Rise at SS (kV)} & Tripped & Out of \\
\cmidrule(lr){3-4}
 & (MW) & peak & after 1~s & (GW) & step \\
\midrule
S1 & 739 & 11.1 & 6.3 & 5.9 / 6.7 & 12:33:19.1 \\
S1, part a & 424 & 8.3 & 3.0 & 3.2 / 10.0 & 12:33:19.9 \\
S1, part b & 316 & 7.5 & 2.8 & 3.1 / 10.4 & 12:33:19.9 \\
\midrule
S2 & 739 & 10.2 & 6.4 & 3.8 / 3.8 & 12:33:19.8 \\
S2, part a & 424 & 8.3 & 2.9 & 3.8 / 4.0 & 12:33:20.3 \\
S2, part b & 316 & 7.6 & 2.6 & 3.4 / 4.0 & 12:33:20.9 \\
\bottomrule
\multicolumn{6}{@{}p{0.95\columnwidth}@{}}{\footnotesize Tripped: by overvoltage relays after event~4, not counting the part imposed, to 12:33:19.1 and to 12:33:21.4. Out of step: when the angle from SS to a 400~kV bus in southern France passes 180$^\circ$.}
\end{tabular}
\end{table}

The smaller step delays the cascade and does not stop it. Under S1, the first wave falls from 5.9 to 3.1 or 3.2~GW, and a second wave of 6.9 to 7.3~GW follows at 12:33:19.6 to 12:33:19.9, as Iberia falls out of step. Under S2, the two waves stay at 3.4 to 3.8~GW, and Iberia falls out of step 0.5 to 1.1~s later than with the full event. The recorded step at SS, 5.0~kV within 1~s, lies below the peaks of all these runs, and it lies between the rises after 1~s with the full event and with part of it. Closer to Badajoz, the report gives a measured jump of 10.6~kV at another 400~kV substation between events 4a and 5b1 (p.~149), about 1.1~s apart. The model rises there by 13.0~kV at the peak and 8.3~kV after 1.1~s with the full event under S1, and by 9.5 and 8.4~kV at the peak with parts a and b. The difference by a factor of two therefore applies at SS and not at that substation.

In five of the six runs of Table~\ref{tab:ev4part}, all but S1, the solution of the network and device equations stops converging at some step. Four of them, S2, both parts under S2, and part~a under S1, were continued with a damped iteration at those steps, 1 to 10 steps in each run. The run of part~b under S1 ends at 12:33:22.4. In the three runs with part of event~4 that were continued, Iberia falls out of step 0.35 to 0.65~s after the first damped step.

\subsection{What the Runs Show}

In the runs, the fast changes of voltage and flow are the steps produced by discrete trips, made nearly simultaneous because many plants had nearly the same threshold and delay. The simulated cascade was a staircase of protection operations on a system whose overvoltage margins had been used up. Each trip removed absorption and output, (\ref{eq:cascade}) gave the next step of the voltage, and the swing that followed the loss of active power raised it further within the relay delay (Section~\ref{sec:layers}). The staircase continued wherever that rise exceeded the distance of the next relays to their settings. In the model, whether it continued depended on those settings and not on the network. With settings 1 to 2\% above the operating voltage, the same disturbance takes 5.9~GW in its first wave, and Iberia loses synchronism. With settings meeting the Portuguese requirement, it stops after event~4. Even settings that meet the Spanish requirement let 3.8~GW go in two waves, enough for a loss of synchronism, because the voltages after event~4 stayed above 440~kV for more than 1~s at many nodes and the requirement allows disconnection there.

Five limits apply. Event~4 raises SS by 10.1~kV in the model against 5.0~kV in the record. With part of event~4 imposed, the loss of synchronism remains under S1 and S2 (Table~\ref{tab:ev4part}), but the peak at SS is still 7.5~kV or more. A step as small as the recorded one at SS was not run, so the result for the Spanish requirement is not shown for that size. The result for the Portuguese requirement does not depend on this, because nothing trips even with the larger step. Event~4 is imposed, because its cause is not known, so every statement here about the cascade is conditional on event~4, and none is about its cause. One setting per voltage level stands in for the settings of hundreds of plants, of which the report gives only a few. S1 therefore trips about 5.9~GW in its first wave, against about 1.9~GW recorded from event~5 to 12:33:19, so its cascade is larger than the recorded one in this run. It is not a bound on the cascade. The plants left out where the model runs high are excluded from all three runs, so the comparison between the settings is not affected, but the sizes are. The phasor model does not represent the transients of the trips that the report shows triggered some relays (Section~3.2.1.3). In the model, the ties to France do not open, so the voltages, the frequency, and the trips after 12:33:21 are not meaningful.

\section{No Evidence of a Saddle Node, a Limit-Induced Bifurcation, or a Singularity in the Model}\label{sec:nosaddle}

Two mechanisms of voltage collapse are known in which the equations of the network themselves lose their solution. In a saddle-node bifurcation, the operating point meets a second equilibrium and both vanish as a parameter, a load or a transfer, moves past a critical value. The load-flow Jacobian becomes singular there, the reduced Jacobian $J_R$ has an eigenvalue at zero, and the operating point sits at the nose of the PV or QV curve \cite{gao92}. In a singularity of the algebraic equations of the dynamic model, the trajectory reaches the surface on which the network block $G_y$ of the Jacobian is singular. An equilibrium that crosses this surface does so through a singularity induced bifurcation, in which an eigenvalue of the reduced model passes through infinity \cite{vsz95}. A trajectory that reaches it meets an impasse, and the algebraic solution ceases to exist \cite{vsz92}. The fast changes of voltage and flow after 12:33:16 invite either reading. A third mechanism is specific to overvoltage: reference~\cite{costas26} shows that overvoltage instability can arise as a limit-induced bifurcation, when a generator reaches its underexcitation limit and the operating point loses its stability at once. This section tests all three on the calibrated case and on the runs past the Granada trip of Section~\ref{sec:cascade}, and finds none.

\subsection{No Evidence of a Saddle Node}

\paragraph*{The eigenvalues of the reduced Jacobian do not approach zero}
A saddle-node bifurcation of the load flow during the event would show as an eigenvalue of $J_R$ moving toward zero along the run. Table~\ref{tab:l1track} gives the smallest Iberian eigenvalue at nine instants from 12:24:00 to 12:32:50. With the synchronous units regulating their voltages, it is 0.31 to 0.37~pu and, if anything, grows during the event. With the units under P.O.~7.4 holding their reactive output, it is negative, $-0.08$ to $-0.11$~pu, at every instant, and it never passes through zero. The model simulations show no bifurcation of this eigenvalue during the event. It is the sign of the natural self-regulation, and it is there from the first instant (Section~\ref{sec:layers}). With all units inside the band, it would make their equilibrium a saddle, an equilibrium with one unstable direction, but the equilibrium would not vanish. With the actual split, the slow loop is stable, except that the slow mode of the full model is slightly positive at 12:32:00, when the most units are inside the band, and about neutral at 12:32:30 (Section~\ref{sec:layers}). $J_R$ stays away from singular there. The crossing of this mode comes from units entering the band, which is a change of control mode and not a unit reaching a reactive limit, and with a doubling time of 1.7~min it is too slow to account for the last minute on its own. Either way, in the model, the rise is not the loss of an operating point. This agrees with the reading of \cite{vournas26r}, which separates a steady-state overvoltage, escalated by a succession of overvoltage trips, from overvoltage instability through a limit-induced bifurcation, and places the Iberian event, on the first findings, in the first class. Two limits apply. The reduced Jacobian is checked with all units regulating and with all units holding their output, and nonsingularity in these two arrangements does not by itself imply it for every intermediate arrangement of regulating, banded, and limited units. A unit at its under-excitation limit need not behave as a constant reactive source, because its limit can depend on its voltage and active power. The conclusion is therefore stated as an absence of evidence in the model, not as an exclusion of these bifurcations.

\begin{figure}[!t]
\centering
\includegraphics[width=\columnwidth]{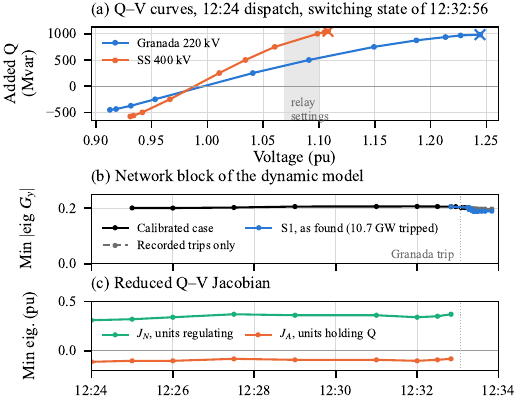}
\caption{Distance to a saddle node and to a singularity along the event (model). (a) Q--V curves at Granada's 220~kV node and at SS on the 12:24 load flow with the switching state of 12:32:56, with the band of the relay settings shaded; $\times$ marks the last solution of the load flow. (b) Smallest eigenvalue magnitude of $G_y$ with a mode in Iberia, with relays only on the recorded trips and with the settings found. (c) Smallest Iberian eigenvalue of the reduced Jacobian with the units regulating ($J_N$) and holding their output ($J_A$).}
\label{fig:qv}
\end{figure}

\paragraph*{The model's operating point is far from the noses of the Q--V curves}
The distance to a saddle node can also be measured directly. At Granada's 220~kV node and at SS, a reactive load or a capacitive injection is added to the 12:24 load flow with the reactor and line switchings of the event up to 12:32:56 applied, and the load flow is solved for increasing amounts (Fig.~\ref{fig:qv}). On the capacitive side, the direction of the event, the load flow solves for up to about 980~Mvar of added injection at Granada's 220~kV node, with the voltage still rising at 1.24~pu. At SS, it solves for at least 1,047~Mvar, with the 400~kV voltage at 1.11~pu. On the inductive side, it solves for at least 453~Mvar of added reactive load at Granada and 578~Mvar at SS. The changes of reactive power in the last minute at Granada were tens of Mvar, for example the 69~Mvar by which the Granada plants reduced their absorption between 12:32:12 and 12:32:56 \cite[Fig.~4-9]{entsoe26}, and the relays acted at 1.07 to 1.10~pu. In the model, the fold on the overvoltage side lies far beyond every protection setting. Long before the network could run out of operating points on the way up, the protection had acted. The Q--V points use the 12:24 dispatch with the switching state of 12:32:56, since the run's state at 12:32:56 is not a load-flow case. The limits are where the solver stopped converging and are lower bounds for the distance to the nose.

\subsection{No Evidence of a Limit-Induced Bifurcation}

A limit-induced bifurcation would show as an eigenvalue of the reduced Jacobian changing sign at the instant a unit reaches a reactive limit, because the unit then changes from regulating its voltage to holding its reactive output \cite{costas26}. In the calibrated case, the only modeled unit that reaches its underexcitation limit is a pump 28~km from SS. Holding it at its limit moves the smallest eigenvalue of $J_A$ by $-0.007$ to $-0.008$~pu, away from zero, and the smallest Iberian eigenvalue of $J_N$ stays above 0.29~pu. Neither changes sign. The other units stay inside their limits until they trip. The slow mode of the full model does cross zero near 12:32:00, when the most units are inside the band (Table~\ref{tab:l1track}). This is a change of control mode at the edge of the band, not at a reactive limit, and the mode is too slow to explain the last minute on its own. The test covers the modeled limits. A unit at its underexcitation limit is not a constant reactive source in every excitation system, as noted above, and units whose limits were not modeled are not covered.

\subsection{No Evidence of a Singularity}

\paragraph*{The network block of the model stays far from singular}
The model is linearized at 106 instants: at 12 instants of the calibrated case from 12:25:00 to 12:33:15, at 27 instants from 12:32:50 to 12:33:50 of each of the runs E2 and S1 of Section~\ref{sec:cascade}, and at 25 and 15 instants, to the end of the runs, of S2 and of S1 with the settings lowered by 0.005~pu (Section~\ref{sec:layers}). The relays of S1 take up to 10.7~GW in the cascade. The units' states and the network's topology are taken as the run holds them at each instant, which need not be an equilibrium, and the network is solved again at those states. The network block $G_y$, the Jacobian of the network equations with respect to the bus voltages including the dependence of the units' and loads' currents on them, has 17,314 rows. At all 106 instants, the sign of its determinant is the same. Its smallest eigenvalues overall, about 0.143 in magnitude, belong to the terminal nodes of generators outside Iberia behind their step-up transformers, and they do not move. The smallest eigenvalue whose mode lies in Iberia, with 95 to 96\% of the weight of its eigenvector on Iberian nodes, is 0.201 to 0.207 in magnitude before the Granada trip. In S1, it falls to 0.189 through the whole cascade, by 8\%, and in S1 with the lower settings to 0.188, by 9\%, as up to 10.7~GW of generation and its step-up transformers leave the network (Table~\ref{tab:gy}). No numerical evidence of an approach to the singular surface is found at these instants. Sampled checks do not exclude a singularity between them.

\paragraph*{Smallest singular values}
The distance of $G_y$ to the nearest singular matrix, in the 2-norm, is its smallest singular value. At each of the 106 instants, the 40 smallest singular values are computed by Lanczos iteration on $(G_y^{\top}G_y)^{-1}$, applied with two sparse LU solves. The smallest is 0.1429 at every instant, on the same terminal nodes outside Iberia as the smallest eigenvalues. The smallest whose right singular vector has at least half its weight on Iberian buses, 94 to 98\% in fact, is 0.180 to 0.185 in the calibrated case before the Granada trip and 0.171 to 0.185 over all instants, including those around the reactor switchings, the Granada trip, event~4, and the 10.7~GW of trips in S1. It falls by at most 8\%, so $G_y$ stays well away from the singular matrices at every instant examined.

\paragraph*{No eigenvalue passes through infinity}
A singularity induced bifurcation would show as a real eigenvalue of the reduced model running out to large magnitude. The eigenvalues of the reduced model nearest the shifts $-300$ and $+300$~s$^{-1}$, found by shift and invert, stay between $-139$ and $+12$~s$^{-1}$ at every instant examined. The nearest to $-300$~s$^{-1}$ belong to the lags of the damping controls of the HVDC link. None is found near $+300$~s$^{-1}$, and none runs out to infinity.

\begin{table}[!t]
\centering
\caption{Network Block $G_y$ Along the Runs Past the Granada Trip (Model)}
\label{tab:gy}
\setlength{\tabcolsep}{3pt}\footnotesize
\begin{tabular}{@{}lccc@{}}
\toprule
Instant & Run & Iberian & sign \\
 & & $|\lambda|_{\min}(G_y)$ & det $G_y$ \\
\midrule
12:25:00 & calibrated & 0.201 & $+$ \\
12:32:00 & calibrated & 0.207 & $+$ \\
12:33:15 (before event 4) & S1 & 0.202 & $+$ \\
12:33:16.6 (event 4) & S1 & 0.196 & $+$ \\
12:33:18.3 (first wave, 5.9~GW) & S1 & 0.196 & $+$ \\
12:33:20.5 & S1 & 0.193 & $+$ \\
12:33:24 (9.9~GW tripped) & S1 & 0.189 & $+$ \\
12:33:50 & S1 & 0.190 & $+$ \\
\bottomrule
\multicolumn{4}{@{}p{0.9\columnwidth}@{}}{\footnotesize Iberian $|\lambda|_{\min}$: smallest magnitude among the eigenvalues of $G_y$ whose eigenvector has at least half its weight on Iberian nodes (95 to 96\% here). Sign of the determinant at all 106 instants.}
\end{tabular}
\end{table}

\subsection{What Moved the Voltage}

In the model, with the operating point far from a nose and the network far from singular, the fast changes after 12:33:16 have a simpler cause. Each trip of a group of plants removes their injection and their absorption at once, and the network, solved again, gives a new voltage that is higher by a finite step. The step that the network alone gives, with the machines' states held, is at most 7~mpu for a single plant in the model. The step that the relays see is larger. After event~4, the loss of the Badajoz plants, the voltages at the relays rise by 11 to 51~mpu within 0.5~s, because the system swings after the loss of active power and the swing raises the voltage further. That rise, within the 1.5~s delay of the first stage, carries 190 relays of S1 over their setting together, and they trip together (Section~\ref{sec:layers}). In the model, the collapse was a staircase of protection operations driven by fast transients after each trip. The model simulations show no evidence of a saddle node, which would need the operating point to reach a nose, or of a singularity, which would need the network equations to lose their solution. In the model, neither was found at the instants examined, before, during, or after the cascade.

This distinguishes the simulated event from the voltage collapses that the classical tools were built for, in which the voltage falls toward a nose as the load grows. In the model, on the way up the nose is far, the network is well conditioned, and, in the studied operating conditions, the indices that measure the distance to the nose give no effective warning (Section~\ref{sec:predict}). In the model, the margin that was used up was the margin of the protection settings above the operating voltage, and what used it up was the surplus, against which only the weak droop of the units outside their band pushed back.

\section{What-If Studies}\label{sec:whatif}

Each study changes one element of the calibrated case and keeps the rest. All are full runs from 12:24. The outcome measures are the voltage at SS at 12:32:00 and 12:32:56, the range of SS from 30~s after the action to 12:33:16, the highest voltage at Granada's 220~kV node, and whether and when the Granada relay trips. The results are read up to 12:33:16, the time of event~4, which is not imposed in these runs.

One property of the calibrated case shapes the reading. Its Granada relay is set at 1.0727~pu, just above the crest the model reaches at 12:27:45 (Section~\ref{sec:tricky}), and the calibrated case reaches that setting only 1~s before it trips. A study that lowers the Granada voltage by a few thousandths of a per unit in the last minute therefore avoids the trip. The highest Granada voltage is the better measure of how much a study helps, and it is given for each.

\subsection{Dynamic Voltage Support}

\paragraph*{Synchronous units on voltage regulation}
With the Spanish units on plain voltage regulation (W1), Granada does not trip, but the outcome is not clean (Table~\ref{tab:whatif}). A swing near 0.42~Hz grows from about 12:25:20 and reaches 70~kV peak to peak at SS just after 12:27, so that SS moves between 366 and 437~kV. Granada's 220~kV node reaches 1.093~pu on the crests and stays above its setting for up to 0.7~s, short of the relay's 1.0~s. Near 12:26:56, 28 relay operations trip 0.76~GW, including all 20 plants of event~4, after which the swing dies out to about 1~kV by 12:28:20. The report lists stabilizers in Spain on only eight combined cycle units and one pumped storage plant (Table~2-5, p.~60), and the study adds none. The report names the absence of stabilizers at some large units among the factors of the oscillations (p.~19), finds that hypothetical stabilizers on the nuclear units would raise the damping of the inter-area mode from 0.28 to 1.55\,\% (Table~4-13, p.~270), and recommends extending the stabilizer requirement (p.~277). In the model, voltage regulation holds the average voltage, and it needs enough damping to go with it. SS is 409~kV at 12:32:00 and 414~kV at 12:32:56, against 410 and 422~kV in the calibrated case. In this study, which is not what happened on the day, the units absorb almost nothing until the swing trips the 0.76~GW. After that, Spain exports less, the voltage rises, and they absorb up to 1.6~Gvar, a quarter of their capability, against at most 1.0~Gvar in the calibrated case. The report has no such trips, and its first identified one is at Granada at 12:32:57 (pp.~225--226). In the model, the same machines, with the same capability, would have held the average voltage if they had regulated it.

\paragraph*{Faster plant control}
Between plain regulation and the day's behavior lies a family of plant controllers that keep P.O.~7.4's reactive reference in normal operation but respond within seconds to a large voltage deviation. In the studies W8a to W8d, each unit under P.O.~7.4 keeps its loop and adds an outer band: above 415, 420, or 425~kV its exciter reference is lowered in proportion to the excess, through a lag of 5~s, or of 30~s in W8d. None of the four changes the rise much. Granada trips at 12:33:06.0 from 425~kV, at 12:33:13.8 from 420~kV, and at 12:33:09.6 from 420~kV with the slower lag, 2 to 10~s later than in the calibrated case. From 415~kV, it does not trip by 12:33:16, but it does at 12:33:20.3 as the run continues. Granada's 220~kV node reaches 1.065 to 1.071~pu before 12:32:50. The outer band acts on the same units whose absorption margin is used up (Section~\ref{sec:margins}), so it adds speed without adding capacity at the edge.

\paragraph*{STATCOMs and synchronous condensers}
Only one STATCOM was in service in Spain. The studies W9a to W9c add 300, 600, and 900~Mvar of compensation in voltage control, in three equal parts at SS, Granada's 400~kV node, and Guadame's 400~kV node, each with a slope of 4\,\% about its voltage at 12:24. The compensators are represented as static var systems, whose range falls with the square of the voltage, standing in for STATCOMs (an assumption). All three sizes prevent the trip. Granada's 220~kV node stays at or below 1.015~pu before 12:32:50, and SS is 402 to 406~kV at 12:32:56. The smallest size already holds SS within 393 to 409~kV from 12:25 to 12:33:16. None of the three sizes leaves a lasting swing. The largest swing is 5~kV peak to peak, and at most 2.3~kV, at 0.76~Hz with 900~Mvar, is left at 12:33:05. As (\ref{eq:stiff}) predicts, a regulating device adds a large term to $K_Q$ locally and cuts the rise at its node by most of the local part of the surplus.

\paragraph*{Renewables in voltage control}
Utility solar ran at about 0.994 power factor, well inside the 0.98 limit of the required range \cite[Fig.~2-87]{entsoe26}. At 0.98 inductive, the 17~GW of solar could absorb about 3,500~Mvar, against about 1,900~Mvar on the day. The converter plants of the calibrated case are under plant controllers at a constant power factor. A study with these plants in voltage control needs a design of their common loop, because many plants that move their reactive power together see a much smaller collective short-circuit ratio than one plant alone, and their gains must be set for it. Such a design is not part of this supplement.

\subsection{Low Voltages in the South and High Voltages Elsewhere}

During the oscillation episodes the southern voltages swung low, and the operators raised them by switching reactors off and lines in. The actions were taken where the operators could take them, not only where the voltage was low, and the resulting rise spread to buses that had not been low. At 12:32, the profile within the south was uneven, with a south-eastern 400~kV node at 397.1~kV and SS at 409.1~kV (p.~224). Two studies test this. In W11a, the two reactors switched off against the oscillation after 12:24 (Morata 400~kV, 150~Mvar, and Palos 220~kV, 100~Mvar) are switched back in at 12:25:30. Granada does not trip, its 220~kV node stays at or below 1.049~pu, and SS stays at 360 to 420~kV and is 364~kV at 12:32:00. In W11b, the three reactors the operators switched in the north and center from 12:26:54 (Vitoria, Penaflor, and Morata, 150~Mvar each) are placed instead at SS, Granada's 400~kV node, and Guadame's 400~kV node, at the same instants. Granada does not trip, but its 220~kV node reaches 1.062~pu, closer to the setting than with any other operator action. In the model, switching back the two reactors of 12:24 as soon as the oscillation was over, with the line closings and the later reactor connections kept as in the event, would have removed the trip, but the five later connections then take SS too low, from 397~kV at 12:26:40 to 365~kV at 12:29:00. A swing at 0.39~Hz reaches 57~kV peak to peak, and 13~kV at 0.69~Hz is left at 12:33:05. Moving the same reactors south lowers the voltage later, to 368~kV at 12:32:00, with a swing of up to 35~kV, and 18~kV at 0.67~Hz is left at 12:33:05.

\subsection{Line Switching}

The four 400~kV lines closed between 12:21 and 12:26 for damping were the operators' fastest lever back. In study W5 they are reopened one a minute from 12:28:01, in the order Pinilla--Romica~2, Pinilla--Rocamora~1, Guadame--Cabra~3, and Tordesillas--Galapagar. SS falls to 374~kV at its lowest and is 382~kV at 12:32:00 and 387~kV at 12:32:56. Granada's 220~kV node stays at or below 1.060~pu, and nothing trips. In the model, under reactive set point control, the voltage drifts down as freely as it drifts up. The lesson for operation is that a line closed against an oscillation should be reopened, in stages, as soon as the oscillation has ended and the damping has recovered, and that the order should follow the voltage sensitivities.

\subsection{Reactors and Capacitor Banks}

At the blackout, 7,700~Mvar of reactors were connected and 5,600~Mvar were not (p.~207). Of the 43 controlled reactors, 13 were in service at 12:32:00 (Table~2-7, p.~86). The report states that the unused absorption of the units under P.O.~7.4 in the south at 12:33 was equal to three reactors of 150~Mvar. The studies switch three 150~Mvar reactors, at SS, at Granada's 400~kV node, and at Guadame's 400~kV node, at three instants. Switched at 12:32:10 (W3), they take SS from 410~kV to 398~kV at 12:32:56, Granada's 220~kV node stays at or below 1.024~pu, and nothing trips. SS dips to 373~kV and swings by 43~kV in the first seconds after the switching. Switched at 12:28:01 (W4), when the operators stopped switching, they overshoot: SS falls to 360~kV and is 362~kV at 12:32:00 and 365~kV at 12:32:56, and Granada's 400~kV node falls to 336~kV, below the normal band. With the units inside their band, nothing pulls the voltage back up. Switched at 12:31:01 (W6), they overshoot as well. SS falls to 368~kV and is 372~kV at 12:32:56, and Granada's 400~kV node falls to 349~kV. More reactors at a measured pace also avoid the trip, with low voltages. With four further reactors of 150~Mvar from 12:29:01, one a minute, at SS, Granada's 400~kV node, Guadame's 400~kV node, and SS again (W12a), or two, at SS at 12:29:01 and Granada at 12:31:01 (W12b), nothing trips, and SS is 365 and 372~kV at 12:32:56. The transmission shunts in Spain were almost all reactors. The one capacitor bank in the report, 150~Mvar at Juia, was disconnected (Table~2-7). Capacitor banks in the distribution networks, whose state in the event is not public, are an unknown. Their effect is bounded by switching 500~Mvar of distribution capacitance out at 12:25:01, spread over the loads in proportion to their power (W14, an assumption). Nothing trips, and SS is 364~kV at 12:32:00 and 365~kV at 12:32:56. In the model, a surplus of that size, from whatever source, decided the outcome.

Reactor switching is manual. On the day, five reactors were switched within 67~s, from 12:26:54 to 12:28:01, once the operators had decided to act, and the decision followed the alarms of 12:25 to 12:27 by one to two minutes. Against a rise of 22.6~kV per minute and a first 430~kV alarm 15~s before the cascade, manual switching cannot catch the last minute. It can catch the slow accumulation of the half hour before. That is the case for reactors under automatic voltage control, switched by a local relay at a voltage threshold, as some systems already use.

\subsection{Modifications of P.O.~7.4}

Four modifications of the units' control were run.
\begin{itemize}
\item \emph{Full compliance.} The droop of the procedure with a slope of 10, an integral gain five times the calibrated case's, and a ramp limit four times higher (W2) does not prevent the trip. The loop's own swing reaches 70~kV peak to peak at SS and carries Granada over its setting at 12:25:07, with 1.109~pu on the crest. The run stops converging at 12:27:05. With the gain and the ramp at half of that (W2c), Granada does not trip. The swing reaches 71~kV, trips 0.76~GW from 12:26:23, as in W1, and decays to 5~kV at the end. With a slope of 5 (W2b), nothing trips. The swing stays at 45 to 59~kV at 0.46~Hz from 12:26:45 to 12:32:15 and dies out in the last minute, and SS is 409~kV at 12:32:56. In the model, full compliance is effective only with a slope that respects the loop's own stability, and it needs damping as well.
\item \emph{A faster loop.} The calibrated slope with the gain five times higher and the ramp four times higher, for a response within 10 to 30~s (W13a), makes the outcome much worse. Granada trips at 12:25:24.1, more than seven minutes earlier, with SS at 428~kV before the trip. The run stops converging at 12:25:35.
\item \emph{No band.} The droop always active about 407~kV (W13b) prevents the trip, with Granada's 220~kV node at most 1.035~pu to 12:32:50. A swing near 0.6~Hz then grows to 65~kV peak to peak at SS by the end. On its crests, Granada's 220~kV node reaches 1.085~pu, but not for longer than 0.3~s at a time.
\end{itemize}
These results fit Layer~1 (Section~\ref{sec:layers}): a droop without a band restores the mean voltage, while a faster loop with the ramp raised moves the references across the band faster and brings the trip sooner. All of these behaviors could pass the compliance test of the procedure. The test counts the five-minute samples of an hour that are within 2.5~kV of the set point or at the mandatory limit and accepts 75\%. A unit that does not respond during a transient of ten minutes can still pass. The procedure has no response time. The paper's recommendations follow from this point.

\subsection{Relay Settings}

The Granada transformer tripped instantaneously on a one-phase transient of a few milliseconds at 110\% of the 220~kV nominal voltage (p.~146). A definite time of 5~s on the model's equivalent setting (W7) delays the trip by 4~s, to 12:33:07.6. The voltage keeps rising through the delay. In the model, a longer delay on the first relay alone buys seconds, not a different outcome, because the surplus that raised the voltage is still there when the delay ends. The relays of the later trips are studied in Section~\ref{sec:cascade}. Relay settings are not a substitute for voltage control. They decide whether a high voltage becomes a cascade.

\subsection{Oscillations After the Voltage Is Brought Down}\label{sec:swings}

\begin{figure*}[p]
\centering
\includegraphics[width=\textwidth]{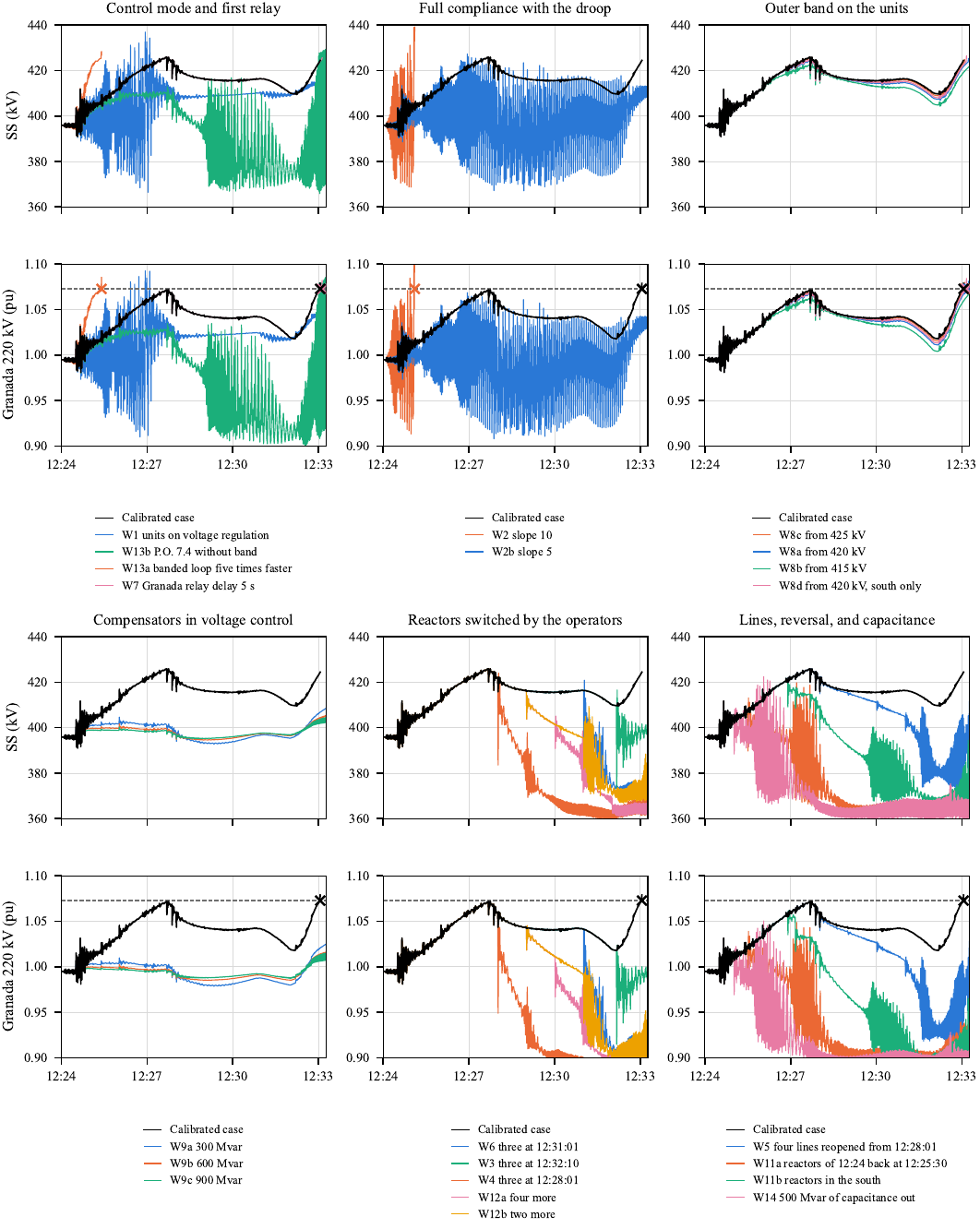}
\caption{All what-if studies (model): SS voltage and Granada 220~kV voltage, in six groups, with the calibrated case in black. $\times$: Granada trip at the time of the run log. Dashed: the equivalent relay setting.}
\label{fig:whatifall}
\end{figure*}

Fig.~\ref{fig:whatifall} shows SS and Granada for every study. The studies that bring the voltage down by operator actions avoid the trip, but most of them excite a poorly damped oscillation. Table~\ref{tab:whatif} gives the largest swing of SS after the action, peak to peak within 10~s with a quadratic trend removed, and the swing at 12:33:05. Switching the two reactors of 12:24 back at 12:25:30 (W11a) excites 57~kV at 0.39~Hz, and 13~kV is left. The operators' reactors moved south (W11b) excite 35~kV, and 18~kV is left. Three reactors at 12:28:01 (W4) or 12:31:01 (W6) excite 28 to 29~kV, and 7 to 8~kV at 0.70~Hz is left. Four more reactors (W12a) excite 26~kV, and 5~kV is left. Two more (W12b) excite 38~kV, and 19~kV at 0.70~Hz is left. Three reactors at 12:32:10 (W3), the last action that still avoids the trip, excite 43~kV in the first seconds, of which 6~kV is left. Reopening the four lines (W5) excites 36~kV at 0.41~Hz, and 32~kV at 0.67~Hz is left. Taking 500~Mvar of distribution capacitance out (W14) excites 57~kV, and 9~kV is left. In the last minutes of the calibrated case before the trip, the swing is below 1.5~kV.

The compensators of 300 to 900~Mvar in voltage control (W9) hold the voltage down without a lasting swing. The units on voltage regulation (W1) and full compliance (W2 and W2b) swing by 59 to 70~kV with no switching added to the study. In the model, the swing modes are weakly damped while the voltage is low, however the voltage is brought down, and the compensators are the exception among the studies. Lowering the voltage in the model therefore also needs damping. On the day, the lines had been switched in to damp the oscillations and the reactors switched off against the low voltages of the swings (p.~207, p.~222), and the studies show the same trade in the model. The actions against the voltage undo the actions against the oscillations unless the voltage is held by control in voltage mode with enough damping.

\begin{figure}[!t]
\centering
\includegraphics[width=\columnwidth]{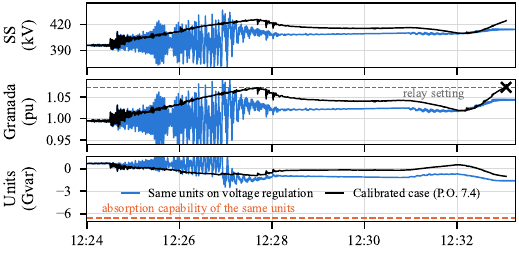}
\caption{The same units under P.O.~7.4 (calibrated case) and on voltage regulation (model): SS voltage, Granada 220~kV voltage, and the total reactive output of the 107 units under P.O.~7.4 (negative: absorbed), against their absorption capability. $\times$: Granada trip.}
\label{fig:avr}
\end{figure}

\subsection{Comparison with the Report's Simulations}\label{sec:reportsim}

\begin{figure*}[!t]
\centering
\includegraphics[width=\textwidth]{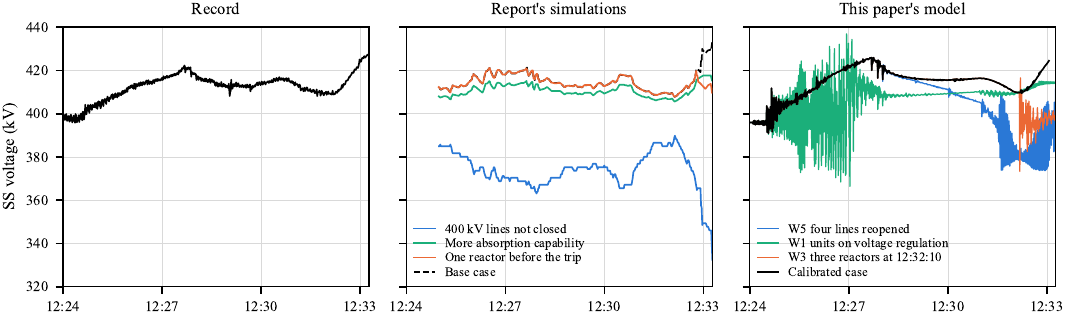}
\caption{SS voltage in the record, in the report's quasi-static simulations, and in this paper's model, on identical axes. Record redrawn from Figs.~2-62 and 4-78, and simulations from Figs.~4-99 and 4-111 to 4-113, of the final report \cite{entsoe26}.}
\label{fig:reportsim}
\end{figure*}

The report simulates the period from 12:25:00 to 12:33:16 with a quasi-static model that starts from a state estimator snapshot of the real system \cite[Section~4.4.3.1]{entsoe26}. The measured exchanges with Portugal and Morocco and the recorded switching actions and trips are imposed in its base case, and seven variants change one element each. Most of these simulations were also presented in \cite[slides~8--11]{chiaramello26}. Fig.~\ref{fig:reportsim} shows the record at SS, the report's base case with three of its variants, and the calibrated case with the nearest studies of this paper. The two models are independent of each other: one has the real network and simplified dynamics, the other a synthetic network and detailed dynamics.

Both base cases follow the two crests of the record and the rise of the last minute, and both lie a few kilovolts above the record before the first crest. The variants and the studies lead to the same three conclusions.
\begin{itemize}
\item \emph{Lines.} Without the ten 400~kV lines closed between 12:07 and 12:26, SS stays between about 360 and 390~kV until 12:32:50 in the report's model \cite[Fig.~4-111]{entsoe26}. In study W5, four of these lines are reopened from 12:28:01, and SS is 387~kV at 12:32:56 instead of 422~kV.
\item \emph{Reactors.} One 150~Mvar reactor at Caparacena, connected shortly before the Granada trip, takes SS from 421 to 411~kV and keeps it at 411 to 415~kV until 12:33:16, against 428 to 430~kV in the report's base case \cite[Fig.~4-113]{entsoe26}. In study W3, three reactors of 150~Mvar at 12:32:10 take SS to 398~kV at 12:32:56.
\item \emph{Conventional units.} In the report's model, more absorption capability of the units in service lowers SS by 4~kV on average to 12:32:56 and keeps it at or below 418~kV \cite[Fig.~4-112]{entsoe26}. In study W1, the units keep their capability and change their control mode, so the two studies are not the same. From 12:28:20 on, once its swing has died out, SS stays at 408 to 415~kV, after the loss of 0.76~GW that the report's simulation does not have. In both models, the conventional units could have reduced the rise of the last minute.
\end{itemize}
The report also holds single exchanges constant. With a constant exchange with Portugal, SS is 5~kV higher at 12:32:00 \cite[Fig.~4-105]{entsoe26}, and with a constant exchange with Morocco it is 3~kV lower on average \cite[Fig.~4-103]{entsoe26}. The report's model is not meant for the oscillations or for the final seconds (p.~304), so the swings that the actions excite in this paper's model (Section~\ref{sec:swings}) cannot be compared with it.

\subsection{Summary of the What-If Studies}

Table~\ref{tab:whatif} collects the studies. Three conclusions are clear on the calibrated case. For the slow rise, the units' control mode, not their capability, was decisive: the same units regulating their voltage (W1), or on the droop without a band (W13b), hold the average voltage with swings of up to 70~kV, while a faster loop inside the band (W13a) brings the trip more than seven minutes earlier. Three reactors at 12:32:10 would still have prevented the first trip, so the last minute was not yet lost at 12:32, but the same reactors at 12:28 or 12:31 overshoot to 360 to 368~kV, because the reference control lets the voltage drift down as freely as up, and every operator action that brought the voltage down excited a swing of 26 to 57~kV peak to peak, so that lowering the voltage in the model also needs damping. Capacity at the edge in voltage control, from compensators of 300~Mvar and more, prevents the trip, and an outer band on the same units only delays it.

\begin{table*}[!t]
\centering
\caption{What-If Studies (Model)}
\label{tab:whatif}
\setlength{\tabcolsep}{3pt}\footnotesize
\begin{tabular*}{\textwidth}{@{\extracolsep{\fill}}L{5.2cm}cccc@{}}
\toprule
Study & SS 12:32:56 & Gr.~220 max & Granada trip & SS swing, kV p-p (Hz) \\
 & kV & pu & & largest after the action; at 12:33:05 \\
\midrule
Calibrated case & 421.8 & 1.072 & 12:33:03.6 & 9 (0.35); -- \\
W1 units on voltage regulation & 414.3 & 1.093$^{a}$ & none & 70 (0.42); 1 \\
W2 full compliance, slope 10 & --$^{c}$ & 1.109$^{a}$ & 12:25:06.6 & 70 before the trip; -- \\
W2b full compliance, slope 5 & 408.9 & 1.069$^{a}$ & none & 59 (0.46); 7 \\
W2c full compliance, half the gains of W2 & 414.3 & 1.099$^{a}$ & none & 71 (0.60); 5 \\
W3 three reactors at 12:32:10 & 398.1 & 1.024 & none & 43; 6 \\
W4 three reactors at 12:28:01 & 365.2 & 1.053 & none; SS to 360~kV & 28 (0.40); 8 (0.70) \\
W5 four lines reopened from 12:28:01 & 387.3 & 1.060 & none & 36 (0.41); 32 (0.67) \\
W6 three reactors at 12:31:01 & 372.0 & 1.042 & none; SS to 368~kV & 29 (0.38); 7 (0.70) \\
W7 Granada relay delay 5~s & 421.8 & 1.072 & 12:33:07.6 & as calibrated \\
W8a--d outer band 415 to 425~kV & 417.2 to 421.0 & 1.065 to 1.071 & 12:33:06 to 12:33:20$^{b}$ & as calibrated \\
W9a, b compensators 300 and 600~Mvar & 405.5, 403.6 & 1.015, 1.010 & none & 5, 3; below 1 \\
W9c compensators 900~Mvar & 402.3 & 1.009 & none & 2; 2 (0.76) \\
W11a reactors of 12:24 back at 12:25:30 & 368.0 & 1.049 & none & 57 (0.39); 13 (0.69) \\
W11b operators' reactors in the south & 370.9 & 1.062 & none & 35 (0.41); 18 (0.67) \\
W12a four more reactors & 364.6 & 1.045 & none & 26 (0.42); 5 (0.70) \\
W12b two more reactors & 372.0 & 1.045 & none & 38 (0.42); 19 (0.70) \\
W13a P.O.~7.4 loop faster & --$^{c}$ & 1.085 & 12:25:24.1 & -- \\
W13b P.O.~7.4 without band & 393.5 & 1.035 & none & 65 (0.60) at the end \\
W14 500~Mvar of distribution capacitance out & 364.5 & 1.050 & none & 57 (0.38); 9 (0.70) \\
\bottomrule
\end{tabular*}
\par\smallskip\parbox{\textwidth}{\footnotesize Granada's relay is set at 1.0727~pu for 1.0~s. Gr.~220 max: before the trip or 12:32:50; for the operator actions, after the action. $^{a}$On the crest of the oscillation. $^{b}$From 415~kV (W8b) at 12:33:20.3, after the time of event~4. $^{c}$The run stops converging before that time, and its trip time is read from the voltage at the relay. Swing: SS over 10~s with a quadratic trend removed, peak to peak, and the dominant frequency where the swing is large; W3: peak to peak in the first seconds.}
\end{table*}

\section{Could the Collapse Have Been Predicted?}\label{sec:predict}

This section answers Q6. It takes the tools that transmission operators use for voltage stability assessment and applies each one, as an operator would have, to the states of the event from 12:24 to the first trip at 12:32:57. Each tool is described, its result on the model is reported, and the reason it would or would not have warned is explained. The section ends with a margin designed for the high-voltage side and a protocol to test all the indices on the same footing.

\subsection{Test Protocol}

The calibrated case stores its full state at 12:25, 12:26, 12:27:30, 12:29, 12:31, 12:32, 12:32:30, and at six later instants. From a stored state, the run is restarted for 40~s twice, once as it is and once with a capacitive step of 50~Mvar at a bus of interest 1~s after the stored state. The difference of the two runs gives the sensitivity of every voltage to a reactive injection at that bus, read 5~s after the step, when the excitation systems and converters have answered, and 30~s after it, when the plant controllers, the tap changers, and the embedded solar have also moved. This is done with the controls in two ways. In the \emph{actual} way, the controls are those of the calibrated case: a unit under the controller (\ref{eq:po74qref}) inside its band drifts back to its reactive output, and one outside it follows the slope $K_D$. In the \emph{nominal} way, as a planning or real-time tool would assume, the integral (\ref{eq:po74int}) of every plant controller is frozen at the stored state, so that every synchronous unit regulates its terminal voltage. Both ways start from the same state and differ only in a gain, so their difference measures the effect of the control modes alone. The first probes are at Granada's 220~kV node and at SS, at 12:25, 12:26, 12:27:30, 12:29, 12:31, and 12:32:30. The modal analysis and the line indices need a load flow state at each instant. They are computed on the network of the case with the bus voltages, angles, and transformer taps of the calibrated run at 12:24, 12:25, 12:26, 12:27:30, 12:29, 12:31, 12:32, 12:32:30, and 12:32:50, and with the shunts switched by then. The loads are taken at constant power, as a planning tool takes them. In the nominal way, every synchronous unit in service is a PV bus. In the actual way, the 107 Spanish units under P.O.~7.4 are PQ buses, because they hold their reactive output on the time scale of minutes. A state estimator that sees only voltages, flows, and injections produces the nominal picture. A model-based estimator that also knows the control modes produces the actual one. The difference between the two is a main result of this section.

An index gives a warning when it crosses a threshold fixed in advance from the states of 12:24 to 12:25, set at three times its change over that minute or at an absolute limit stated for each index. The lead time is the time between the first warning and 12:32:57. A useful index must warn before 12:32:00, when the voltages were back in range and the operators had their last full minute, and should warn by 12:29, when the slow accumulation was visible and manual actions could still help.

\subsection{Modal Analysis of the Reduced Jacobian}

The modal analysis of \cite{gao92}, used in VSAT \cite{vsat}, diagonalizes the reduced Jacobian (\ref{eq:jr}),
\begin{equation}
J_R = \xi\,\Lambda\,\eta, \qquad \Delta V = \sum_m \frac{\xi_m\,\eta_m}{\lambda_m}\,\Delta Q,
\label{eq:modal}
\end{equation}
with right and left eigenvectors $\xi_m$ and $\eta_m$. A small positive eigenvalue $\lambda_m$ marks a weak mode. Its bus participation factors $p_{km} = \xi_{km}\eta_{mk}$ show where it lives, and branch and generator participation follow from the linearized flows. The load flow loses its solution where an eigenvalue reaches zero.

\paragraph*{What it measures}
The eigenvalues measure the distance to singularity of the Jacobian, that is, to the nose of the PV curve. They answer the question ``how much more reactive load can this area take before the voltage collapses''. On April 28, the question was the opposite one: how much more reactive surplus can this area take before the voltage reaches a relay setting. The eigenvalues contain the answer only indirectly, through their size, because $1/\lambda_m$ is the modal sensitivity of voltage to reactive injection.

\paragraph*{Result on the model}
In the nominal way, the smallest eigenvalue whose mode lies in Iberia is 0.31 to 0.37~pu (100~MVA base) at every instant from 12:24 to 12:32:50 (Table~\ref{tab:l1track}). It moves by less than 0.07 through the event and has no trend toward the first trip. Its mode is spread over the Spanish 132 to 400~kV network, with no bus above 0.1\% participation. A tool that watched this eigenvalue would have seen a healthy and unchanging system.

In the actual way, the picture changes in kind, not in degree. The reduced Jacobian has one negative eigenvalue, $-0.08$ to $-0.11$~pu, at every instant from 12:24 on, and its mode is again spread evenly over the whole Spanish network. A negative eigenvalue of the static Jacobian means that the voltage level of Spain as a whole has no static restoring force when every unit under P.O.~7.4 holds its reactive output. The lightly loaded network produces more reactive power as the voltage rises, the units do not absorb more, and constant power loads absorb no more either. In the dynamic model, the level was held by the units' fast excitation control, by the droop of the units outside the band, by the voltage dependence of the loads, and by the tap changers, which a static picture does not contain. In the model, the slow ascent of the event is the visible face of this missing restoring force, which is Proposition~\ref{prop:soft} in static form. The eigenvalue hardly changes between 12:24 and 12:32:50, so it does not warn of the trip either. Modal analysis in the actual way identifies a structural weakness of the operating mode, which is worth knowing in planning. It gives no lead time in operation. The predictive use of the modal analysis is therefore through its sensitivities, not through its eigenvalues.

\subsection{Bus Sensitivities $\partial Q_i/\partial V_i$}

The QV curve of a bus $i$ gives the reactive injection needed at the bus to hold a voltage, and its slope $\partial Q_i/\partial V_i$ is the local stiffness. Its inverse, the diagonal of $J_R^{-1}$, is the sensitivity $S^{Q}_{ii}$ of the bus voltage to its own injection. On the low side, a slope that turns negative marks the far side of the QV curve's minimum. On the high side, the relevant reading is different. The stiffness tells how many megavars of surplus at the bus raise its voltage by one kilovolt. Divided into the distance to the nearest relay threshold, it gives the surplus the bus can still take.

\paragraph*{Result}
The static sensitivities of the nominal way are 3.1 to 3.4~kV per 100~Mvar at Granada's 220~kV node and 2.5 to 2.8~kV at SS at every instant. They agree with the nominal dynamic probes of Section~\ref{sec:sensres}, 3.6 to 3.8 and 3.0 to 3.9~kV, so the static model of the nominal tool is consistent with the dynamics it assumes. The stiffness at SS, 36 to 40~Mvar per kilovolt, lies inside the range of 14 to 44~Mvar per kilovolt implied by the report's short circuit powers of 5.5 to 17.5~GVA. In the actual way, the static sensitivities are lower, 2.1 to 2.5~kV at Granada and 2.1 to 2.6~kV at SS, because the negative eigenvalue enters the inverse of the Jacobian with its sign. The actual dynamic probes show the opposite, 5.5 to 6.6~kV at Granada and 5.6 to 8.2~kV at SS within 30~s, about twice the nominal static values. A static sensitivity with a negative eigenvalue is the value at an equilibrium that the plant loops would leave, so it must not be read as a stiffness. Neither the static nor the dynamic stiffness has a trend between 12:24 and 12:32:30. The bus stiffness therefore says how soft the model's south was, by a factor of about two when the control modes are right and the loops are simulated, but gives no time signal. Its predictive value lies in the margin $\mu$ below, which combines it with the distance to the relay.

\subsection{Line Reactive Power Sensitivities}

Equation (\ref{eq:qline}) gives the reactive absorption of a line as a function of its flow. Two quantities follow for each corridor. The loading ratio $P/P_{\mathrm{SIL}}$ tells whether the corridor absorbs or generates. The sensitivity
\begin{equation}
\sigma_\ell = \frac{\partial Q_{\ell}}{\partial P_{\mathrm{exp}}}
\label{eq:sigline}
\end{equation}
of its net absorption to an export or generation change tells how much surplus the next schedule change will release. A system-wide index is the sum of $\sigma_\ell$ over the corridors out of the south west, weighted by the voltage sensitivity of the critical bus to each corridor's ends. Multiplied by a planned or likely change, such as the cut of the export to Portugal at 12:30 or the downward reserve that was being activated, it predicts the surplus before it happens. This is the one index in this section that looks forward in time, because the schedule changes are known minutes ahead.

\paragraph*{Result}
The line indices $L_{mn}$ and FVSI stay at 0.068 to 0.104 at most on the Spanish 400~kV lines at every instant. The Spanish 400~kV circuits ran at a median of 0.37 to 0.43 of their natural load at every instant, and 74 to 76\% of them were below it, taking 500~MW as the natural load of a 400~kV circuit (assumption). Between 65 and 84 of the 351 circuits delivered reactive power at both ends. The corridor sensitivity is computed in the nominal way as the change of the net reactive absorption of all Spanish 400~kV circuits when the southern converter plants reduce their output by 100~MW and the balance is taken outside Iberia. A cut of 100~MW releases 127 to 169~Mvar from the circuits, 1.3 to 1.7~Mvar per megawatt, and raises Granada's 400~kV node by 0.8 to 1.2~kV in the nominal picture alone. In the model, the 12:30 change of 0.4 to 0.5~GW therefore released several hundred megavars, against a margin $\mu$ of 117~Mvar at 12:29 and 121~Mvar at 12:31. An operator who knew the schedule had a forecast of the rise a few minutes ahead. The line indices of the low side, Lmn \cite{moghavvemi98} and FVSI \cite{musirin02}, peaked at about 0.10 at 12:24 and fell to 0.07 by 12:32:50 as the corridors unloaded. Their limit is 1. They reported a system moving away from instability while it moved toward the first trip.

\subsection{Thevenin Equivalents From Measurements}

A Thevenin equivalent seen from a bus $k$, $V_k = E_{\mathrm{th}} - Z_{\mathrm{th}} I_k$, can be estimated from a window of phasor measurements of $V_k$ and $I_k$ by least squares \cite{vu99,corsi08}. Low-side indices compare the load impedance $|Z_k|$ with $|Z_{\mathrm{th}}|$ and warn as the ratio approaches one. On the high side, the relevant quantities are the open circuit voltage $|E_{\mathrm{th}}|$ and the reactive stiffness implied by $Z_{\mathrm{th}}$. A rising $|E_{\mathrm{th}}|$ with a steady local load means that the surplus is building in the system behind the bus. An $|E_{\mathrm{th}}|$ close to the relay threshold means that the bus has little room even before its own flow changes.

\paragraph*{Result and limits}
The probes of Section~\ref{sec:sensres} give the Thevenin reactance directly, as the voltage change per megavar. Seen from Granada's 220~kV node, it is 0.025 to 0.030~pu (100~MVA) in the actual way within 30~s, a short circuit power of 3.4 to 4.0~GVA, and 0.016 to 0.017~pu, 5.8 to 6.2~GVA, in the nominal way. Seen from SS, it is 0.014 to 0.021~pu in the actual way, 4.9 to 7.1~GVA, against 0.008 to 0.010~pu, 10.3 to 13.2~GVA, in the nominal way. The equivalent a measurement-based estimator would find is the actual one, because it sees the units as they behave. The estimates from moving windows of PMU-like voltages and currents, and the trend of $|E_{\mathrm{th}}|$, are not computed here. Two limits apply. The estimate needs the system behind the bus to stay unchanged over the window, which it did not during switching and schedule changes. The estimate also sees the system as it behaves, so it sees the units holding their reactive output, which is an advantage over the nominal model. The test computes the estimates from the model's voltages and currents at the PMU sites, sampled as a PMU would, with windows of 10, 30, and 60~s.

\subsection{Dynamic State Estimation}

A dynamic state estimator tracks the states of machines and controls, not only the voltages and flows, from phasor measurements and a dynamic model \cite{zhao19,ghahremani11}. For this event, it would have provided three things a static estimator could not. The first is the control mode of each unit: whether its reactive output followed the voltage or stayed at its reference, which is exactly the difference between the nominal and the actual sensitivities above. The second is the dynamic margin (\ref{eq:mdyn}) of each unit, from its estimated control states and limits. The third is a starting state for a look-ahead simulation that includes the slow controls and the protection, run faster than real time, which could have answered directly whether the next schedule change or the next minute of renewable decline would reach a relay setting.

Whether this was possible on the day is a question of data as much as of algorithms. A dynamic state estimator needs PMUs at or near the large units and validated models of their controls, including their plant controllers. The report shows that the P.O.~7.4 behavior of individual units was itself uncertain. A reduced form is proposed here and left for future work: estimate, from the PMU-like outputs of the model at the 400~kV nodes and at the terminals of the largest units, the effective slope $\partial Q_i/\partial V_i$ of each unit over a moving window, and use it in place of the nominal assumption of voltage regulation when the sensitivities and margins are computed. This is a modest estimator. It is also what the event called for.

\subsection{A Margin to the First Relay Threshold}

The indices above share one weakness. They measure distances to the wrong boundary or in the wrong units. The boundary that mattered on April 28, in the model, was the first relay setting, and the quantity that moved the system toward it was a reactive surplus. Equation (\ref{eq:cascade}) suggests a margin in those terms. For each relay $r$ with threshold $V^{\mathrm{trip}}_r$ and each likely change $u$ of the system, a reactive surplus at a set of buses, a cut of renewable output in a region, or a schedule change, define
\begin{equation}
\mu_r(u) = \frac{V^{\mathrm{trip}}_r - V_r}{\partial V_r/\partial u}, \qquad \mu(u) = \min_r \mu_r(u),
\label{eq:mu}
\end{equation}
where the sensitivity is computed in the actual way, with the measured or estimated control modes, and the minimum is taken over the relays with $\partial V_r/\partial u > 0$, the only ones that the change $u$ moves toward their thresholds. The margin $\mu(u)$ is the amount of the change $u$, in megavars or megawatts, that brings the first relay to its threshold. A second number completes it. With the rate $\dot u$ at which the change is happening or scheduled to happen, $\mu(u)/\dot u$ is the time to the first threshold crossing. The relay operates only if the voltage stays above its threshold for the relay's delay, so the time to the first trip is $\mu(u)/\dot u$ plus that delay, provided the voltage does not fall back within it.

A margin of the same kind, the renewable generation in megawatts that can be lost before the generators' overvoltage thresholds are reached, is defined and computed on load flows of 12:30 in \cite{rouco26}. There, the slope of the voltage against the lost generation steepens after about 1000~MW but stays far from vertical, and the binding limit is the protection settings rather than a collapse point, in agreement with the findings here. That study draws on network and generation data of the Spanish utilities. The dynamic model, with its own assumed representation of the unit controls, adds the time dimension of the same absorption: how much of it the controls deliver within the minute (Section~\ref{sec:margins}). Equation (\ref{eq:mu}) adds the control modes and applies to any change $u$. The margin has three properties that the low-side indices lack. It is measured in the units in which operators act, megavars of reactors and megawatts of schedule. It includes the protection settings, which on the high side are the real limits. It depends on the control modes, so it falls when units stop regulating even if no voltage has moved. A cascade check completes it: after the first relay trips, (\ref{eq:cascade}) gives the voltage step at every other relay, and the margin is recomputed. If the recomputed margin of any relay is negative, the first trip starts a cascade.

\paragraph*{Result}
The margin is computed for the model's Granada relay at its fitted equivalent setting of 1.0727~pu for 1~s (Section~\ref{sec:tricky}), with the sensitivity from the probes at Granada (Section~\ref{sec:sensres}). In the actual picture, it is 117 to 229~Mvar from 12:25 on and close to zero at 12:27:30. In the nominal picture, it is 1.5 to 1.8 times larger until 12:31. With a warning level of one reactor, 150~Mvar, the margin warns in the actual picture at 12:26, about 7~minutes before the first trip, and again at 12:27:30, 12:29, and 12:31. In the nominal picture, it warns only at 12:27:30. It does not warn more sharply in the last minute, because the margin was not shrinking then. What grew was the rate of the surplus. The cascade check after the loss of Granada lies beyond the calibrated case, which ends at the Granada trip, and is not reported.

\subsection{Sensitivities and Margins on the Calibrated Case}\label{sec:sensres}

Table~\ref{tab:sens} gives the sensitivities of the actual picture from the probe restarts. A reactive surplus of 100~Mvar at Granada's 220~kV node raises that node by 3.9 to 4.1~kV within 5~s and by 5.5 to 6.6~kV within 30~s. The same surplus at SS raises SS by 3.6 to 4.3~kV and 5.6 to 8.2~kV. The 30~s values are 1.4 to 1.9 times the 5~s values at every instant but 12:27:30 and 12:32:30, where the probe brings the Granada trip forward. In the model, the slow controls do not stiffen the south. They soften it further, because the plant controllers inside their band move their units back toward the reactive reference while the voltage rises. A probe at Granada moves NWS by 0.7 to 1.1~kV per 100~Mvar within 5~s and by 1.1 to 2.1~kV within 30~s, and it moves SF by less than 0.5~kV. The surplus therefore spreads within Spain in the slow time frame and stops at the French border.

The margin (\ref{eq:mu}) to the model's Granada relay, for a surplus at Granada and the 30~s sensitivity, is 204~Mvar at 12:25 and 142~Mvar at 12:26. At 12:27:30, it is 5 to 9~Mvar. There the base run crests at 1.0718~pu at 12:27:45, just below the setting, and the probe at Granada takes the node over the setting within 0.1~s of its step in both pictures. The equivalent setting was chosen just above that crest (Section~\ref{sec:tricky}), so this near miss is a property of the fit and is not read as a prediction. The margin recovers to 117~Mvar at 12:29 and 121~Mvar at 12:31 and is 229~Mvar at 12:32:30 on the 5~s sensitivity, because the Granada trip of 12:33:03.6, which the probe brings forward, falls into the 30~s window there.

Two readings follow. First, in the model, the margin in megavars was never large. It stayed between about 115 and 230~Mvar from 12:25 on, about one reactor, and was close to zero at 12:27:30. It is small compared with the 700~Mvar of reactors switched between 12:26:54 and 12:28:01 and with the 400 to 500~MW schedule changes of 12:30, whose corridor release is of the same order (Section~\ref{sec:mech}). Second, the margin was not falling at 12:32:30. What changed in the last minute was the rate of the surplus, not the margin, so a margin index alone gives its warning at 12:26 to 12:29 and then a steady low reading. The warning that the last minute needs is the time to the first trip, $\mu/\dot u$, computed with the rate of the surplus. In the model, the Granada 220~kV node fell between 12:31 and 12:32, so the rate of the surplus was negative and the time to the trip infinite. From 12:32:15 to 12:32:30, it rose by 0.15~kV/s, which with the 5~s sensitivity of 3.9~kV per 100~Mvar is a surplus growing at 3.9~Mvar/s. At 12:32:30, the estimate $\mu/\dot u$ is 229/3.9, about 59~s, against the 34~s that remained in the model. The time to the trip therefore warns in the last minute, longer than the true time, and too late for manual action, about half a minute ahead. The early warning of 12:26 to 12:29 is the one that left time to act.

The nominal picture starts from the same states with the integral (\ref{eq:po74int}) of every plant controller frozen, so that every synchronous unit regulates its terminal. Its sensitivities are those a planning or real-time tool would compute. At Granada, they are 3.4 to 3.8~kV per 100~Mvar within 5~s and 3.6 to 3.8~kV within 30~s, and at SS 2.9 to 3.8 and 3.0 to 3.9~kV. The 30~s value hardly exceeds the 5~s value, because nothing slow undoes the response of the units. A probe at Granada moves NWS by 0.1 to 0.3~kV per 100~Mvar within 30~s, against 1.1 to 2.1~kV in the actual picture. The nominal margin is 370~Mvar at 12:25, 226~Mvar at 12:26, 178~Mvar at 12:29, and 188~Mvar at 12:31, that is, 1.5 to 1.8 times the actual margin, and 262~Mvar at 12:32:30 on the 5~s sensitivity. A nominal tool would therefore have seen a network up to 2.5 times as stiff as the model's actual picture, a surplus that stays local instead of spreading to the northwest, and margins well above one reactor where there was one or less.

Two results do not depend on the picture. At 12:27:30, the probe at Granada takes the node over the relay setting in both pictures, and the margin is 5 to 10~Mvar in both. The sensitivities of the first second are the same in the two pictures, because the plant controllers have not yet acted. The near miss of 12:27:30 is a property of the model's state, not of the controls, and a nominal tool would have seen it. The second result concerns the last minute. In the nominal run from 12:32:30 without a probe, the Granada node peaks at 1.047~pu and nothing trips by 12:33:10. In the actual run from the same state, it trips at 12:33:03.6. Freezing the plant controllers 34~s before the first trip, that is, letting every unit regulate its terminal from then on, is enough to stop the last minute rise in the model. This is the clearest single statement of the role of the control modes, and the what-if W1 of Section~\ref{sec:whatif} tests it over the whole event, where regulation needs damping to go with it.

\begin{table}[!t]
\centering
\caption{Sensitivities (kV per 100 Mvar) and Margin to the Granada Relay, Actual (A) and Nominal (N) Pictures}
\label{tab:sens}
\setlength{\tabcolsep}{3pt}
\begin{tabular}{@{}lcccccccc@{}}
\toprule
 & \multicolumn{2}{c}{Granada} & \multicolumn{2}{c}{SS} & \multicolumn{2}{c}{NWS from Gr.} & \multicolumn{2}{c}{$\mu$ (Mvar)} \\
\cmidrule(lr){2-3}\cmidrule(lr){4-5}\cmidrule(lr){6-7}\cmidrule(l){8-9}
Time & A & N & A & N & A & N & A & N \\
\midrule
12:25:00 & 6.6 & 3.6 & 8.2 & 3.2 & 2.1 & 0.1 & 204 & 370 \\
12:26:00 & 6.1 & 3.8 & 6.8 & 3.9 & 1.5 & 0.3 & 142 & 226 \\
12:27:30 & \multicolumn{6}{c}{the probe trips the relay in both} & 5 & 8 \\
12:29:00 & 5.5 & 3.6 & 5.6 & 3.2 & 1.1 & 0.2 & 117 & 178 \\
12:31:00 & 5.7 & 3.7 & 6.1 & 3.3 & 1.4 & 0.3 & 121 & 188 \\
12:32:30 & 3.9$^{*}$ & 3.4$^{*}$ & 3.6$^{*}$ & 2.9$^{*}$ & 0.8$^{*}$ & 0.5$^{*}$ & 229$^{*}$ & 262$^{*}$ \\
\bottomrule
\multicolumn{9}{@{}p{0.95\columnwidth}@{}}{\footnotesize Probe of 50~Mvar, capacitive, 1~s after the stored state, read 30~s after the step. $^{*}$5~s values: in A the 30~s window at 12:32:30 reaches the trip. At 12:27:30, the base run crests just below the equivalent setting.}
\end{tabular}
\end{table}

\subsection{Answer to the Question}

Table~\ref{tab:indices} gives the lead times of the indices on the model. The answer the model supports is the following. On the model and in the studied operating conditions, the classical tools based on the saddle node, used as they are built, would not have given an effective warning of the collapse. Their eigenvalues and indices measure the distance to a nose that the model never approached, and their nominal assumption of voltage regulating units hides the softness that decided the simulated event. The same tools, used with the actual control modes and read as sensitivities toward a relay threshold rather than as distances to singularity, would have shown a soft and thin southern network from 12:24 and a forecast of the rise from the scheduled changes. Thevenin equivalents from measurements see the actual behavior, and the probes show that they would have found a south about half as stiff as the nominal model, but they give no time signal of their own. The dynamic margin weighted to Granada (Section~\ref{sec:margins}) was below one reactor at every instant, a standing warning from 12:24 that the capability on the map would not act within the minute. A dynamic state estimator supplies what the static tools lack, the control modes, and is therefore the enabling step for prediction. All these statements are about the synthetic model and its assumed controls. They show what the tools can and cannot see in a system that behaves as the model does.

\begin{table}[!t]
\centering
\caption{Lead Time of Each Index Before the First Trip (12:32:57)}
\label{tab:indices}
\begin{tabular}{@{}L{3.6cm}cc@{}}
\toprule
Index & Nominal modes & Actual modes \\
\midrule
Smallest eigenvalue of $J_R$ & none & none$^{a}$ \\
Bus stiffness at Granada & none & none \\
Line indices Lmn, FVSI & none & -- \\
Corridor sensitivity, 12:30 change & \multicolumn{2}{c}{from the schedule$^{b}$} \\
Thevenin reactance (probes) & none & none \\
Dynamic margin $M_k(60~\mathrm{s})$, Granada & -- & $\geq 537^{c}$ \\
Margin to first relay $\mu$ & 327 & 417 \\
Time to first crossing $\mu/\dot u$ & -- & 27 \\
\bottomrule
\multicolumn{3}{@{}p{0.95\columnwidth}@{}}{\footnotesize Lead times in seconds before 12:32:57 on the model, threshold rule of the test protocol. ``none'': no crossing before the trip. For $\mu$, the warning level is one reactor, 150~Mvar, checked at the probe instants, and for $M_k$ the same level. $^{a}$One negative eigenvalue at every instant from 12:24, unchanged. $^{b}$1.3 to 1.7~Mvar released per MW of southern output cut, known as soon as the change is scheduled. $^{c}$Below one reactor from 12:24, a standing warning.}
\end{tabular}
\end{table}

\appendices
\section{Assumptions and Proofs}\label{app:proofs}

\subsection{Standing Assumptions}

\textbf{A1 (time scale separation).} Write the model as $\dot x = f(x,y,v,w)$, $0 = g(x,y,v,w)$ for the fast states $x$ (machines and exciters) and the network variables $y$, and $\dot v = \varepsilon\,\kappa(v, y, w)$ for the references of the banded units, $\kappa = K(q^{\mathrm{ref}} - Q)$ with $K = \operatorname{diag}(k_i)/\varepsilon$ of order one. For every frozen $(v,w)$ in the region of interest, the fast subsystem has an isolated equilibrium $(x^\ast,y^\ast)(v,w)$, $g_y$ is nonsingular there, and the fast linearization is Hurwitz uniformly. Then the reduced (slow) model is $\dot v = \varepsilon\,\kappa(v, y^\ast(v,w), w)$, and by Tikhonov's theorem \cite{khalil} a hyperbolic equilibrium of the reduced model that is exponentially stable (unstable) is, for $\varepsilon$ small enough, an exponentially stable (unstable) equilibrium of the full model.

\textbf{A2 (stiff exciters).} On the fast equilibrium, the terminal voltage of each unit equals its reference, $V_{t,i} = v_i$. (A finite exciter gain replaces $v_i$ by $V_{t,i}$ plus a droop, which perturbs $M_{\mathcal B}$ by a diagonal term of the order of the inverse gain, see the Remark at the end of the Appendix.)

\textbf{A3 (quasi-static staircase).} Between two relay operations, the network settles to the equilibrium of A1. A trip changes the injections of one plant by $(-P_j,-Q_j)$ and leaves a fast equilibrium that the network reaches before the next trip.

Notation. For a symmetric matrix $A$, $\operatorname{In}A = (n_+, n_-, n_0)$ counts its positive, negative, and zero eigenvalues. $A\succ 0$ means symmetric positive definite. For index sets $\alpha,\beta$, $A[\alpha,\beta]$ is the submatrix and $A[\alpha] = A[\alpha,\alpha]$. If $A[\alpha]$ is nonsingular, $A/A[\alpha] = A[\bar\alpha] - A[\bar\alpha,\alpha]A[\alpha]^{-1}A[\alpha,\bar\alpha]$ is the Schur complement.

\subsection{Linear Algebra Lemmas}

\textbf{Lemma A1 (Haynsworth \cite{haynsworth}).} If $A$ is symmetric and $A[\alpha]$ is nonsingular, then $\operatorname{In}A = \operatorname{In}A[\alpha] + \operatorname{In}(A/A[\alpha])$.

\emph{Proof.} With $L = \begin{bmatrix} I & 0\\ -A[\bar\alpha,\alpha]A[\alpha]^{-1} & I\end{bmatrix}$ (rows and columns ordered $\alpha,\bar\alpha$), $LAL^{\top} = \operatorname{diag}(A[\alpha], A/A[\alpha])$. $L$ is nonsingular, so Sylvester's law of inertia gives the claim. $\square$

\textbf{Lemma A2.} If $A$ is nonsingular and $A[\alpha]$ is nonsingular, then $(A^{-1})[\bar\alpha] = (A/A[\alpha])^{-1}$.

\emph{Proof.} This is the block inverse formula, read off from the factorization in the proof of Lemma A1. $\square$

\textbf{Lemma A3 (diagonal scaling).} Let $K$ be diagonal with positive entries and $M$ real.
\begin{enumerate}
\item If $M$ is symmetric, $-KM$ is Hurwitz if and only if $M\succ 0$.
\item If $M + M^{\top} \succ 0$, then $-KM$ is Hurwitz for every such $K$.
\item If $\det M < 0$, then $-KM$ has a real positive eigenvalue for every such $K$.
\end{enumerate}

\emph{Proof.} (1) $KM = K^{1/2}(K^{1/2}MK^{1/2})K^{-1/2}$ is similar to the symmetric matrix $K^{1/2}MK^{1/2}$, which is congruent to $M$. Its eigenvalues are real and, by Sylvester's law, have the signs of the eigenvalues of $M$. (2) Take $P = K^{-1}\succ 0$. Then $(-KM)^{\top}P + P(-KM) = -(M^{\top} + M) \prec 0$, and the Lyapunov theorem gives that $-KM$ is Hurwitz. (3) Let $n$ be the order. A real Hurwitz matrix has $\det$ of sign $(-1)^n$, because its complex eigenvalues come in conjugate pairs with positive products and its real eigenvalues are negative. $\det(-KM) = (-1)^n\det K\det M$ has the sign of $(-1)^{n+1}$. So $-KM$ is not Hurwitz, and since the sign of the determinant is the sign of the product of the real eigenvalues times positive numbers, $-KM$ has an odd number of real positive eigenvalues, hence at least one. $\square$

\textbf{Lemma A4 (Cauchy interlacing \cite{horn}).} If $A$ is symmetric of order $n$ and $B = A[\alpha]$ with $|\alpha| = m$, then $\lambda_k(A)\le\lambda_k(B)\le\lambda_{k+n-m}(A)$ for $k = 1,\dots,m$ (eigenvalues in increasing order). In particular, $\lambda_{\min}(B)\ge\lambda_{\min}(A)$ and $n_-(B)\le n_-(A)$. $\square$ (These two consequences are the only ones used. The general interlacing inequalities are cited.)

\subsection{Proofs of Section~\ref{sec:theory}}

\textbf{Lemma 1.} Under A1 and A2, the fast equilibrium is the load flow in which the banded and continuous terminals are PV buses with voltage magnitudes $v_i$ and the other buses of the region are PQ buses. Differentiate the reactive power equations of the banded terminals with respect to $v_{\mathcal B}$ along this load flow, with the active power equations and the PQ buses' equations satisfied. By the implicit function theorem (the load flow Jacobian with all units PV is nonsingular, which we assume with A1), eliminating the angles and the PQ voltages gives exactly the Schur complement of the nominal block $J_N$ in $J_R(\mathcal P\cup\mathcal T_{\mathcal B})$, which is $M_{\mathcal B}$. The inertia relation is Lemma A1. $\square$

\textbf{Theorem 1, general form.} Under A1 and A2, and for $\varepsilon$ small enough, the in-band equilibrium is locally exponentially stable for every choice of the gains $k_i>0$ if $M_{\mathcal B} + M_{\mathcal B}^{\top}\succ 0$, and unstable for every choice of the gains if $\det M_{\mathcal B} < 0$. When the reduced Jacobians are symmetric, it is stable if and only if $M_{\mathcal B}\succ 0$, equivalently $J_A[\overline{\mathcal T_{\mathcal C}}]\succ 0$ when $J_N\succ 0$.

\emph{Proof.} Inside the band, $q^{\mathrm{ref}}_i = Q_{0,i}$ is constant, so the reduced model linearizes to $\dot{\delta v} = -K M_{\mathcal B}\,\delta v$. Lemma A3 gives the three statements for the reduced model, and A1 (Tikhonov) carries them to the full model for $\varepsilon$ small enough, with the bound on $\varepsilon$ depending on the gains. The statement for every choice of the gains therefore holds for the reduced model, and for the full model only while the separation holds. In the symmetric case, $J_A[\overline{\mathcal T_{\mathcal C}}] = J_R(\mathcal P\cup\mathcal T_{\mathcal B})$ (fixing a voltage magnitude deletes a row and a column of the reduced Jacobian, and the angle elimination is the same in both pictures), and Lemma A1 with $J_N\succ 0$ gives $\operatorname{In} J_A[\overline{\mathcal T_{\mathcal C}}] = (|\mathcal P|,0,0) + \operatorname{In}M_{\mathcal B}$, so the two conditions coincide. The ``only if'' carries to the full model for a hyperbolic equilibrium. When $M_{\mathcal B}$ is singular, the linear test is inconclusive, as in Corollary~1. $\square$

\textbf{Corollary 1.} Part 1 is Lemma A4 applied to $A = J_A[\overline{\mathcal T_{\mathcal C}}]$ and $B = J_A[\overline{\mathcal T_{\mathcal C'}}]$, a principal submatrix of $A$. Part 2 follows from Lemma A4 with $\lambda_{\min}(J_A)>0$. Part 3: apply Lemma A1 to $J_A$ with $\alpha = \overline{\mathcal T_{\mathcal C}}$, $\operatorname{In}J_A = \operatorname{In}J_A[\overline{\mathcal T_{\mathcal C}}] + \operatorname{In}(J_A/J_A[\overline{\mathcal T_{\mathcal C}}])$, and Lemma A2, $J_A/J_A[\overline{\mathcal T_{\mathcal C}}] = \bigl((J_A^{-1})[\mathcal T_{\mathcal C}]\bigr)^{-1}$, whose inertia equals that of $(J_A^{-1})[\mathcal T_{\mathcal C}]$. Hence $n_-(J_A[\overline{\mathcal T_{\mathcal C}}]) = n_-(J_A) - n_-\bigl((J_A^{-1})[\mathcal T_{\mathcal C}]\bigr)$, which is zero exactly when the continuous units' sensitivity block carries all $n_-(J_A)$ negative eigenvalues. Since that block has order $|\mathcal T_{\mathcal C}|$, at least $n_-(J_A)$ terminal buses of continuous units are needed. (When $J_A[\overline{\mathcal T_{\mathcal C}}]$ is singular the equilibrium is not hyperbolic and the linear test is inconclusive.) $\square$

\textbf{Corollary 2.} With an in-band slope, the reference becomes $q^{\mathrm{ref}}_i = Q_{0,i} - s\,m_i(v_i - v_i^0)/v_i^0$ (A2; deviations in per unit of the voltage, the coordinates of Theorem~1, in which the slope enters as $sD_m$), so the linearization is $-K(M_{\mathcal B} + sD_m)$. By Lemma A3, it is Hurwitz for all gains if $M_{\mathcal B} + M_{\mathcal B}^{\top} + 2sD_m\succ 0$, that is, if $s > -\lambda_{\min}(D_m^{-1/2}\tfrac{1}{2}(M_{\mathcal B}+M_{\mathcal B}^{\top})D_m^{-1/2})$, and in the symmetric case only then. The stabilizing slopes are those above $s^\ast = \max(0, -\lambda_{\min}(\cdot))$. When $s^\ast>0$, it is an infimum and not attained: at $s=s^\ast$ an eigenvalue is zero. $\square$

\textbf{Theorem 2 (trapping), precise form.} Consider the reduced model above the band with every banded unit's control point above $V_{\mathrm{hi}}$,
\begin{equation}
\dot v = K\bigl(Q_0 - \Phi(V(v,w)) - h(v,w)\bigr),
\label{eq:above}
\end{equation}
with $\Phi_i(V) = m_i\min(\phi_i'(V_{c,i}-V_{\mathrm{hi}}),\,\bar\phi_i)$ and a rate limit. Assume:
\begin{enumerate}
\item[(C)] cooperativity: the right side of (\ref{eq:above}) is Lipschitz in $v$, with one constant for all admissible surpluses, and quasimonotone, its $i$th component nondecreasing in $v_j$ for $j\ne i$ (where it is differentiable its Jacobian is Metzler), and the right side and the relay voltages are nondecreasing in the surplus $w$, the relay voltages also in $v$.
\item[(E)] edge strength: there is a reference vector $\bar v$ with control voltages at or below $V_{\mathrm{hi}} + \eta$, with $\eta>0$ the excursion above the band that the design allows, and relay voltages below $V_R$ at $(\bar v, W)$, the worst admissible surplus, such that the right side of (\ref{eq:above}) is nonpositive at $(\bar v, w)$ for every admissible surplus $w\le W$.
\item[(M)] margin: from any state with control voltages at or below $V_{\mathrm{hi}}$, the relay voltages stay below $V_R$ during the time $T_r$ the rate-limited references need to move from their entry value to $\bar v$, and at its end the references satisfy $v\le\bar v$, for every surplus history with $w\le W$ and steps at most $\Delta W$.
\end{enumerate}
Then every trajectory that enters the region above the band keeps the relay voltages below $V_R$ during the response time $T_r$ and is in $\{v\le\bar v\}$ at its end, by (M), and from then on keeps $v(t)\le\bar v$ and the relay voltages below $V_R$, for as long as the control voltages stay above $V_{\mathrm{hi}}$. The same holds on every later excursion above the band, because (M) applies again from its entry state.

\emph{Proof.} By (C), the system (\ref{eq:above}) is cooperative (its Jacobian is Metzler), and by monotonicity in $w$ the trajectories are ordered by the surplus. By (E), $\bar v$ is an upper solution for the worst surplus: the vector field points into $\{v\le\bar v\}$ on the faces of the box where $v_i = \bar v_i$. Kamke's comparison theorem for cooperative systems \cite{smith} then gives that $v(0)\le\bar v$ implies $v(t)\le\bar v$ for all $t\ge 0$ and every admissible surplus. During the response time, the references may lag their target, and (M) states that the relay voltages stay below $V_R$ in that interval. By (M), the trajectory is in $\{v\le\bar v\}$ at the end of $T_r$, and by (E) and the comparison theorem it stays in that set from then on. After it, $v\le\bar v$ and monotonicity of the relay voltages in $v$ keep them below their value at $\bar v$, which is below $V_R$ by (E). On a later excursion above the band, (M) applies again from its entry state. $\square$

Condition (C) holds when each unit's control point is its terminal and $M$ has the sign pattern of an inductive network (a Z-matrix: raising the voltage at one unit lowers the reactive output of the others). With control points in the network, it requires $-M_{ij}\ge m_i\phi_i'\,\partial V_{c,i}/\partial v_j$ for $i\ne j$, that is, the coupling of the reactive outputs must outweigh the coupling of the droops. Conditions (E) and (M) reduce, for a single common mode with sensitivity $S$, to the inequalities of Section~\ref{sec:theory}, as follows.

\textbf{Corollary 5 (one common mode).} Let the slow loop above the band be scalar, $\dot v = F(v,d)$, with the physical reference $v$ (a higher reference raises the voltage) and the surplus $d$, $0\le d\le W$. As in Theorem~2, let $F$ be Lipschitz in $v$, with one constant for all admissible $d$, and nondecreasing in $d$. Let the loop not raise the reference when there is no net surplus: $F(v,d)\le 0$ whenever $d-\Phi_d(v)\le 0$. Let the delivered obligation (absorption) $\Phi_d(v)\ge 0$ be nonincreasing in $v$, because a lower reference absorbs more, and let $\bar v$ be the reference at which the full obligation is delivered, $\Phi_d(\bar v) = \Phi$. Then $v\le\bar v$ implies $\Phi_d(v)\ge\Phi$, so reaching $v\le\bar v$ and delivering the obligation are the same condition. Let the relay voltages move with the net surplus on the slow manifold, $V_{\mathrm{rel}} = V_R^{\mathrm{hi}} + S\,(d - \Phi_d(v))$ with $S\ge 0$, where $d$ is counted from the entry into the region above the band at $t_0$, so that $d(t_0) = 0$, and $V_R^{\mathrm{hi}}$ is the relay voltage at the entry. Let the rate-limited reference reach $\bar v$ within $T_r$ of the entry, and let the surplus have rate at most $\dot d_{\max}$ between steps and at most one step, of size at most $\Delta W$, within $T_r$. If $W\le\Phi$, so that $d-\Phi\le 0$ for every admissible surplus $d$, and $V_R - V_R^{\mathrm{hi}} > S(\dot d_{\max}T_r + \Delta W)$, then (C), (E), and (M) of Theorem~2 hold, and Theorem~2 keeps the relay voltages below $V_R$ for all $t\ge t_0$ while the control voltages stay above the band.

\emph{Proof.} The proof establishes the hypotheses of Theorem~2 and then invokes it. (C): $F$ is Lipschitz in $v$, uniformly in $d$, and nondecreasing in $d$ by assumption. The quasimonotone condition holds for any scalar loop, because it concerns only the components $j\ne i$. $V_{\mathrm{rel}}$ is nondecreasing in $v$, because $\Phi_d$ is nonincreasing and $S\ge 0$, and nondecreasing in the surplus through $d$. (E): at $\bar v$ the delivered obligation is $\Phi$, so the net surplus $d-\Phi$ is nonpositive for every admissible $d$ because $W\le\Phi$, hence $F(\bar v,d)\le 0$, and $V_{\mathrm{rel}}(\bar v, W) = V_R^{\mathrm{hi}} + S(W-\Phi) \le V_R^{\mathrm{hi}} < V_R$. (M): on the response interval $[t_0, t_0+T_r]$ the surplus is bounded from its entry value, $d(t)\le d(t_0) + \dot d_{\max}T_r + \Delta W = \dot d_{\max}T_r + \Delta W$, and $\Phi_d(v)\ge 0$, so $V_{\mathrm{rel}}\le V_R^{\mathrm{hi}} + S(\dot d_{\max}T_r + \Delta W) < V_R$, and the reference, which reaches $\bar v$ within $T_r$ by assumption, stays at or below it by (E) and comparison, so $v(t_0+T_r)\le\bar v$. Theorem~2 then gives the conclusion. $\square$ When $S>0$, the condition $W\le\Phi$ is the same as $S(d-\Phi)\le 0$ for every admissible $d$. When $S=0$, the surplus does not act on the relay voltages, and the weighted form says nothing about its size, so the corollary states the condition on the surplus itself.

\textbf{Lemma 2.} Under A3, the relay voltages after the set $\mathcal T$ of trips are $V(\mathcal T)$, and the hypothesis that no trip lowers any relay voltage means that $V$ is nondecreasing in $\mathcal T$. Then $F(\mathcal T) = \mathcal T_0\cup\{r: V_r(\mathcal T)\ge\theta_r\}$ is monotone on the finite lattice $2^{\mathcal R}$. The sequence $\mathcal T_{k+1} = F(\mathcal T_k)$ from $\mathcal T_0$ is nondecreasing (induction: $\mathcal T_0\subseteq F(\mathcal T_0)$, and $F$ is monotone), so it becomes constant after at most $|\mathcal R|$ steps, at a fixed point $\mathcal T^\ast$. If $\mathcal U\supseteq\mathcal T_0$ is any fixed point, induction gives $\mathcal T_k\subseteq\mathcal U$ for all $k$, so $\mathcal T^\ast$ is the least fixed point above $\mathcal T_0$ \cite{tarski}. Any physical order of trips trips only relays whose voltage has reached the threshold given the earlier trips, so by induction every set reached is contained in $\mathcal T^\ast$, and the process cannot stop before $\mathcal T^\ast$ because a relay in $\mathcal T^\ast\setminus\mathcal T$ with $V_r(\mathcal T)\ge\theta_r$ exists while $\mathcal T\subsetneq\mathcal T^\ast$ (a relay first added in the iteration beyond $\mathcal T$ sees a voltage at least its threshold by monotonicity). With relays that do not reset, the final set is therefore $\mathcal T^\ast$ whatever the order. $\square$

\textbf{Theorem 3.} First, $V(\mathcal T)\le\bar V(\mathcal T)$ for every $\mathcal T\subseteq\bar{\mathcal T}$: add the trips of $\mathcal T$ to $V^0 = V(\emptyset)$ one at a time and apply (\ref{eq:stepbound}) at each step. The bounds on the partial sets are partial sums of $\bar V(\mathcal T)-V^0$, nondecreasing because $\bar s\ge 0$, so every intermediate voltage stays under $\bar V(\mathcal T)\le\bar V(\bar{\mathcal T})\le V^{c}$, where the bound holds. $\bar F$ is monotone because $\bar s\ge 0$, so $\bar{\mathcal T}$ exists (Lemma~2 applied to $\bar F$). Now take any physical sequence of trips: a relay $r$ is added to the tripped set $\mathcal T$ only when $V_r(\mathcal T)\ge\theta_r$, and relays do not reclose. Suppose $\mathcal T\subseteq\bar{\mathcal T}$ (true for $\mathcal T_0$). Then $\bar V_r(\mathcal T)\ge V_r(\mathcal T)\ge\theta_r$, so $r\in\bar F(\mathcal T)\subseteq\bar F(\bar{\mathcal T}) = \bar{\mathcal T}$. By induction, no sequence leaves $\bar{\mathcal T}$, whatever the order and whatever the sign of the true steps. $\square$

\textbf{Corollary 3.} Apply the argument to the bounded iteration. Let $n = |\mathcal T_0| + k$ and suppose $|\bar{\mathcal T}_i|\le n$, where $\bar{\mathcal T}_i$ is the $i$th iterate of $\bar F$. Then $\bar V_r(\bar{\mathcal T}_i) - V^0_r\le\sigma_n$ for every $r$, by the definition of $\sigma_n$. So a relay outside $\mathcal T_0$ is in $\bar{\mathcal T}_{i+1}$ only if $\mu_r\le\sigma_n$, and there are at most $C(\sigma_n)\le k$ of them. Hence $|\bar{\mathcal T}_{i+1}|\le n$, and by induction $|\bar{\mathcal T}|\le n$. Theorem~3 then bounds the true staircase, provided the ceiling covers $V^0 + \sigma_n$. With $\bar s_{rj}\le\bar s$, the $k$ largest steps sum to at most $k\bar s$.

$\square$

\emph{Remark (many small plants).} With $N$ plants, threshold distribution $F_\theta$ of density $f_\theta$, and step $\bar s$, so that $f = Nf_\theta$, the fraction $q$ of plants tripped satisfies $q = \Psi(q) = F_\theta(V_0 + N\bar sq)$. $\Psi$ is nondecreasing with slope $f\bar s$. The least fixed point above $q_0$ jumps (the staircase runs on) at a parameter value where $\Psi$ is tangent to the identity, $\Psi'(q) = f\bar s = 1$. The tangency is a fold of the fixed-point equation when it is nondegenerate ($\Psi''(q)\ne 0$ and the parameter crosses it transversally). A unit slope alone does not make a fold. While $f\bar s<1$ on the range reached, the fixed point depends continuously on the initial trips and the staircase is arrested.

\textbf{Corollary 4.} With one common mode, the relay voltages are $V^0 + e\,\mathbf 1 + \sum_{j\in\mathcal T}s_j\mathbf 1$, with $e$ the outside rise. (a) Group the plants by setting, with margins $\mu_{(1)}<\mu_{(2)}<\dots$ and group steps $S_{(i)} = \max_{\mathcal U\subseteq G_i}\sum_{j\in\mathcal U}s_j$, the largest rise from tripping any subset of group $G_i$ (equal to the sum of its steps when they are nonnegative), and suppose the outside rise is held fixed while a group trips (otherwise its increase during the group's trips is added to $S_{(i)}$) and $\mu_{(i+1)}-\mu_{(i)}>S_{(i)}$ and that $e$ grows continuously. By induction on $i$, group $i$ trips when the common voltage first reaches $V^0+\mu_{(i)}\mathbf 1$, whatever the outside rise and the earlier steps that brought it there. Its trips, in any order, raise the common voltage to at most $V^0+(\mu_{(i)}+S_{(i)})\mathbf 1$, below the setting of group $i+1$ because $\mu_{(i)}+S_{(i)}<\mu_{(i+1)}$. So group $i+1$ trips only if the outside rise lifts the voltage further. Every trip is therefore caused by the outside rise directly. (b) With constant steps, the outside rise held from the first trip, and thresholds $\theta_r+\Delta$, the first trip occurs at $e = \min_r\mu_r + \Delta$. The margins left at that moment are $\mu_r - \min_r\mu_r$, the same as without $\Delta$, and the steps are the same. The steps are nonnegative, so the monotonicity assumption of Lemma~2 holds, and its iteration from the first trip reaches the same least fixed point. $\square$

\textbf{Proposition 1, precise form.} Write $G_y = Y + D(y)$, with $Y$ the passive part (lines, transformers, shunts, the machines' internal admittances, and the constant-impedance parts of loads) and $D$ the derivative of the remaining load and source currents with respect to the bus voltages. If $\sigma_{\min}(Y)\ge\sigma_0 > 0$ for every network configuration that the staircase reaches (a trip removes the plant's internal admittance from $Y$) and $\|D(y)\|_2 < \sigma_0$, then $G_y$ is nonsingular. For constant power loads, the entries of $D$ are of the form $\bar S_k/\bar V_k^2$ in magnitude, and since each load's current depends only on its own bus voltage, $D$ is block diagonal and $\|D\|\le\max_k|S_k|/|V_k|^2$ falls as those bus voltages rise with the powers held or suitably bounded. Hence, if $G_y$ is nonsingular with $\|D\| < \sigma_0$ at the start of an overvoltage excursion, it stays nonsingular while those voltages rise (a regional overvoltage need not raise every such bus; converters with voltage-dependent currents and topology changes need their own bounds), and a singularity induced bifurcation or an impasse cannot occur along it.

\emph{Proof.} $G_y = Y(I + Y^{-1}D)$ and $\|Y^{-1}D\|\le\|D\|/\sigma_0<1$, so $I+Y^{-1}D$ is nonsingular (Neumann series). The bound on $D$ follows from the derivative of $\bar S/\bar V$ with respect to $V$. $\square$

\textbf{Remark (finite exciter gain).}\label{rem:gain} With a proportional exciter of gain $G_A$, the terminal voltage is $V_t = v - (\text{field demand})/G_A$, which, in the exciter model assumed here and not as a derived general result, adds to $M_{\mathcal B}$ a positive diagonal term of order $1/G_A$ in the dependence of $Q$ on $V_t$, and shifts the stability boundary of Theorem~1 by an amount of the same order. On the IEEE 9-bus system with $G_A = 25$, the two crossings differ by about 0.2 to 0.3 in the charging factor.

\section*{Data and Code Availability}
The network, the units, and the events of the model come from the public sources cited in Section~\ref{sec:model}, and the fitted settings and assumptions are listed there. The synchrophasor data were provided by RTE France, and the author cannot redistribute them. The assembled model files and the analysis scripts are not public.

\section*{Acknowledgment}
The PMU data used in this supplement was provided by RTE France. Claude AI and ChatGPT were used in drafting and editing the supplement, in assembling the synthetic model, in writing the scripts for the simulations, and in developing and checking the proofs. The author reviewed and verified all content and takes full responsibility for it. The author is a developer of PhaST, which is used for the simulations and modal analysis.